\documentclass[twocolumn]{aastex701}

\usepackage{amsmath}
\usepackage{xcolor}

\newcounter{rvfig}
\renewcommand{\thervfig}{C.\arabic{rvfig}}

\newif\iffullfigs
\fullfigstrue

\newcommand{\Nall}{126}
\newcommand{\Nsolid}{26}
\newcommand{\Nuncertain}{29}
\newcommand{\Nrefuted}{71}
\newcommand{\Nexttargets}{37}
\newcommand{\Nextspectra}{438}
\newcommand{\Nrvsepochs}{2822}
\newcommand{\Nrvsvalid}{1820}
\newcommand{\Nfitprim}{7}
\newcommand{\Nfitexpl}{3}

\shorttitle{Reassessing \emph{Gaia} DR4 BH Candidates}
\shortauthors{An, Zhang et al.}

\begin{document}

\title{Reassessing \emph{Gaia} DR4 Dormant Black Hole Candidates with Independent Radial Velocities and Stellar Characterization}

\correspondingauthor{Zhi-Xiang Zhang, Wei-Min Gu}

\author[orcid=0009-0009-3791-0642]{Qian-Yu An}
\altaffiliation{These authors contributed equally to this work.}
\affiliation{Department of Astronomy, Xiamen University, Xiamen, Fujian 361005, People's Republic of China}
\email{anqianyu@stu.xmu.edu.cn}

\author[orcid=0000-0002-2419-6875]{Zhi-Xiang Zhang}
\altaffiliation{These authors contributed equally to this work.}
\affiliation{College of Physics and Information Engineering, Quanzhou Normal University, Quanzhou, Fujian 362000, China}
\email[show]{zzx@qztc.edu.cn}

\author[orcid=0009-0006-1081-8203]{Junxing Zhou}
\affiliation{Department of Astronomy, Xiamen University, Xiamen, Fujian 361005, People's Republic of China}
\email{jxzhou@stu.xmu.edu.cn}

\author[orcid=0000-0002-2912-095X]{Hao-Bin Liu}
\affiliation{Department of Astronomy, Xiamen University, Xiamen, Fujian 361005, People's Republic of China}
\email{liuhaobin@stu.xmu.edu.cn}

\author[orcid=0009-0003-6191-0147]{Jiangxinxin Zhuang}
\affiliation{Department of Astronomy, Xiamen University, Xiamen, Fujian 361005, People's Republic of China}
\email{zhuangjxx@stu.xmu.edu.cn}

\author[orcid=0000-0003-3137-1851]{Wei-Min Gu}
\affiliation{Department of Astronomy, Xiamen University, Xiamen, Fujian 361005, People's Republic of China}
\email[show]{guwm@xmu.edu.cn}

\begin{abstract}
\emph{Gaia} Data Release 4 (DR4) presents \Nall{} dormant stellar-mass
black-hole (BH) candidates: \Nsolid{} solid, \Nuncertain{} uncertain
(confidence-level-2), and \Nrefuted{} refuted systems. Independent
radial-velocity (RV) and stellar-characterization assessments are essential to
test astrometric orbits against photocentric dilution, multiplicity, and
systematics. We combine \Nrvsepochs{} \emph{Gaia} RVS epoch RVs (\Nrvsvalid{}
with valid flags) with \Nextspectra{} archival optical spectra of
\Nexttargets{} targets. Validating our pipeline on the eight solid
\texttt{AstroSpectroSB1} BH systems recovers \emph{Gaia}'s published RV
amplitudes ($K_{\rm cat}$) to within $0.0$--$1.9\%$
($K_{\rm RVS}/K_{\rm cat}=0.981$--$1.012$). Applying MCMC Keplerian fits to
the \Nfitprim{} best-sampled purely astrometric (\texttt{Orbital})
confidence-level-2 candidates---projecting \emph{Gaia}'s inclination-free
astrometric mass function by $|\sin i|$ to predict $K_{\rm pred}$---we confirm
the astrometric orbits of four systems (Gaia-BHOI-042, 043, 098/LSS~1922
exclusively from SALT/HRS spectra, and 109). For Gaia-BHOI-104, both flagged
\emph{Gaia} epoch RVs and UVES spectra are consistent with the astrometric
orbit. The other three fitted systems show amplitude discrepancies of distinct
signs: Gaia-BHOI-107 ($K_{\rm RV}/K_{\rm pred}=1.97$, $+4.9\sigma$)
indicates photocentric dilution by a luminous secondary (its six DR4
double-lined rows are spurious Ca~\textsc{ii}--Paschen aliases), Gaia-BHOI-096
shows a mild excess ($1.16$), and Gaia-BHOI-085 shows an RV deficit ($0.62$).
Among 12 confidence-level-2 \texttt{AstroSpectroSB1}/\texttt{SB1} systems,
seven are consistent, whereas Gaia-BHOI-075 shows photocentric dilution
($F_2/F_1=0.31$) and Gaia-BHOI-027 and 123 show internal tension. Moreover,
LAMOST spectroscopy reclassifies the luminous star in Gaia~BH6 from sdB to
sdO; combining its spectroscopic surface gravity with the radius from
broadband spectral energy distribution (SED) fitting gives
$M_\star=0.23\pm0.01\,M_\odot$, slightly revises the BH mass to
$M_{\rm BH}=9.39^{+1.65}_{-1.53}\,M_\odot$, and shows no significant infrared
excess attributable to an additional cool star.
\end{abstract}


\section{Introduction}\label{sec:intro}

Stellar-mass black holes (BHs) in binary systems are key probes of
massive-star evolution, core-collapse supernovae, natal kicks, and binary
interactions \citep[e.g.,][]{podsiadlowski2003,mirabel2017}. Up to now, most
stellar-mass BHs with dynamical confirmation were discovered as X-ray binaries
\citep{remillard2006,corralsantana2016}, which mainly probe the short-period,
interacting corner of binary parameter space. Population synthesis models
predict a much larger population of detached, non-interacting ``dormant'' BH
binaries \citep{mashian2017,breivik2017,chawla2022}, yet only a handful of
systems have been identified through ground-based radial velocities
\citep[e.g.,][]{giesers2018,khokhlov2018,giesers2019,mahy2022,shenar2022}.

The \emph{Gaia} mission \citep{gaia2016} has transformed this landscape by
combining microarcsecond astrometry with multi-epoch spectroscopy from the
Radial Velocity Spectrometer \citep[RVS;][]{cropper2018}. \emph{Gaia} DR3
\citep{gaia2023dr3} yielded the first three astrometrically discovered dormant
BH binaries, Gaia~BH1, BH2, and BH3
\citep{elbadry2023a,elbadry2023b,gaia2024bh3}, as well as broader astrometric
searches for compact-object candidates \citep[e.g.,][]{mullerhorn2026}.
\emph{Gaia} DR4 \citep{gaia2016,2026arXiv261206191G} spans roughly twice the
observational baseline of DR3 and makes epoch astrometry, radial velocities
(RVs), and RVS spectra publicly available for the first time, expanding the
sample of solid astrometrically discovered dormant BH systems from three to
\Nsolid{}. The DR4 dormant BH catalogue (\texttt{bh\_two\_body\_orbit};
\citealp{mazeh2026}) lists \Nall{} candidates: \Nsolid{} classified as solid
(confidence level~1, requiring a robust orbit with $M_2>5\,M_\odot$ and
$M_{2,\min}>2\,M_1$), \Nuncertain{} as uncertain (confidence level~2), and
\Nrefuted{} as refuted or unreliable (confidence level~3).

An astrometric orbit alone can leave the nature of the companion uncertain.
The companion mass inferred from an astrometric orbit depends sensitively on
the adopted primary mass $M_1$, the parallax zero point, and the assumption
that the unseen component contributes negligible optical flux
\citep{halbwachs2023,arenou2023,mazeh2026}. Purely astrometric orbits can be
mimicked or biased by partially resolved companions, scan-angle-dependent
systematics \citep{holl2023,binnenfeld2023,binnenfeld2026}, or photocentric
dilution by a luminous secondary, including the case of an unresolved inner
binary in a hierarchical triple \citep{shahaf2019,shahaf2023,elbadry2024}. The
\Nuncertain{} confidence-level-2 systems represent precisely the subset for
which \emph{Gaia} data alone leave the orbital or companion interpretation
ambiguous, and \citet{mazeh2026} explicitly encouraged independent orbital
reanalysis and spectroscopic follow-up.

In this paper, we present a systematic RV assessment of the \emph{Gaia} DR4
BH-candidate catalogue, focusing on the \Nuncertain{} confidence-level-2
targets. We combine all public \emph{Gaia} DR4 RVS epoch RVs with an extensive
archival compilation of optical (and supplementary near-infrared) spectra
measured with a uniform pipeline, validate our end-to-end ephemeris and RV
recovery on the solid DR4 BH sample, and perform independent Markov Chain
Monte Carlo (MCMC) Keplerian fits for every confidence-level-2 purely
astrometric (\texttt{Orbital}) target with sufficient RV coverage---including
16 newly incorporated SALT/HRS spectra of Gaia-BHOI-098 (LSS~1922). A central
goal of this work is a rigorous quantitative comparison between measured RV
semi-amplitudes $K_{\rm RV}$ and the inclination-projected astrometric
predictions $K_{\rm pred}$, which immediately separates confirmed
dark-companion orbits from photocenter-diluted systems hosting luminous
secondaries ($K_{\rm RV}>K_{\rm pred}$) and from RV-amplitude deficits
($K_{\rm RV}<K_{\rm pred}$). While comprehensive per-source
atmospheric-parameter and SED modelling for all \Nuncertain{}
confidence-level-2 systems is deferred to future work, we include a complete
non-LTE spectroscopic and broadband SED characterisation of the solid
hot-subdwarf BH binary Gaia~BH6 using archival LAMOST \citep{cui2012}
spectroscopy (reclassifying its visible star from sdB to sdO and revising its
component masses).

Section~\ref{sec:sample} summarizes the DR4 sample; Section~\ref{sec:data}
describes the \emph{Gaia} RVS and archival external spectroscopic datasets;
Section~\ref{sec:methods} details our RV measurement, time-frame, Keplerian
fitting, and mass-function comparison methods; Section~\ref{sec:results}
presents the solid-sample validation, the independent Keplerian fits,
individual verification summaries for all \Nuncertain{} confidence-level-2
targets, and the global amplitude comparison; Section~\ref{sec:discussion}
discusses the physical interpretation of the confirmed and discrepant systems;
and Section~\ref{sec:conclusions} summarizes our findings.

\section{The Gaia DR4 Black-Hole Candidate Sample}\label{sec:sample}

\subsection{Catalogue composition and naming}

\begin{figure*}[htbp]
\centering
\includegraphics[width=\textwidth]{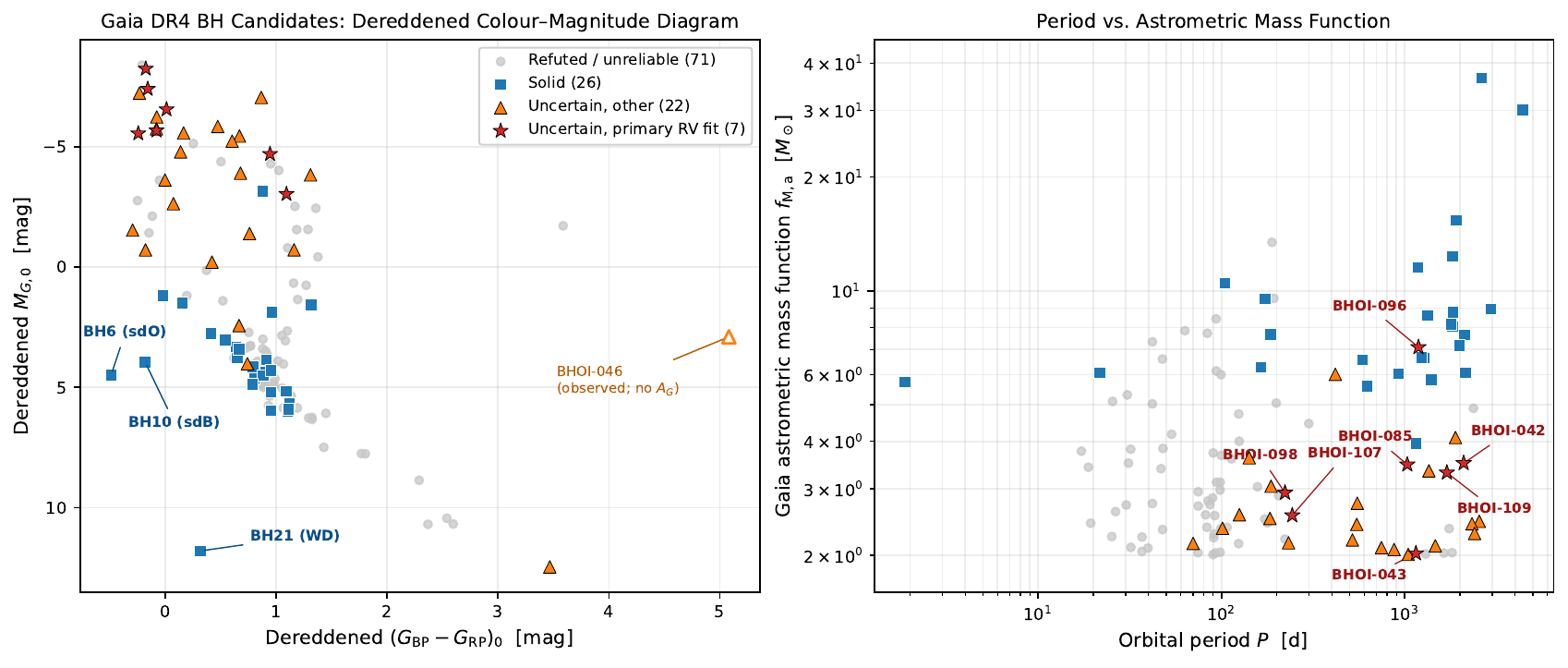}
\caption{Overview of the \Nall{} Gaia DR4 BH candidates \citep{mazeh2026}.
\emph{Left:} dereddened Gaia colour--magnitude diagram using the
extinction-corrected photometry from \citet{mazeh2026} (available for 125 of
the \Nall{} sources; the single target lacking a catalogue extinction estimate,
Gaia-BHOI-046 at observed $G_{\rm BP}-G_{\rm RP}=5.08$, $M_G=2.90$, is plotted
as an open orange triangle). Grey circles are
confidence-level-3 (refuted/unreliable) entries, blue squares are
confidence-level-1 (solid) BH systems (including the two hot-subdwarf systems Gaia~BH6, reclassified here as sdO,
and Gaia~BH10, plus the white-dwarf system Gaia~BH21), orange triangles are
confidence-level-2 (uncertain) targets, and red stars highlight the
\Nfitprim{} confidence-level-2 \texttt{Orbital} targets with primary
Keplerian RV fits in this work. \emph{Right:} Orbital period $P$ versus Gaia
inclination-free astrometric mass function $f_{\rm M,a}$, with the
\Nfitprim{} primary fitted targets labelled.}
\label{fig:sample}
\end{figure*}

Table~\ref{tab:sample} summarises the composition of the Gaia DR4
\texttt{bh\_two\_body\_orbit} catalogue \citep{mazeh2026} and our compiled RV
coverage. Of the \Nall{} entries, \Nsolid{} are solid (confidence level~1),
\Nuncertain{} are uncertain (confidence level~2), and \Nrefuted{} are refuted
or unreliable (confidence level~3, typically owing to inconsistent RVs, bad
bootstrap tests, eclipses, or non-Keplerian variability such as the RV~Tauri
binary DY~Ori = Gaia-BHOI-067; \citealp{manick2017}). Figure~\ref{fig:sample}
displays the colour--magnitude diagram (CMD) and period--mass-function
distribution of the full catalogue.

Throughout this paper we use the DR4 candidate designations
\texttt{Gaia-BHOI-0NN} together with \texttt{Gaia DR4 <source\_id>}, and refer
to named solid systems by their published designations (e.g.\ Gaia~BH1, BH6,
BH10). All baseline orbital parameters, inclinations, astrometric and
spectroscopic mass functions, flux ratios, and distances are taken directly
from the Gaia DR4 \texttt{bh\_two\_body\_orbit} table unless explicitly
labelled as derived in this work.

\begin{deluxetable}{lr}
\tabletypesize{\scriptsize}
\tablecaption{Sample composition and radial-velocity data coverage.\label{tab:sample}}
\tablehead{\colhead{Quantity} & \colhead{Value}}
\startdata
Entries in the Gaia DR4 BH-candidate catalogue & 126 \\
\quad solid (confidence level~1) & 26 \\
\quad uncertain (confidence level~2; primary focus) & 29 \\
\quad refuted / unreliable (confidence level~3) & 71 \\
Uncertain candidates with published $M_2$ & 15 \\
\quad of which $M_2 > 5\,M_\odot$ & 12 \\
Catalogue sources with measured Gaia RVS epoch RVs & 90 \\
Total Gaia RVS epoch RVs compiled (valid flag) & 2822 (1820) \\
Catalogue sources with external optical spectra & 37 (438 spectra) \\
\quad solid, confidence level~1 (validation set) & 4 (96 spectra) \\
\quad uncertain, confidence level~2 (Table~\ref{tab:rvdata}) & 10 (47 spectra) \\
\quad refuted / unreliable, confidence level~3 & 23 (295 spectra) \\
Uncertain \texttt{Orbital} targets with primary Keplerian RV fits & 7 \\
Uncertain \texttt{Orbital} targets with exploratory RV fits & 3 \\
\enddata
\tablecomments{Counts refer to the Gaia DR4 \texttt{bh\_two\_body\_orbit} catalogue and the combined Gaia RVS and external spectroscopic compilation analysed in this work. For the RVS epoch row, the value in parentheses gives the subset carrying \texttt{rv\_validity\_flag=True}; for the external-spectrum rows, the leading number gives the count of catalogue targets and the parenthetical value gives the number of archival optical spectra with measured RVs (excluding Gaia RVS mean-spectrum rows; BHOI-104 also has six archival NIR CRIRES spectra discussed in Appendix~\ref{app:spectra}).}
\end{deluxetable}

\subsection{The 29 confidence-level-2 candidates}\label{sec:sample:uncertain}

Table~\ref{tab:uncertain} lists the basic Gaia DR4 parameters and our RV
verification verdict for all \Nuncertain{} confidence-level-2 candidates.
The subsample is heterogeneous: 17 have purely astrometric solutions
(\texttt{Orbital}, with no published $K_1$ or $\gamma$), 10 have combined
astrometric--spectroscopic solutions (\texttt{AstroSpectroSB1}), and 2 have
spectroscopic-only solutions (\texttt{SB1}). Their periods span
$27.0$--$2546.6$~d and eccentricities reach $e=0.990$ (Gaia-BHOI-027).
Fifteen candidates have a published NSS companion mass $M_2$ (12 with
$M_2>5\,M_\odot$), while 14 lack a published $M_2$ because the primary lies
outside the NSS isochrone grid (mostly luminous O/B/A/F/M supergiants or
chemically peculiar stars) or because the companion was not assumed dark.
Seven are flagged as long-period variables (LPVs) by the Gaia variability
pipeline, and one (Gaia-BHOI-107) has six rows in the Gaia RVS
double-lined table (\texttt{rvs\_epoch\_parameters\_double}, which we show in
Sect.~\ref{sec:discussion:rvs} to be spurious Ca~\textsc{ii}--Paschen CCF
aliases rather than a genuine SB2).

\begin{deluxetable*}{llrrrrrrrrll}
\tabletypesize{\scriptsize}
\tablecaption{Properties and RV verification summary of the 29 Gaia DR4 confidence-level-2 (``uncertain'') black-hole candidates.\label{tab:uncertain}}
\tablehead{
\colhead{ID} & \colhead{Gaia DR4 source\_id} & \colhead{$G$} & \colhead{$P$} & \colhead{$e$} & \colhead{$i$} & \colhead{$f_{\rm M,a}$} & \colhead{$M_1$} & \colhead{$M_2$} & \colhead{$d$} & \colhead{Type/Flag} & \colhead{RV status} \\
\colhead{} & \colhead{} & \colhead{(mag)} & \colhead{(d)} & \colhead{} & \colhead{($^\circ$)} & \colhead{($M_\odot$)} & \colhead{($M_\odot$)} & \colhead{($M_\odot$)} & \colhead{(kpc)} & \colhead{} & \colhead{}}
\startdata
Gaia-BHOI-027 & \texttt{1375023957225438976} & 14.22 & 417.7 & 0.990 & 88.1 & 6.02 & 0.95 & 3.65 & 1.08 & ASB1 & Tension ($e=0.99$) \\
Gaia-BHOI-037 & \texttt{1825519537883374080} & 11.20 & 2546.6 & 0.287 & 115.7 & 2.46 & 12.47 & 12.57 & 4.44 & ASB1,LPV & Consistent (ASB1) \\
Gaia-BHOI-039 & \texttt{2008025716301531392} & 12.32 & 2324.4 & 0.472 & 53.3 & 2.42 & 6.04 & 7.69 & 2.59 & Orb & Noisy/inconclusive \\
Gaia-BHOI-041 & \texttt{2008602689332951808} & 11.60 & 745.1 & 0.092 & 57.7 & 2.10 & 7.68 & 10.10 & 3.16 & ASB1 & Consistent (ASB1) \\
Gaia-BHOI-042 & \texttt{2013448099637948672} & 8.01 & 2093.0 & 0.054 & 71.0 & 3.50 & \nodata & \nodata & 3.17 & Orb,LPV & Confirmed (LPV) \\
Gaia-BHOI-043 & \texttt{2018257256114218752} & 12.73 & 1149.6 & 0.320 & 167.1 & 2.02 & 6.44 & \nodata & 4.21 & Orb & Confirmed (face-on) \\
Gaia-BHOI-044 & \texttt{2027584142692981504} & 13.36 & 550.0 & 0.044 & 47.0 & 2.75 & 7.90 & 11.41 & 3.43 & ASB1 & Consistent (ASB1) \\
Gaia-BHOI-045 & \texttt{2068093312135791744} & 12.47 & 232.0 & 0.173 & 134.8 & 2.16 & 6.45 & 7.41 & 2.08 & Orb,LPV & Flagged RVS (LPV) \\
Gaia-BHOI-046 & \texttt{2069473267946643200} & 14.78 & 2400.4 & 0.142 & 97.9 & 2.28 & \nodata & \nodata & 2.38 & ASB1 & Consistent (ASB1) \\
Gaia-BHOI-057 & \texttt{2164495910384216064} & 12.65 & 1352.7 & 0.418 & 121.6 & 3.34 & 7.56 & 12.00 & 5.75 & ASB1,LPV & Consistent (ASB1) \\
Gaia-BHOI-059 & \texttt{2232326539342829056} & 11.57 & 141.6 & 0.359 & 27.0 & 3.62 & 3.92 & 8.09 & 1.86 & Orb & 1 ext. RV; unverified \\
Gaia-BHOI-065 & \texttt{2922533968571295488} & 10.77 & 42.5 & 0.007 & \nodata & \nodata & 2.42 & \nodata & 1.52 & SB1 & SB1 only \\
Gaia-BHOI-072 & \texttt{4060423843624457728} & 13.31 & 1466.4 & 0.106 & 23.5 & 2.12 & 5.77 & \nodata & 3.95 & Orb & Exploratory (noisy) \\
Gaia-BHOI-074 & \texttt{4104288482014341760} & 9.53 & 546.6 & 0.442 & 144.7 & 2.41 & \nodata & \nodata & 1.99 & Orb & Exploratory (noisy) \\
Gaia-BHOI-075 & \texttt{4156798541685865984} & 13.53 & 873.5 & 0.006 & 83.3 & 2.07 & 9.86 & 18.21 & 2.65 & ASB1,LPV & Dilution ($F_2/F_1=0.31$) \\
Gaia-BHOI-085 & \texttt{5241913370370766848} & 11.71 & 1031.0 & 0.328 & 117.5 & 3.47 & 4.44 & 8.32 & 5.65 & Orb & RV deficit ($-2.8\sigma$) \\
Gaia-BHOI-094 & \texttt{5308892530675338752} & 11.72 & 186.2 & 0.003 & 79.5 & 3.05 & 5.59 & 9.84 & 3.79 & ASB1 & Consistent (ASB1) \\
Gaia-BHOI-096 & \texttt{5334418414698679936} & 6.16 & 1186.3 & 0.007 & 121.0 & 7.10 & 33.03 & \nodata & 3.03 & Orb & Mild excess ($+2.9\sigma$) \\
Gaia-BHOI-097 & \texttt{5336782399021286784} & 8.79 & 70.0 & 0.220 & 99.7 & 2.15 & 4.13 & 6.06 & 1.46 & Orb & Flagged RVS; tentative \\
Gaia-BHOI-098 & \texttt{5350445548988371456} & 10.14 & 221.9 & 0.609 & 131.2 & 2.93 & \nodata & \nodata & 3.54 & Orb,LPV & Confirmed (SALT/HRS) \\
Gaia-BHOI-099 & \texttt{5476577876477650944} & 19.08 & 101.2 & 0.282 & 145.3 & 2.36 & 0.17 & 2.67 & 0.21 & Orb & No RV ($G=19.1$) \\
Gaia-BHOI-104 & \texttt{5523827331394385536} & 7.35 & 1888.6 & 0.751 & 115.1 & 4.10 & \nodata & \nodata & 2.35 & Orb & Consistent (hot RVS) \\
Gaia-BHOI-107 & \texttt{5858879379518839168} & 10.40 & 243.0 & 0.399 & 53.3 & 2.55 & 10.94 & \nodata & 3.93 & Orb,LPV,dbl & Dilution ($+4.9\sigma$) \\
Gaia-BHOI-108 & \texttt{5864966688135985920} & 10.05 & 27.0 & 0.075 & \nodata & \nodata & 2.91 & \nodata & 1.94 & SB1 & SB1 only \\
Gaia-BHOI-109 & \texttt{5865791558052015872} & 8.39 & 1695.2 & 0.021 & 142.2 & 3.31 & 13.09 & \nodata & 2.65 & Orb & Confirmed \\
Gaia-BHOI-110 & \texttt{5865969992511202048} & 11.70 & 517.6 & 0.312 & 156.4 & 2.20 & 8.75 & \nodata & 3.92 & Orb & No usable RV \\
Gaia-BHOI-111 & \texttt{5876932703214903296} & 11.78 & 1044.1 & 0.806 & 21.3 & 2.01 & 12.27 & \nodata & 2.70 & Orb & Exploratory (noisy) \\
Gaia-BHOI-123 & \texttt{6907829587034411520} & 11.06 & 125.1 & 0.712 & 88.0 & 2.56 & 1.45 & 4.46 & 0.51 & ASB1 & RV deficit (ASB1) \\
Gaia-BHOI-126 & \texttt{4050270953275933440} & 12.63 & 183.7 & 0.390 & 75.1 & 2.50 & 3.07 & 6.64 & 2.55 & ASB1 & Consistent (ASB1) \\
\enddata
\tablecomments{Catalogue parameters are from Gaia DR4 \texttt{bh\_two\_body\_orbit}: $G$ magnitude, orbital period $P$, eccentricity $e$, orbital inclination $i$, astrometric mass function $f_{\rm M,a}$ (Eq.~\ref{eq:fma}, inclination-free), NSS component masses $M_1$ and $M_2$, and distance $d$ from the bias-corrected parallax. Type/Flag: Orb = purely astrometric \texttt{Orbital}, ASB1 = \texttt{AstroSpectroSB1}, SB1 = spectroscopic-only \texttt{SB1}, LPV = Gaia long-period variable, dbl = rows present in \texttt{rvs\_epoch\_parameters\_double} (shown in Sect.~\ref{sec:discussion:rvs} to be spurious Ca~\textsc{ii}--Paschen CCF aliases rather than a genuine SB2). The final column summarises the RV consistency assessment from Sect.~\ref{sec:results}.}
\end{deluxetable*}

\subsection{Solid-sample validation set and hot subdwarf systems}

We use the eight solid confidence-level-1 systems that have
\texttt{AstroSpectroSB1} solutions (Gaia~BH1, BH2, BH3, BH4, BH12, BH15,
BH17, and BH26) to validate our BJD-to-MJD time conversion, Keplerian
ephemeris conventions, and external spectroscopic RV zero points
(Sect.~\ref{sec:results:validation}). In addition, \citet{mazeh2026}
identified two solid BH candidates whose luminous components are hot
subdwarf~B (sdB) stars based on their CMD positions---Gaia~BH6
(\texttt{Gaia-BHOI-006}) and Gaia~BH10 (\texttt{Gaia-BHOI-010})---for which
a canonical mass $M_1=0.45\pm0.10\,M_\odot$ \citep{heber1986,han2002,dawson2026}
was assumed. In Sect.~\ref{sec:results:sdb}, we
present our LAMOST non-LTE spectroscopic and broadband SED analysis of
Gaia~BH6 (reclassifying it as an sdO star and revising $M_1$ and $M_{\rm BH}$),
whereas no archival optical spectrum is currently available for Gaia~BH10
($G=16.44$~mag), whose spectroscopic characterisation therefore awaits
dedicated ground-based follow-up.

\section{Data}\label{sec:data}

\subsection{Gaia DR4 RVS epoch velocities and epoch spectra}

For all \Nall{} entries of the DR4 BH-candidate catalogue, we retrieved the
epoch radial velocities from \texttt{rvs\_epoch\_parameters\_single} and
\texttt{rvs\_epoch\_parameters\_double}, as well as the epoch RVS spectra
($846$--$870$~nm, $R\approx11\,500$) for 125 of the \Nall{} sources (4561
epoch spectra in total; only Gaia-BHOI-099 at $G=19.08$ lacks RVS spectra).
Across the catalogue, 90 sources have at least one finite RVS epoch velocity,
totalling \Nrvsepochs{} measured single-lined epochs (\Nrvsvalid{} carrying
\texttt{rv\_validity\_flag=True}), plus five targets
(Gaia-BHOI-066, 068, 107, 114, and 116) with entries in
\texttt{rvs\_epoch\_parameters\_double}.

We visually inspected the RVS epoch spectra for all six primary RVS-fitted
targets (237 epoch spectra across BHOI-042, 043, 085, 096, 107, and 109) with
overplotted Doppler-shifted Ca~\textsc{ii} triplet (850.036, 854.444,
866.453~nm vacuum) and hydrogen Paschen Pa13--Pa16 (850.487, 854.778,
860.081, 866.745~nm vacuum) line positions. This inspection is vital for
distinguishing true SB2 line splitting from intrinsic Ca~\textsc{ii}+Paschen
blending in A/F/G supergiants (Sect.~\ref{sec:discussion:rvs}).

\subsection{Archival external spectroscopy}

To extend the temporal baseline, check zero points, and supply velocities for
targets lacking valid Gaia RVS epochs, we searched public observatory and
survey archives for all \Nall{} entries of the DR4 BH-candidate catalogue,
compiling and measuring RVs from \Nextspectra{} archival optical spectra across
\Nexttargets{} catalogue sources (excluding Gaia RVS mean-spectrum rows). Because bright,
previously studied variable stars and already-published BHs have much denser
archival coverage than typical confidence-level-2 targets, the bulk of these
\Nextspectra{} spectra belong to confidence-level-1 and confidence-level-3
sources (Table~\ref{tab:sample}): specifically, \textbf{96 spectra of 4 solid
(confidence-level-1) systems} (used to validate our RV pipeline in
Sect.~\ref{sec:results:validation}), \textbf{47 optical spectra of 10
confidence-level-2 candidates} (detailed per target in Table~\ref{tab:rvdata}),
and \textbf{295 spectra of 23 refuted (confidence-level-3) sources}
(dominated by well-studied variable stars such as the RV~Tauri binary DY~Ori
= Gaia-BHOI-067). Broken down by instrument (quoting the full-catalogue count
followed by the confidence-level-2 subset):
\begin{itemize}
\item \emph{Mercator/HERMES} ($R\approx85\,000$; \citealp{raskin2011}) and
      \emph{GALAH/HERMES} \citep{desilva2015,buder2021}: 144 Mercator/HERMES
      spectra (1 for confidence-level-2 BHOI-042; 143 for level-3 sources,
      including 135 of DY~Ori / BHOI-067) plus 2 GALAH spectra (level-3).
\item \emph{LAMOST} \citep{cui2012,zhao2012}: 83 medium-resolution
      (MRS, $R\approx7500$; 6 for level-2 BHOI-027, 77 for level-3) and 13
      low-resolution (LRS, $R\approx1800$; 1 for level-2 BHOI-027, 1 for
      Gaia~BH1, 11 for level-3) spectra from DR11 in the RV compilation, plus
      the LAMOST DR12 LRS spectrum of Gaia~BH6 analysed separately in
      Sect.~\ref{sec:BH6}.
\item \emph{ESO Science Archive}: 58 \emph{FEROS} ($R\approx48\,000$;
      \citealp{kaufer1999}; 48 for Gaia~BH2, 7 for level-2 BHOI-096/097/098,
      3 for level-3), 34 \emph{ESPRESSO} ($R\approx140\,000$;
      \citealp{pepe2021}; all for Gaia~BH1), 22 \emph{X-SHOOTER}
      ($R\approx5000$--$18\,000$; \citealp{vernet2011}; 8 for Gaia~BH1, 14
      for level-3), 17 \emph{UVES} ($R\approx80\,000$; \citealp{dekker2000};
      4 for Gaia~BH2/BH3, 4 for level-2 BHOI-104, 9 for level-3), 8
      \emph{HARPS/HARPSPOL} ($R\approx115\,000$; \citealp{mayor2003};
      level-3), and 2 locally reduced \emph{NTT/EMMI} \citep{dekker1986}
      red-arm spectra (both for level-2 BHOI-096). For BHOI-104 we additionally inspected 6
      archival near-infrared \emph{VLT/CRIRES} ($R\approx50\,000$--$100\,000$;
      \citealp{kaeufl2004}) spectra in the $J$ and $H$ bands
      (Appendix~\ref{app:spectra}).
\item \emph{SALT/HRS} ($R\approx40\,000$ medium-resolution mode;
      \citealp{crause2014}): 16 official MIDAS pipeline reduced spectra
      (all for level-2 Gaia-BHOI-098 / LSS~1922; 8 nights, 2 exposures per
      night in 2019 April--July, program \texttt{2019-1-MLT-003}), obtained
      via the SALT Data Archive and newly incorporated into our orbital fit.
\item \emph{SDSS-V/BOSS} ($R\approx2000$; \citealp{dawson2013,kollmeier2017})
      and \emph{DESI DR1} \citep{desi2026}: 18 BOSS spectra (1 for
      Gaia~BH21, 4 for level-2 BHOI-039/059, 13 for level-3) and 6 DESI
      spectra (level-3).
\item \emph{RAVE} ($R\approx7500$; \citealp{steinmetz2006,kunder2017}) and
      \emph{Ond\v{r}ejov 2-m/CCD700} \citep{slechta2002}: 11 RAVE spectra (2 for level-2
      BHOI-065/123, 9 for level-3) and 4 Ond\v{r}ejov spectra (all for
      level-2 BHOI-042).
\end{itemize}
Table~\ref{tab:rvdata} gives the exact RVS and external spectroscopic
inventory for each of the \Nuncertain{} confidence-level-2 targets (totalling
47 optical spectra across 10 targets, plus 6 NIR CRIRES spectra of BHOI-104).
Provenance of the few locally reduced products versus official archive
pipelines is documented in Appendix~\ref{app:spectra}.

\begin{deluxetable*}{lrrrrll}
\tabletypesize{\scriptsize}
\tablecaption{Radial-velocity data inventory for the 29 confidence-level-2 candidates.\label{tab:rvdata}}
\tablehead{
\colhead{ID} & \colhead{$N_{\rm RVS,tot}$} & \colhead{$N_{\rm RVS,val}$} & \colhead{$N_{\rm ext}$} & \colhead{Baseline} & \colhead{External instruments} & \colhead{Notes} \\
\colhead{} & \colhead{(measured)} & \colhead{(valid flag)} & \colhead{(spectra)} & \colhead{(yr)} & \colhead{} & \colhead{}}
\startdata
Gaia-BHOI-027 & 49 & 6 & 7 & 6.4 & LAMOST/MRS (6), LAMOST/LRS (1) & extreme $e=0.99$ \\
Gaia-BHOI-037 & 19 & 19 & 0 & 4.9 & -- & LPV \\
Gaia-BHOI-039 & 24 & 18 & 3 & 9.1 & SDSS-V/BOSS (3) & -- \\
Gaia-BHOI-041 & 34 & 34 & 0 & 5.2 & -- & -- \\
Gaia-BHOI-042 & 47 & 47 & 5 & 10.2 & Ond\v{r}ejov (4), Mercator/HERMES (1) & LPV \\
Gaia-BHOI-043 & 46 & 46 & 0 & 4.8 & -- & -- \\
Gaia-BHOI-044 & 57 & 57 & 0 & 5.1 & -- & -- \\
Gaia-BHOI-045 & 40 & 0 & 0 & 5.2 & -- & LPV; all RVS flagged \\
Gaia-BHOI-046 & 50 & 50 & 0 & 5.2 & -- & -- \\
Gaia-BHOI-057 & 26 & 26 & 0 & 5.0 & -- & LPV \\
Gaia-BHOI-059 & 39 & 0 & 1 & 10.0 & SDSS-V/BOSS (1) & -- \\
Gaia-BHOI-065 & 80 & 80 & 1 & 7.9 & RAVE (1) & -- \\
Gaia-BHOI-072 & 10 & 10 & 0 & 4.9 & -- & -- \\
Gaia-BHOI-074 & 19 & 19 & 0 & 2.9 & -- & -- \\
Gaia-BHOI-075 & 27 & 27 & 0 & 4.5 & -- & $F_2/F_1=0.31$ \\
Gaia-BHOI-085 & 20 & 20 & 0 & 5.3 & -- & -- \\
Gaia-BHOI-094 & 22 & 22 & 0 & 5.2 & -- & -- \\
Gaia-BHOI-096 & 53 & 53 & 7 & 22.8 & FEROS (5), NTT/EMMI (2) & EMMI local red. \\
Gaia-BHOI-097 & 10 & 0 & 1 & 6.4 & FEROS (1) & -- \\
Gaia-BHOI-098 & 1 & 0 & 17 & 14.4 & SALT/HRS (16), FEROS (1) & 16 HRS (2019), 1 FEROS (2005) \\
Gaia-BHOI-099 & 0 & 0 & 0 & -- & -- & $G=19.1$, no RVS \\
Gaia-BHOI-104 & 58 & 0 & 4 & 5.2 & UVES (4), CRIRES (6, NIR) & hot-star RVS flag \\
Gaia-BHOI-107 & 20 & 20 & 0 & 4.3 & -- & +6 dbl epochs (alias); LPV \\
Gaia-BHOI-108 & 23 & 23 & 0 & 5.1 & -- & -- \\
Gaia-BHOI-109 & 45 & 45 & 0 & 5.1 & -- & -- \\
Gaia-BHOI-110 & 5 & 0 & 0 & 4.1 & -- & 5 flagged RVS only \\
Gaia-BHOI-111 & 16 & 16 & 0 & 4.5 & -- & -- \\
Gaia-BHOI-123 & 14 & 14 & 1 & 10.1 & RAVE (1) & -- \\
Gaia-BHOI-126 & 29 & 28 & 0 & 4.6 & -- & -- \\
\enddata
\tablecomments{$N_{\rm RVS,tot}$ is the number of Gaia RVS single-lined epochs with a finite velocity; $N_{\rm RVS,val}$ is the subset with \texttt{rv\_validity\_flag=True}; $N_{\rm ext}$ is the number of external optical spectra measured by our RV pipeline. Baseline spans the earliest to latest usable epoch (RVS plus external).}
\end{deluxetable*}

\section{Methods}\label{sec:methods}

\subsection{External radial-velocity measurements}\label{sec:methods:rv}

External optical spectra were measured using a uniform pipeline with two
instrument- and spectral-type-appropriate modes:
\begin{enumerate}
\item \emph{Cross-correlation against MARCS templates} (cool/FGK--M stars,
      304 spectra): spectra are continuum-normalised in $\sim 1200$~\AA{}
      segments via iterative $\sigma$-clipped polynomials after median-filter
      rejection of cosmic rays and sky residuals, with major telluric bands
      (6860--6940, 7590--7700, 8100--8400, 8900--9200~\AA) and strong Balmer
      cores masked. Normalised cross-correlation (CCF) is evaluated over a
      small grid of MARCS synthetic templates \citep[$T_{\rm eff}=3000$--$8000$~K;][]{gustafsson2008}
      broadened by $\mathrm{FWHM}=5$, $15$, and $35$~km\,s$^{-1}$.
\item \emph{Strong-line Gaussian fitting} (hot O/B/A stars, supergiants, and
      emission-line objects, 134 spectra): photospheric absorption lines
      (H$\beta$, H$\gamma$, H$\delta$, He~\textsc{i} $\lambda\lambda 4471,
      5876, 6678$, or Ca~\textsc{ii} triplet where appropriate) are fitted
      locally with Gaussian profiles and combined via weighted medians. For
      the SALT/HRS spectra of BHOI-098 (LSS~1922), circumstellar H$\alpha$
      emission is explicitly excluded and only photospheric absorption lines
      are fitted, yielding $1$--$2$~km\,s$^{-1}$ intra-night repeatability.
\end{enumerate}

Strict care was taken with wavelength scales and barycentric frames
(Appendix~\ref{app:spectra}): FEROS, UVES, HARPS, X-SHOOTER, HERMES, RAVE,
CCD700, SALT/HRS, and NTT/EMMI are treated on an air wavelength scale, while
ESPRESSO, LAMOST, SDSS, DESI, and Gaia RVS are on vacuum wavelengths
(converted consistently via \texttt{PyAstronomy.vactoair2}; \citealp{czesla2019}; confusing air and
vacuum introduces an $\sim 80$~km\,s$^{-1}$ velocity bias). Barycentric
corrections are applied only to topocentric products
(\texttt{SPECSYS=TOPOCENT}), avoiding double-correction of already
heliocentric/barycentric survey products (LAMOST, SDSS, DESI, RAVE, GALAH,
Ond\v{r}ejov). Measurements are assigned quality grades A
($r_{\max}\ge 0.30$), B ($r_{\max}\ge 0.15$), C ($r_{\max}\ge 0.07$), or D
(unreliable; excluded from orbital fits). Spectra whose header pointing
deviates by $>10''$ from the Gaia target (checked via \texttt{OBJECT} names
for offset sky fibres) are rejected.

\subsection{Gaia RVS time convention and validity flags}\label{sec:methods:rvs}

Gaia DR4 publishes RVS transit times \texttt{obs\_time\_rv} as barycentric
TCB days since JD~2455197.5, whereas orbital periastron times
\texttt{t\_periastron} in \texttt{bh\_two\_body\_orbit} are given relative to
the DR4 reference epoch J2017.5 ($\mathrm{JD}=2451545.0+17.5\times365.25=2457936.875$).
Converting both to $\mathrm{MJD}=\mathrm{JD}-2400000.5$ therefore requires
\begin{align}
\mathrm{MJD}_{\rm RVS} &= \texttt{obs\_time\_rv} + 55197.0, \label{eq:mjd_rvs} \\
T_{\rm peri}~[\mathrm{MJD}] &= \texttt{t\_periastron} + 57936.375. \label{eq:tperi}
\end{align}
Using $55197.5$ instead of $55197.0$ introduces a $0.5$~d phase error that is
negligible for $P>200$~d systems ($\Delta\phi<0.0025$) but catastrophic for
short-period binaries: on Gaia~BH4 ($P=1.878$~d), Eq.~(\ref{eq:mjd_rvs})
reduces the RVS residual RMS from $367$~km\,s$^{-1}$ to $23.6$~km\,s$^{-1}$
and recovers $K_{\rm RVS}/K_{\rm cat}=1.000$ (Table~\ref{tab:validation}).

In our primary MCMC Keplerian fits (Table~\ref{tab:rvfit}), we include only
single-lined RVS epochs with \texttt{rv\_validity\_flag=True}. However,
because Gaia's RVS pipeline systematically flags hot stars (and some LPVs)
invalid due to template mismatch even when the relative velocities track the
true orbit \citep{sartoretti2018}, we also perform separate diagnostic
fixed-orbit checks on flagged RVS time series (most notably BHOI-104) and
clearly distinguish them from validated fits.

\subsection{Keplerian orbit fitting}\label{sec:methods:fit}

For each purely astrometric (\texttt{Orbital}) target with sufficient valid
RVS or external RV coverage, we fit the standard single-line Keplerian model
\begin{equation}
V(t) = \gamma + K\left[\cos\left(\nu(t)+\omega\right) + e\cos\omega\right],
\label{eq:kepler}
\end{equation}
where the true anomaly $\nu(t)$ is obtained by solving Kepler's equation from
mean anomaly $M(t)=2\pi(t-T_0)/P$. The free parameters are $(P, T_0, e,
\omega, K, \gamma, \ln\sigma_{\rm jit})$, where $\sigma_{\rm jit}$ is an
intrinsic/systematic RV jitter added in quadrature to the formal velocity
uncertainties. When external RVs are fitted jointly with Gaia RVS
(Gaia-BHOI-042), one constant instrumental zero-point offset
$\Delta v_{\rm ext}$ is included.

Gaussian priors from Gaia's astrometric solution are placed on $(P, T_0, e,
\omega)$ when well constrained by astrometry; for near-circular orbits
(BHOI-096, BHOI-109), where $T_0$ and $\omega$ are strongly degenerate in
astrometry, priors are placed only on $(P, e)$; for the LPV BHOI-042, only
$P$ carries a Gaussian prior (allowing $\omega$ to select the correct branch
of the astrometric $180^\circ$ degeneracy in $\omega$). We verified via
fixed-orbit linear fits on both $\omega$ and $\omega+180^\circ$ that every
fitted target lies on the physically correct $\omega$ branch. Posteriors are
sampled with an affine-invariant Goodman--Weare ensemble MCMC sampler
\citep[32 walkers, 1000--1500 burn-in steps, 3000--3500 production steps,
thinned by 5;][]{foremanmackey2013}. We report posterior medians and 16--84\%
credible intervals, and also perform linear fixed-orbit fits for $(K,\gamma)$
holding $(P,T_0,e,\omega)$ at Gaia's values as a direct check.

\subsection{Mass functions, inclination projection, and consistency criteria}\label{sec:methods:mass}

The spectroscopic RV mass function is
\begin{equation}
f_{\rm RV} = \frac{P K^3 (1-e^2)^{3/2}}{2\pi G} = \frac{M_2^3 \sin^3 i}{(M_1+M_2)^2}.
\label{eq:massfunction}
\end{equation}
In contrast, the Gaia DR4 astrometric mass function published in
\texttt{bh\_two\_body\_orbit} \citep[Eq.~1 of][]{mazeh2026} is
\emph{inclination-free}:
\begin{equation}
\begin{split}
f_{\rm M,a} &= \left(\frac{a_0}{\varpi_{\rm corr}}\right)^3 P_{\rm yr}^{-2} \\
&= \frac{M_2^3}{(M_1+M_2)^2} \left|1 - \frac{F_2/F_1}{q}\right|^3 \left(1 + \frac{F_2}{F_1}\right)^{-3},
\end{split}
\label{eq:fma}
\end{equation}
where $a_0$ is the photocentric semi-major axis, $\varpi_{\rm corr}$ is the
bias-corrected parallax, $q=M_2/M_1$, and $F_2/F_1$ is the $G$-band
secondary-to-primary flux ratio. For a completely dark companion
($F_2/F_1=0$), $f_{\rm RV} = f_{\rm M,a}\sin^3 i$ (and Gaia's published
\texttt{mass\_function\_spectro} in \texttt{AstroSpectroSB1} solutions is
likewise already deprojected by $\sin^3 i$, which we verified directly on
all solid systems).

Therefore, the RV semi-amplitude predicted by a purely astrometric Gaia orbit
under the dark-companion hypothesis is
\begin{equation}
K_{\rm pred} = \left[\frac{2\pi G\, f_{\rm M,a}}{P(1-e^2)^{3/2}}\right]^{1/3} |\sin i|.
\label{eq:kgaia}
\end{equation}
Including the $|\sin i|$ projection factor in Eq.~(\ref{eq:kgaia}) is
critical: omitting it overpredicts $K_{\rm pred}$ by $1/|\sin i|$ and creates
spurious amplitude tensions for face-on or moderately inclined binaries
(e.g.\ Gaia-BHOI-109 at $i=142.2^\circ$ and BHOI-043 at $i=167.1^\circ$).
We propagate asymmetric uncertainties on $K_{\rm pred}$ via Monte Carlo
sampling of Gaia's $(f_{\rm M,a}, i, P, e)$ error intervals, and quantify
agreement using both the amplitude ratio $K_{\rm RV}/K_{\rm pred}$ (or
$K_s/K_a = (f_{\rm M,s}/f_{\rm M,a})^{1/3}$ for \texttt{AstroSpectroSB1}
systems) and the signed tension $z=(K_{\rm RV}-K_{\rm pred})/\sigma_{\rm comb}$
computed with the appropriate one-sided combined $1\sigma$ uncertainty. We
classify orbits with $|z|<2\sigma$ and no contradicting evidence as
\emph{consistent/confirmed}, systems with $2\sigma\le|z|<3\sigma$ as
\emph{mild tension}, and systems with $|z|\ge 3\sigma$ (or high-$F_2/F_1$
photocentric-dilution evidence) as \emph{discrepant}.

\subsection{Non-LTE spectroscopy and broadband SED fitting of hot subdwarfs}\label{sec:methods:sdb}

For the hot-subdwarf primary of Gaia~BH6, which has an archival LAMOST LRS
spectrum ($R\simeq 1800$), atmospheric parameters ($T_{\rm eff}$, $\log g$,
and $\log[n(\mathrm{He})/n(\mathrm{H})]$) are derived by fitting the blue
optical spectrum ($3700$--$5500$~\AA) with the \texttt{XTGRID} package
\citep{2019ASPC..519..117N}, which computes synthetic non-LTE model
atmospheres and spectra using \texttt{TLUSTY} and \texttt{SYNSPEC}
\citep{1995ApJ...439..875H,2007ApJS..169...83L,2017arXiv170601937H}.
To determine the stellar radius $R$ and visual extinction $A_V$, we fit the
broadband optical-to-mid-infrared spectral energy distribution (SED) built
from \emph{Gaia} DR4 \citep[$G$, $G_{\rm BP}$, and $G_{\rm RP}$;][]{gaia2016,2026arXiv261206191G},
APASS \citep[$g, r, i, B, V$;][]{2015AAS...22533616H},
2MASS \citep[$J, H, K_s$;][]{2006AJ....131.1163S}, and
WISE \citep[$W1, W2$;][]{2010AJ....140.1868W}. We set an additional
systematic photometric uncertainty of $0.03$~mag as an uncertainty floor
for each band. Holding $(T_{\rm eff}, \log g,
\log[n(\mathrm{He})/n(\mathrm{H})])$ fixed at the spectroscopic best-fit
values, we interpolate the hydrogen--helium T\"ubingen NLTE Model Atmosphere
Package grid \citep[TMAP Grid~4;][]{2003ASPC..288...31W,2003ASPC..288..103R}
via the Virtual Observatory SED Analyzer \citep[VOSA;][]{2008A&A...492..277B},
scale the flux by $(R/D)^2$, and redden with the \citet{1999PASP..111...63F}
extinction law ($R_V=3.1$; \citealp{1989ApJ...345..245C}) implemented in
\texttt{extinction} \citep{2016zndo....804967B}. A Gaussian prior on distance
$D$ is set from the bias-corrected Gaia DR4 parallax, with flat positive
priors on $R$ and $A_V$. Combining $\log g$ and $R$ yields the spectroscopic
primary mass $M_\star = g R^2 / G$, which is then propagated with Gaia's
astrometric mass function to update $M_{\rm BH}$.

\section{Results}\label{sec:results}

\subsection{Validation on the solid DR4 sample}\label{sec:results:validation}

Before evaluating the uncertain candidates, we tested our ephemeris
convention (Eqs.~\ref{eq:mjd_rvs}--\ref{eq:tperi}) and external RV pipeline
on all eight solid confidence-level-1 systems that have
\texttt{AstroSpectroSB1} solutions. Table~\ref{tab:validation} reports the
recovered RV semi-amplitudes $K_{\rm RVS}$ and $K_{\rm ext}$ obtained by
fitting $(K,\gamma)$ with $(P,T_0,e,\omega)$ fixed to Gaia's catalogue
values.

Across nearly four orders of magnitude in period ($P=1.88$ to $4400$~d) and
over an order of magnitude in amplitude ($K_{\rm cat}=25.2$ to
$318.1$~km\,s$^{-1}$), our pipeline recovers Gaia's published $K_{\rm cat}$
from the epoch RVS data to within $0.0$--$1.9\%$
($K_{\rm RVS}/K_{\rm cat}=0.981$--$1.012$). For Gaia~BH1 (39 quality-A/B
ESPRESSO and X-SHOOTER spectra) and Gaia~BH2 (47 FEROS spectra), our external
RV pipeline independently recovers $K_{\rm cat}$ to within $2.4\%$ and
$4.0\%$, with median systemic-velocity offsets of only $-0.08$ and
$-0.11$~km\,s$^{-1}$, respectively; the single quality-B UVES spectrum of
Gaia~BH3 agrees within $+1.4$~km\,s$^{-1}$. This confirms that our time
conventions, Keplerian solver, and cross-correlation zero points are accurate
and unbiased.

\begin{deluxetable*}{lrrrrrrrrr}
\tabletypesize{\scriptsize}
\tablecaption{Validation of the RV and ephemeris pipeline on the eight solid (\texttt{AstroSpectroSB1}) Gaia DR4 BH systems.\label{tab:validation}}
\tablehead{
\colhead{Name} & \colhead{$P$} & \colhead{$K_{\rm cat}$} & \colhead{$\gamma_{\rm cat}$} & \colhead{$N_{\rm RVS}$} & \colhead{$K_{\rm RVS}$} & \colhead{$K_{\rm RVS}/K_{\rm cat}$} & \colhead{RMS$_{\rm RVS}$} & \colhead{$N_{\rm ext}$} & \colhead{$K_{\rm ext}/K_{\rm cat}$} \\
\colhead{} & \colhead{(d)} & \colhead{(km\,s$^{-1}$)} & \colhead{(km\,s$^{-1}$)} & \colhead{} & \colhead{(km\,s$^{-1}$)} & \colhead{} & \colhead{(km\,s$^{-1}$)} & \colhead{(A/B)} & \colhead{}}
\startdata
Gaia-BH1 & 185.42 & 65.42 & 48.35 & 24 & $65.82 \pm 6.98$ & 1.006 & 15.35 & 39 & 1.024 \\
Gaia-BH2 & 1276.85 & 25.21 & -4.28 & 22 & $24.75 \pm 0.93$ & 0.981 & 1.31 & 47 & 1.040 \\
Gaia-BH3 & 4399.63 & 55.94 & -356.95 & 17 & $56.61 \pm 0.63$ & 1.012 & 1.52 & 1 & $\Delta v=+1.4$ \\
Gaia-BH4 & 1.88 & 318.06 & -6.54 & 26 & $318.03 \pm 2.96$ & 1.000 & 23.58 & 0 & \nodata \\
Gaia-BH12 & 1790.25 & 37.83 & -5.57 & 60 & $37.71 \pm 0.67$ & 0.997 & 3.44 & 0 & \nodata \\
Gaia-BH15 & 2620.75 & 56.81 & -81.67 & 16 & $56.91 \pm 0.69$ & 1.002 & 1.85 & 0 & \nodata \\
Gaia-BH17 & 21.65 & 114.94 & 6.72 & 40 & $114.18 \pm 2.48$ & 0.993 & 46.34 & 0 & \nodata \\
Gaia-BH26 & 1984.44 & 27.16 & 41.74 & 34 & $27.18 \pm 1.11$ & 1.001 & 5.99 & 0 & \nodata \\
\enddata
\tablecomments{Fixed-orbit recovery tests using the exact Gaia DR4 time convention ($\mathrm{MJD}_{\rm RVS}=\texttt{obs\_time\_rv}+55197.0$, $T_{\rm peri}=t_{\rm peri}+57936.375$). $K_{\rm RVS}$ and $K_{\rm ext}$ are linear fits for $(K,\gamma)$ with $(P,T_0,e,\omega)$ fixed to the Gaia solution. Across all eight systems ($P=1.88$--$4400$~d), $K_{\rm RVS}/K_{\rm cat}$ lies within 0.981--1.012. For Gaia~BH1 (ESPRESSO/X-SHOOTER) and BH2 (FEROS), our external RV pipeline recovers $K_{\rm cat}$ within 2.4--4.0\% with median zero-point offsets of $-0.1$~km\,s$^{-1}$; for Gaia~BH3, the single quality-B UVES spectrum agrees within $+1.4$~km\,s$^{-1}$.}
\end{deluxetable*}

\subsection{Independent Keplerian RV fits to \texttt{Orbital} candidates}\label{sec:results:fits}

\begin{figure*}[tbp]
\centering
\includegraphics[width=0.95\textwidth,height=0.78\textheight,keepaspectratio]{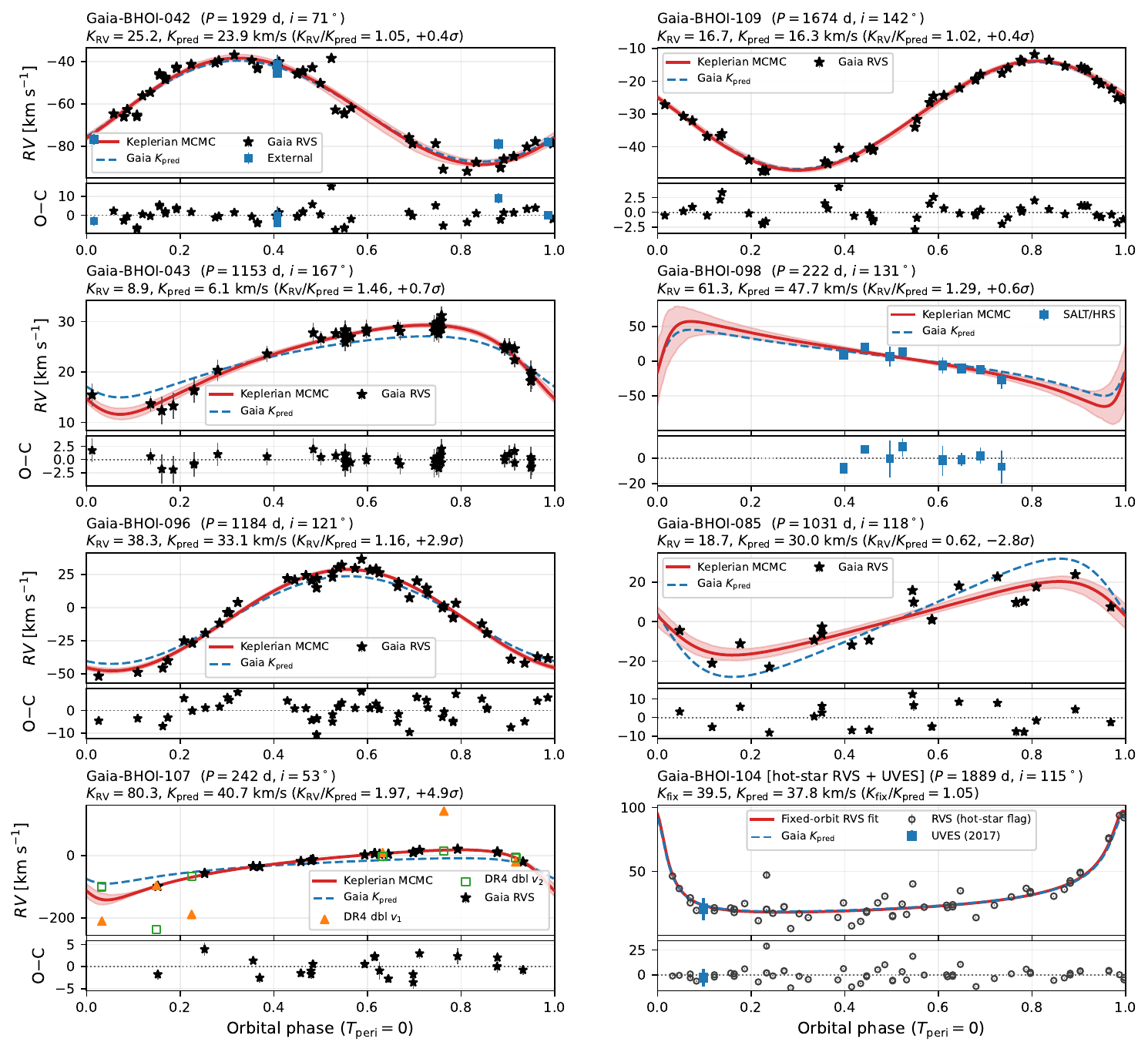}
\caption{Phase-folded Keplerian RV fits for the \Nfitprim{} primary
confidence-level-2 \texttt{Orbital} targets plus the diagnostic hot-star
RVS + UVES check on Gaia-BHOI-104 (bottom right). Black stars show valid Gaia
RVS epochs, blue squares show external spectra (Ond\v{r}ejov/HERMES for
BHOI-042; SALT/HRS for BHOI-098; UVES for BHOI-104), and open grey circles in
BHOI-104 show hot-star-flagged RVS epochs. In BHOI-107, orange triangles and
open green squares mark the 6 \texttt{rvs\_epoch\_parameters\_double} RVS
entries (excluded from the single-lined fit as spurious Ca~\textsc{ii}--Paschen
aliases; Sect.~\ref{sec:discussion:rvs}). Red solid curves and shaded bands show the MCMC
median and 16--84\% credible intervals; blue dashed curves show the
inclination-projected Gaia astrometric prediction $K_{\rm pred}$
(Eq.~\ref{eq:kgaia}). Lower sub-panels show residuals (O$-$C).}
\label{fig:rvfits}
\end{figure*}

Among the 17 purely astrometric (\texttt{Orbital}) confidence-level-2
candidates, \Nfitprim{} have well-sampled, validated RV curves suitable for
full MCMC Keplerian fitting: six from valid Gaia RVS epochs (Gaia-BHOI-042,
043, 085, 096, 107, and 109, with 5 external spectra added for BHOI-042) and
one from our newly incorporated 16 SALT/HRS spectra (Gaia-BHOI-098 /
LSS~1922). Three additional targets (Gaia-BHOI-072, 074, and 111) have 10--19
valid RVS epochs with high noise or poor phase coverage; we report them
separately as exploratory fits. Table~\ref{tab:rvfit} presents all ten fits,
and Figure~\ref{fig:rvfits} displays the phase-folded RV curves for the
\Nfitprim{} primary targets plus our diagnostic fit to the hot-star-flagged
RVS epochs and UVES spectra of Gaia-BHOI-104.

\begin{deluxetable*}{lrrrrrrrrrrrr}
\tabletypesize{\scriptsize}
\tablecaption{Independent Keplerian RV fits for confidence-level-2 purely astrometric (\texttt{Orbital}) candidates, compared against the inclination-projected Gaia prediction $K_{\rm pred}$ (Eq.~\ref{eq:kgaia}).\label{tab:rvfit}}
\tablehead{
\colhead{ID} & \colhead{$N_{\rm RVS}/N_{\rm ext}$} & \colhead{$P$} & \colhead{$e$} & \colhead{$K_{\rm RV}$} & \colhead{$\gamma$} & \colhead{Jitter} & \colhead{$i$} & \colhead{$K_{\rm pred}$} & \colhead{$K_{\rm RV}/K_{\rm pred}$} & \colhead{$z$} & \colhead{$f_{\rm RV}/\sin^3 i$ ($f_{\rm M,a}$)} & \colhead{RMS} \\
\colhead{} & \colhead{} & \colhead{(d)} & \colhead{} & \colhead{(km\,s$^{-1}$)} & \colhead{(km\,s$^{-1}$)} & \colhead{(km\,s$^{-1}$)} & \colhead{($^\circ$)} & \colhead{(km\,s$^{-1}$)} & \colhead{} & \colhead{($\sigma$)} & \colhead{($M_\odot$)} & \colhead{(km\,s$^{-1}$)}}
\startdata
\multicolumn{13}{c}{\textit{Primary fits (well-sampled RV curves)}} \\
Gaia-BHOI-042 & 47/5 & $1929.2 \pm 33.1$ & $0.036 \pm 0.031$ & $25.25 \pm 0.93$ & $-63.0 \pm 0.7$ & 4.39 & $71.0 \pm 2.2$ & $23.9 \pm 3.1$ & 1.05 & $+0.4$ & 3.81 (3.50) & 4.13 \\
Gaia-BHOI-043 & 46/0 & $1153.3 \pm 6.4$ & $0.318 \pm 0.026$ & $8.85 \pm 0.58$ & $22.3 \pm 0.3$ & 0.06 & $167.1 \pm 8.7$ & $6.1 \pm 3.8$ & 1.46 & $+0.7$ & 6.22 (2.02) & 0.97 \\
Gaia-BHOI-085 & 20/0 & $1030.8 \pm 9.7$ & $0.318 \pm 0.068$ & $18.66 \pm 2.55$ & $1.3 \pm 1.6$ & 6.74 & $117.5 \pm 2.2$ & $30.0 \pm 3.4$ & 0.62 & $-2.8$ & 0.84 (3.47) & 6.31 \\
Gaia-BHOI-096 & 53/0 & $1184.3 \pm 3.9$ & $0.020 \pm 0.013$ & $38.33 \pm 1.05$ & $-8.7 \pm 0.7$ & 4.89 & $121.0 \pm 0.8$ & $33.1 \pm 1.4$ & 1.16 & $+2.9$ & 10.96 (7.10) & 4.71 \\
Gaia-BHOI-098 & 0/16 & $221.9 \pm 0.8$ & $0.659 \pm 0.130$ & $61.29^{+29.05}_{-17.28}$ & $3.4 \pm 4.3$ & 5.48 & $131.2 \pm 5.9$ & $47.7 \pm 11.2$ & 1.29 & $+0.6$ & 5.31 (2.93) & 5.52 \\
Gaia-BHOI-107 & 20/0 & $242.1 \pm 0.4$ & $0.507 \pm 0.040$ & $80.25 \pm 7.93$ & $-36.5 \pm 2.1$ & 2.13 & $53.3 \pm 3.6$ & $40.7 \pm 3.7$ & 1.97 & $+4.9$ & 16.28 (2.55) & 2.10 \\
Gaia-BHOI-109 & 45/0 & $1673.6 \pm 14.4$ & $0.020 \pm 0.013$ & $16.70 \pm 0.34$ & $-30.6 \pm 0.2$ & 1.49 & $142.2 \pm 1.8$ & $16.3 \pm 0.9$ & 1.02 & $+0.4$ & 3.51 (3.31) & 1.42 \\
\hline
\multicolumn{13}{c}{\textit{Exploratory fits (sparse or high-noise RVS epochs; $K_{\rm RV}$ weakly constrained)}} \\
Gaia-BHOI-072 & 10/0 & $1464.2 \pm 41.7$ & $0.110 \pm 0.050$ & $6.43^{+7.22}_{-4.56}$ & $60.9 \pm 5.8$ & 16.80 & $23.5 \pm 7.4$ & $9.7 \pm 3.1$ & 0.67 & $-0.4$ & 0.68 (2.12) & 15.10 \\
Gaia-BHOI-074 & 19/0 & $546.8 \pm 1.4$ & $0.462 \pm 0.034$ & $27.77 \pm 3.52$ & $47.4 \pm 2.4$ & 8.76 & $144.7 \pm 3.1$ & $22.5 \pm 2.0$ & 1.23 & $+1.3$ & 4.38 (2.41) & 9.07 \\
Gaia-BHOI-111 & 16/0 & $1044.0 \pm 5.4$ & $0.815 \pm 0.050$ & $25.66^{+29.16}_{-16.75}$ & $11.4 \pm 6.8$ & 17.41 & $21.3 \pm 15.1$ & $16.2 \pm 10.8$ & 1.58 & $+0.5$ & 9.58 (2.01) & 24.23 \\
\enddata
\tablecomments{Posterior medians and $1\sigma$ (16--84\%) uncertainties from MCMC fits with Gaussian priors on the Gaia astrometric orbital elements ($P$, $e$, $K_{\rm RV}$, $\gamma$; see Sect.~\ref{sec:methods:fit}); the inclination $i$ and its $1\sigma$ uncertainty are taken from the Gaia DR4 astrometric solution. Jitter and RMS denote the posterior-median nuisance scatter term and the best-fit residual RMS, respectively. $K_{\rm pred}$ is the RV semi-amplitude implied by Gaia's inclination-free astrometric mass function $f_{\rm M,a}$ multiplied by $|\sin i|$ (Eq.~\ref{eq:kgaia}), with 16--84\% uncertainties propagated via Monte Carlo sampling of $(f_{\rm M,a}, i, P, e)$. $z=(K_{\rm RV}-K_{\rm pred})/\sigma_{\rm comb}$ measures the signed tension using the one-sided combined uncertainty. $f_{\rm RV}/\sin^3 i$ is the deprojected spectroscopic mass function directly comparable to $f_{\rm M,a}$ (in parentheses). For Gaia-BHOI-098 (16 SALT/HRS spectra), the fixed-orbit fit gives $K_{\rm fix}=46.1\pm4.9$~km\,s$^{-1}$ ($K_{\rm fix}/K_{\rm pred}=0.97\pm0.10$). For Gaia-BHOI-107, only the 20 single-lined RVS epochs (verified on both Ca~\textsc{ii} and isolated Pa14) are fitted, while the 6 rows in \texttt{rvs\_epoch\_parameters\_double} are excluded as spurious Ca~\textsc{ii}--Paschen CCF aliases (Sect.~\ref{sec:discussion:rvs}); the $+4.9\sigma$ excess $K_{\rm RV}/K_{\rm pred}=1.97$ indicates photocentric dilution by a luminous secondary (or astrometric bias).}
\end{deluxetable*}

Once the $|\sin i|$ projection factor is applied, the \Nfitprim{} primary
fits separate cleanly into two groups:
\begin{itemize}
\item \emph{Four confirmed orbits ($|z|<1\sigma$):}
      \textbf{Gaia-BHOI-042} ($K_{\rm RV}/K_{\rm pred}=1.05$, $+0.4\sigma$),
      \textbf{Gaia-BHOI-109} ($1.02$, $+0.4\sigma$, RMS $1.42$~km\,s$^{-1}$),
      \textbf{Gaia-BHOI-043} ($1.46$, $+0.7\sigma$, RMS $0.97$~km\,s$^{-1}$,
      nearly face-on at $i=167.1^\circ\pm8.7^\circ$), and
      \textbf{Gaia-BHOI-098 / LSS~1922} ($1.29$, $+0.6\sigma$ from MCMC;
      fixed-orbit $K_{\rm fix}/K_{\rm pred}=0.97\pm0.10$, RMS
      $5.5$~km\,s$^{-1}$ from 16 SALT/HRS spectra).
      In addition, the 58 hot-star-flagged RVS epochs and 4 UVES spectra of
      \textbf{Gaia-BHOI-104} independently trace its $1889$~d orbit with
      $K_{\rm fix}/K_{\rm pred}=1.05$ (RMS $6.6$~km\,s$^{-1}$).
\item \emph{Three amplitude discrepancies with physically distinct signs:}
      \textbf{Gaia-BHOI-107} exhibits $K_{\rm RV}=80.3^{+8.7}_{-7.1}$
      vs.\ $K_{\rm pred}=40.7^{+3.8}_{-3.6}$~km\,s$^{-1}$
      ($K_{\rm RV}/K_{\rm pred}=1.97$, $+4.9\sigma$) from its 20 verified
      single-lined RVS epochs, indicating strong astrometric photocentric
      dilution by a luminous companion (while its 6
      \texttt{rvs\_epoch\_parameters\_double} rows are spurious CCF aliases;
      Sect.~\ref{sec:discussion:rvs});
      \textbf{Gaia-BHOI-096} ($G=6.16$, HD~100198) shows a modest $+2.9\sigma$
      excess ($K_{\rm RV}/K_{\rm pred}=1.16$); and
      \textbf{Gaia-BHOI-085} exhibits a $-2.8\sigma$ RV deficit
      ($K_{\rm RV}/K_{\rm pred}=0.62$, jitter $6.7$~km\,s$^{-1}$).
\end{itemize}

\subsection{Global consistency across the catalogue}\label{sec:results:consistency}

\begin{figure*}[htbp]
\centering
\includegraphics[width=0.90\textwidth]{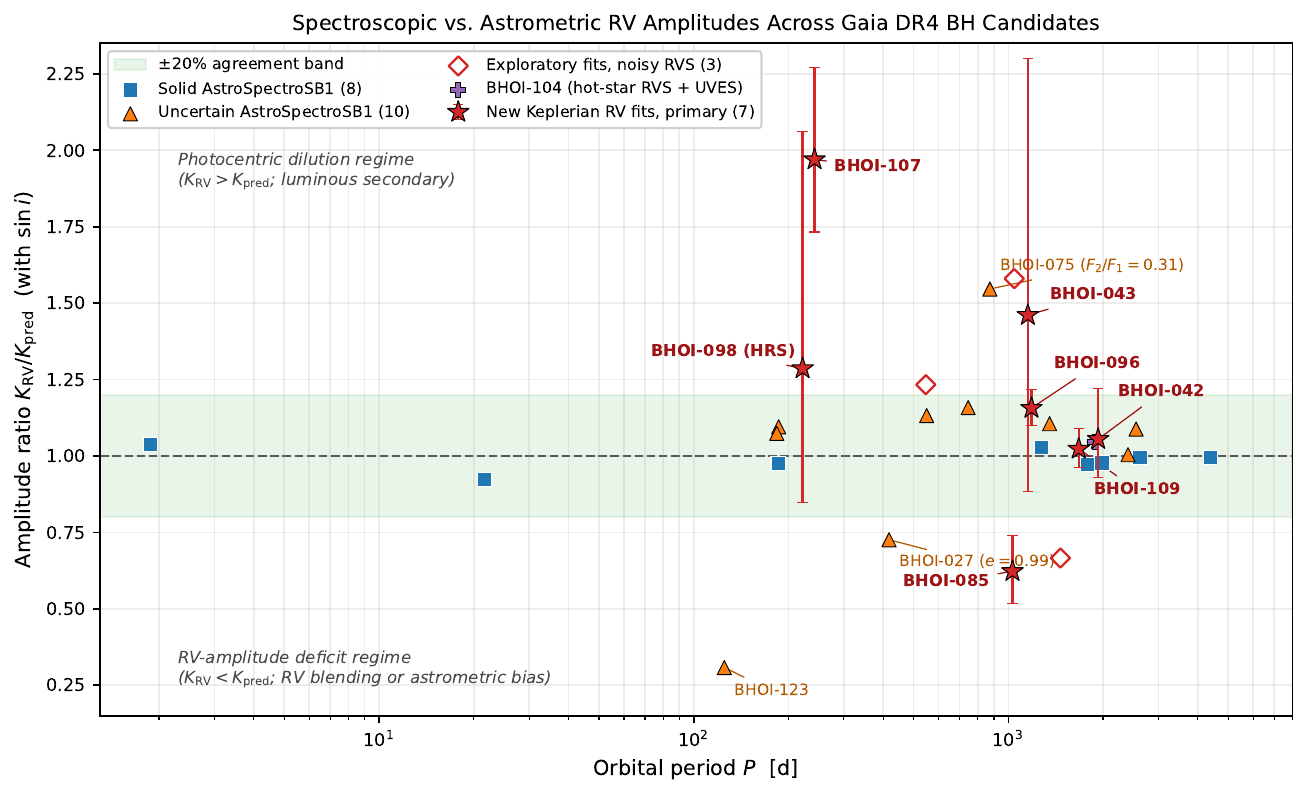}
\caption{Spectroscopic-to-astrometric RV amplitude ratio $K_{\rm RV}/K_{\rm pred}$
(including the $|\sin i|$ factor) versus orbital period $P$. Blue squares show
the eight solid \texttt{AstroSpectroSB1} systems; orange triangles show the
ten confidence-level-2 \texttt{AstroSpectroSB1} systems; red stars with
propagated $1\sigma$ error bars show our \Nfitprim{} primary MCMC fits to
confidence-level-2 \texttt{Orbital} targets; open red diamonds show the
\Nfitexpl{} noisy exploratory fits; and the purple cross marks the hot-star
RVS + UVES diagnostic for BHOI-104. The green band marks $\pm 20\%$ around
unity. Systems well above unity (BHOI-107, BHOI-075, and mildly BHOI-096) lie
in the astrometric photocentric-dilution regime ($F_2/F_1>0$), whereas
systems below unity (BHOI-085, BHOI-123, BHOI-027) show RV-amplitude deficits.}
\label{fig:kratio}
\end{figure*}

Figure~\ref{fig:kratio} synthesises the spectroscopic-to-astrometric
amplitude ratio across the entire verifiable DR4 sample: the 8 solid
\texttt{AstroSpectroSB1} validation targets, the 10 confidence-level-2
\texttt{AstroSpectroSB1} targets (plotted via
$K_s/K_a = (f_{\rm M,s}/f_{\rm M,a})^{1/3}$), our \Nfitprim{} primary and
\Nfitexpl{} exploratory Keplerian fits, and the BHOI-104 diagnostic.

The solid validation systems cluster tightly around unity
($K_s/K_a=0.97$--$1.04$, with only Gaia~BH17 slightly lower at $0.92$).
Among the 10 confidence-level-2 \texttt{AstroSpectroSB1} systems, seven
(BHOI-037, 041, 044, 046, 057, 094, and 126) likewise sit cleanly within
$K_s/K_a=1.00$--$1.16$ with small RVS residuals ($0.4$--$3.9$~km\,s$^{-1}$),
while three stand out: \textbf{Gaia-BHOI-075} lies at $K_s/K_a=1.55$ alongside
a high NSS flux ratio ($F_2/F_1=0.31$), matching BHOI-107 in the
photocentric-dilution regime ($K_{\rm RV}>K_{\rm pred}$); whereas
\textbf{Gaia-BHOI-027} ($e=0.990$, $K_s/K_a=0.73$, LAMOST offset
$-25$~km\,s$^{-1}$) and \textbf{Gaia-BHOI-123} ($K_s/K_a=0.31$) fall in the
RV-deficit regime alongside BHOI-085.

\subsection{Primary Keplerian RV fits to purely astrometric candidates}\label{sec:targets:fit}

These seven confidence-level-2 \texttt{Orbital} candidates have well-sampled RV curves (six from valid Gaia RVS epochs, one from SALT/HRS) that permit an independent MCMC Keplerian fit (Table~\ref{tab:rvfit}; Fig.~\ref{fig:rvfits}).

\subsubsection{Gaia-BHOI-042 (Gaia DR4 \texttt{2013448099637948672})}\label{sec:BHOI-042}

\noindent\textbf{Gaia solution.} Gaia DR4 lists an \texttt{Orbital} solution with $P=2092.96$~d and $e=0.054$. The astrometric mass function is $f_{\rm M,a}=3.50$~$M_\odot$ (2.32--4.90, orbit significance 5.1$\sigma$), with inclination $i=71.0^\circ \pm 2.2^\circ$. The star lies at $d=3.17$~kpc with $G=8.01$. No NSS component masses are published. Classified as long period variable by the Gaia variability pipeline.

\noindent\textbf{RV verification.} The 47 Gaia RVS epochs plus 5 external spectra (4 Ond\v{r}ejov/CCD700 and 1 Mercator/HERMES in 2024) clearly trace the $\sim 1929$~d orbit with $K_{\rm RV}=25.25\pm0.93$~km\,s$^{-1}$, agreeing closely with $K_{\rm pred}=23.9^{+3.1}_{-3.2}$~km\,s$^{-1}$ ($K_{\rm RV}/K_{\rm pred}=1.05$, $+0.4\sigma$; $f_{\rm RV}/\sin^3 i = 3.81$ vs.\ $f_{\rm M,a}=3.50\,M_\odot$). Because the star is flagged as an LPV and exhibits a jitter of $4.4$~km\,s$^{-1}$, stellar pulsation contributes to the scatter, but the large coherent RV amplitude confirms the Gaia astrometric orbit.

\subsubsection{Gaia-BHOI-109 (Gaia DR4 \texttt{5865791558052015872})}\label{sec:BHOI-109}

\noindent\textbf{Gaia solution.} Gaia DR4 lists an \texttt{Orbital} solution with $P=1695.20$~d and $e=0.021$. The astrometric mass function is $f_{\rm M,a}=3.31$~$M_\odot$ (2.92--3.76, orbit significance 39.4$\sigma$), with inclination $i=142.2^\circ \pm 1.8^\circ$. The star lies at $d=2.65$~kpc with $G=8.39$. The NSS table gives $M_1=13.09$~$M_\odot$ without an $M_2$ estimate.

\noindent\textbf{RV verification.} The 45 Gaia RVS epochs define an exceptionally clean circular orbit (RMS $1.42$~km\,s$^{-1}$, jitter $1.49$~km\,s$^{-1}$) with $K_{\rm RV}=16.70\pm0.34$~km\,s$^{-1}$. Once the Gaia inclination $i=142.2^\circ$ ($\sin i=0.613$) is properly applied, $K_{\rm pred}=16.32^{+0.96}_{-0.93}$~km\,s$^{-1}$, yielding $K_{\rm RV}/K_{\rm pred}=1.02$ ($+0.4\sigma$) and $f_{\rm RV}/\sin^3 i=3.51$ vs.\ $f_{\rm M,a}=3.31\,M_\odot$. This is the cleanest RV confirmation among the newly fitted \texttt{Orbital} targets; with $M_1=13.1\,M_\odot$, the inferred unseen mass is $M_2\approx13.5\,M_\odot$, so optical spectroscopy to test for a luminous massive companion is high priority.

\subsubsection{Gaia-BHOI-043 (Gaia DR4 \texttt{2018257256114218752})}\label{sec:BHOI-043}

\noindent\textbf{Gaia solution.} Gaia DR4 lists an \texttt{Orbital} solution with $P=1149.64$~d and $e=0.320$. The astrometric mass function is $f_{\rm M,a}=2.02$~$M_\odot$ (1.63--2.53, orbit significance 34.3$\sigma$), with inclination $i=167.1^\circ \pm 8.7^\circ$. The star lies at $d=4.21$~kpc with $G=12.73$. The NSS table gives $M_1=6.44$~$M_\odot$ without an $M_2$ estimate.

\noindent\textbf{RV verification.} The 46 Gaia RVS epochs yield a razor-sharp Keplerian curve (RMS $0.97$~km\,s$^{-1}$, jitter $0.06$~km\,s$^{-1}$) with $K_{\rm RV}=8.85\pm0.58$~km\,s$^{-1}$ and $e=0.318$. Because the orbit is nearly face-on ($i=167.1^\circ\pm8.7^\circ$, $\sin i=0.223$), the astrometric prediction is $K_{\rm pred}=6.06^{+3.92}_{-3.74}$~km\,s$^{-1}$, so the RV amplitude lies comfortably within $+0.7\sigma$ of the Gaia orbit ($K_{\rm RV}/K_{\rm pred}=1.46$). Combining the precise $K_{\rm RV}$ with $f_{\rm M,a}=2.02\,M_\odot$ tightens the inclination to $i\approx161^\circ$ ($\sim0.7\sigma$ from the astrometric median) and supports a massive companion ($M_2\sim10$--$14\,M_\odot$ for $M_1=6.4\,M_\odot$).

\subsubsection{Gaia-BHOI-098 (Gaia DR4 \texttt{5350445548988371456})}\label{sec:BHOI-098}

\noindent\textbf{Gaia solution.} Gaia DR4 lists an \texttt{Orbital} solution with $P=221.94$~d and $e=0.609$. The astrometric mass function is $f_{\rm M,a}=2.93$~$M_\odot$ (1.74--4.62, orbit significance 6.6$\sigma$), with inclination $i=131.2^\circ \pm 5.9^\circ$. The star lies at $d=3.54$~kpc with $G=10.14$. No NSS component masses are published. Classified as long period variable by the Gaia variability pipeline.

\noindent\textbf{RV verification.} Gaia-BHOI-098 is the known hydrogen-deficient / extreme helium supergiant binary LSS~1922 (CPD$-58^\circ 2721$; \citealp{morrison1987}). Its Gaia RVS data contain only a single flagged outlier ($-569$~km\,s$^{-1}$), but our compilation adds 16 official MIDAS-reduced SALT/HRS spectra obtained over 8 nights in 2019 April--July (phase $\phi=0.40$--$0.73$, inside the Gaia DR4 baseline), plus one 2005 FEROS spectrum. The HRS photospheric velocities decrease smoothly from $+20$~km\,s$^{-1}$ to $-27$~km\,s$^{-1}$, matching the Gaia phase and slope: a fixed-orbit fit gives $K_{\rm fix}=46.1\pm4.9$~km\,s$^{-1}$ ($K_{\rm fix}/K_{\rm pred}=0.97\pm0.10$, RMS $6.3$~km\,s$^{-1}$), while the full MCMC with Gaia priors gives $K_{\rm RV}=61.3^{+29.1}_{-17.3}$~km\,s$^{-1}$ ($+0.6\sigma$ from $K_{\rm pred}=47.7^{+12.7}_{-9.7}$~km\,s$^{-1}$, RMS $5.5$~km\,s$^{-1}$). The single 2005 FEROS epoch ($-47.1$~km\,s$^{-1}$, 23.5 cycles earlier) is consistent with the periastron RV minimum if $P\approx220.2$~d ($-2.3\sigma$ from Gaia's $221.94\pm0.76$~d). Thus the Gaia orbit is independently confirmed, though as an evolved stripped/HdB system (like $\upsilon$~Sgr) a luminous accreting or Be companion must be tested before claiming a BH.

\subsubsection{Gaia-BHOI-096 (Gaia DR4 \texttt{5334418414698679936})}\label{sec:BHOI-096}

\noindent\textbf{Gaia solution.} Gaia DR4 lists an \texttt{Orbital} solution with $P=1186.28$~d and $e=0.007$. The astrometric mass function is $f_{\rm M,a}=7.10$~$M_\odot$ (6.29--8.04, orbit significance 111.8$\sigma$), with inclination $i=121.0^\circ \pm 0.8^\circ$. The star lies at $d=3.03$~kpc with $G=6.16$. The NSS table gives $M_1=33.03$~$M_\odot$ without an $M_2$ estimate.

\noindent\textbf{RV verification.} This brightest candidate in the sample ($G=6.16$, HD~100198, A3~Ia supergiant) has 53 valid RVS epochs (plus 5 archival FEROS and 2 locally reduced NTT/EMMI spectra). Fitting the 53 RVS epochs yields $P=1184.3\pm3.9$~d, $e=0.020$, and $K_{\rm RV}=38.33\pm1.05$~km\,s$^{-1}$ (RMS $4.71$~km\,s$^{-1}$). Accounting for $i=121.0^\circ\pm0.8^\circ$ ($\sin i=0.857$), the Gaia astrometric prediction is $K_{\rm pred}=33.14^{+1.43}_{-1.36}$~km\,s$^{-1}$, so $K_{\rm RV}$ is $16\%$ ($+2.9\sigma$) \emph{larger} than predicted ($f_{\rm RV}/\sin^3 i=10.96$ vs.\ $f_{\rm M,a}=7.10\,M_\odot$). In our Gaia RVS epoch spectra (Fig.~\ref{fig:rvs_diag}), both Ca~\textsc{ii} and Paschen lines are present (their $100$--$160$~km\,s$^{-1}$ spacing produces apparent double troughs at $R\approx11\,500$, not an SB2). A $16\%$ excess of $K_{\rm RV}$ over $K_{\rm pred}$ is naturally explained by either mild photocentric dilution ($F_2/F_1\sim0.1$ from a luminous massive companion around this $M_1\approx33\,M_\odot$ supergiant) or a $\sim15\%$ parallax/astrometric-amplitude systematic at $G=6.2$.

\subsubsection{Gaia-BHOI-085 (Gaia DR4 \texttt{5241913370370766848})}\label{sec:BHOI-085}

\noindent\textbf{Gaia solution.} Gaia DR4 lists an \texttt{Orbital} solution with $P=1031.03$~d and $e=0.328$. The astrometric mass function is $f_{\rm M,a}=3.47$~$M_\odot$ (2.54--4.81, orbit significance 17.3$\sigma$), with inclination $i=117.5^\circ \pm 2.2^\circ$. The star lies at $d=5.65$~kpc with $G=11.71$. The NSS mass table gives $M_1=4.44$~$M_\odot$ and $M_2=8.32$~$M_\odot$ (7.02--9.95).

\noindent\textbf{RV verification.} The 20 Gaia RVS epochs yield $K_{\rm RV}=18.66\pm2.55$~km\,s$^{-1}$ with substantial scatter (jitter $6.74$~km\,s$^{-1}$, RMS $6.31$~km\,s$^{-1}$). Compared against $K_{\rm pred}=30.0^{+3.7}_{-3.0}$~km\,s$^{-1}$ ($i=117.5^\circ$, $\sin i=0.887$), the RV amplitude is $38\%$ lower ($K_{\rm RV}/K_{\rm pred}=0.62$, $-2.8\sigma$; $f_{\rm RV}/\sin^3 i=0.84$ vs.\ $f_{\rm M,a}=3.47\,M_\odot$). Unlike BHOI-096 and BHOI-107, this is a true \emph{RV-amplitude deficit} that cannot be explained by photocentric dilution alone; it points to line blending by a luminous companion, intrinsic variability/noise in the 20 RVS epochs, or an overestimated astrometric orbit, making BHOI-085 a prime target for high-resolution follow-up.

\subsubsection{Gaia-BHOI-107 (Gaia DR4 \texttt{5858879379518839168})}\label{sec:BHOI-107}

\noindent\textbf{Gaia solution.} Gaia DR4 lists an \texttt{Orbital} solution with $P=243.04$~d and $e=0.399$. The astrometric mass function is $f_{\rm M,a}=2.55$~$M_\odot$ (2.06--3.15, orbit significance 19.9$\sigma$), with inclination $i=53.3^\circ \pm 3.6^\circ$. The star lies at $d=3.93$~kpc with $G=10.40$. The NSS table gives $M_1=10.94$~$M_\odot$ without an $M_2$ estimate. Classified as long period variable by the Gaia variability pipeline.

\begin{figure*}[t]
\centering
\includegraphics[width=0.95\textwidth]{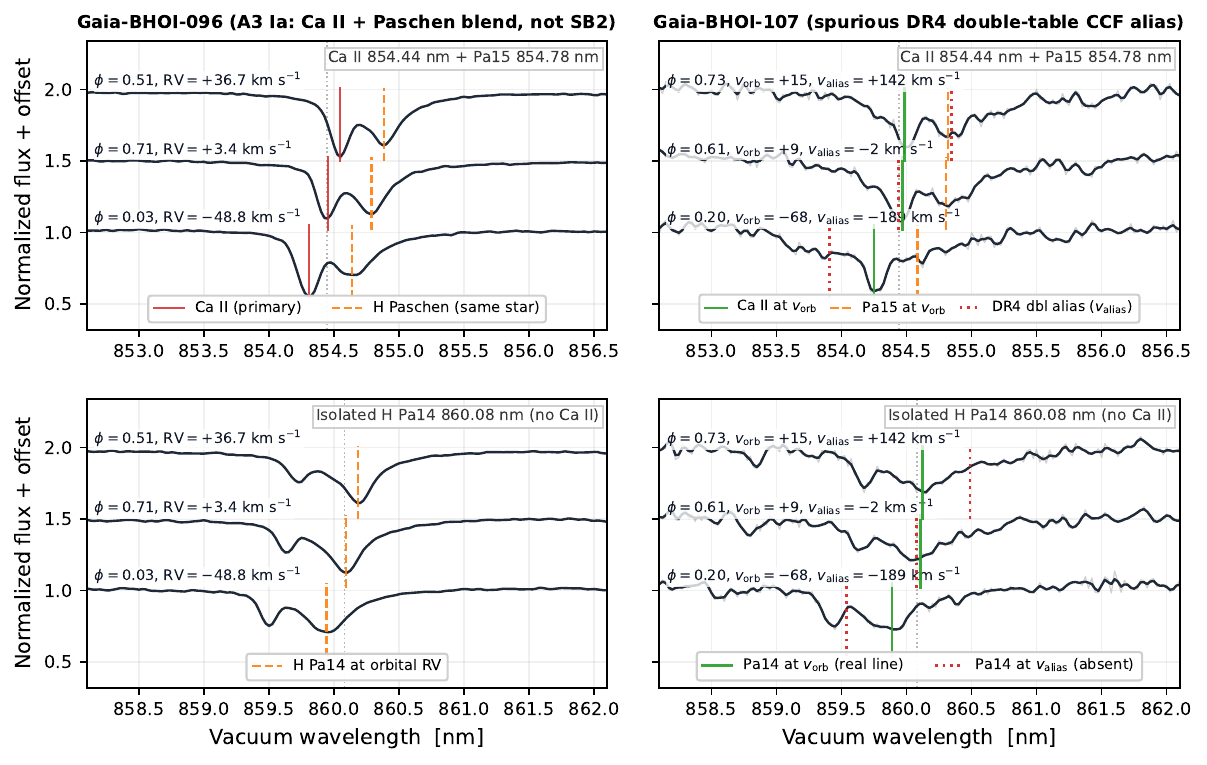}
\caption{Diagnostic comparison of Gaia DR4 RVS epoch spectra around the Ca~\textsc{ii} $854.44$~nm + Pa15 $854.78$~nm blend (top) and the isolated hydrogen Pa14 $860.08$~nm line (bottom; no adjacent Ca~\textsc{ii} line, vacuum wavelengths; vertical dotted lines mark rest wavelengths). Light grey curves show raw RVS fluxes and dark curves show lightly 3-point smoothed fluxes, vertically offset by orbital phase. \textit{Left:} Gaia-BHOI-096 (A3~Ia supergiant) at three high-S/N epochs spanning its full RV excursion ($-48.8$ to $+36.7$~km\,s$^{-1}$); Ca~\textsc{ii} (red solid) and H Paschen (orange dashed) remain locked at fixed separation and move together, producing an apparent double-trough profile at $854$~nm while isolated Pa14 shows a single trough, confirming it is \emph{not} an SB2. \textit{Right:} Gaia-BHOI-107 at three epochs from \texttt{rvs\_epoch\_parameters\_double}, demonstrating that the automated double-lined pipeline is tricked by the same Ca~\textsc{ii}--Paschen coexistence: one velocity ($v_{\rm orb}$, green solid) tracks the true $243$~d orbit (matching both Ca~\textsc{ii} and Pa15 at orange dashed), whereas the second velocity ($v_{\rm alias}$, red dotted, offset by $\pm 121$--$127$~km\,s$^{-1}$) aligns with Pa15 at $\phi=0.73$ and shows no corresponding absorption trough at isolated Pa14 (bottom right), ruling out genuine antiphased SB2 splitting at these velocities.}
\label{fig:rvs_diag}
\end{figure*}

\noindent\textbf{RV verification.} Gaia-BHOI-107 is a luminous hot star ($(G_{\rm BP}-G_{\rm RP})_0=-0.08$, $M_{G,0}=-5.68$) with 20 valid single-lined RVS epochs plus 6 entries in \texttt{rvs\_epoch\_parameters\_double} (all with \texttt{rv\_assumed\_sb2=False}). Direct inspection of the 20 single-lined epoch spectra confirms that both the Ca~\textsc{ii} triplet and the isolated hydrogen Pa14 ($860.08$~nm) line move coherently across $\sim 120$~km\,s$^{-1}$ peak-to-peak; fitting these 20 epochs yields $P=242.1\pm0.4$~d, $e=0.507\pm0.040$, and $K_{\rm RV}=80.3^{+8.7}_{-7.1}$~km\,s$^{-1}$ (RMS $2.10$~km\,s$^{-1}$; fixed-orbit $K_{\rm fix}=63.6$~km\,s$^{-1}$). This is nearly twice the Gaia astrometric prediction $K_{\rm pred}=40.7^{+3.8}_{-3.6}$~km\,s$^{-1}$ ($K_{\rm RV}/K_{\rm pred}=1.97$, $+4.9\sigma$), a strong excess characteristic of \emph{astrometric photocentric dilution} by a luminous companion (shrinking $a_0$ relative to $a_1$ by a factor of $\sim2$) or an underestimated astrometric semi-major axis. Importantly, however, the 6 \texttt{rvs\_epoch\_parameters\_double} rows do \emph{not} represent a genuine antiphased SB2: their two reported velocities are positively correlated ($r=+0.55$), violating linear momentum conservation ($\Delta v_2/\Delta v_1 = -M_1/M_2 < 0$), with erratic splittings $\Delta v=\{-121, +11, -14, +127, +140, -110\}$~km\,s$^{-1}$. At all four wide-splitting epochs, one velocity tracks the true $243$~d orbit while the other is a spurious Ca~\textsc{ii}--Paschen CCF alias ($\pm 110$--$140$~km\,s$^{-1}$) with no corresponding absorption line at isolated Pa14 (Fig.~\ref{fig:rvs_diag}; Sect.~\ref{sec:discussion:rvs}). High-resolution optical spectroscopy is therefore needed to identify the putative luminous companion responsible for the $+4.9\sigma$ photocentric dilution.

\subsection{Exploratory RV fits on sparse or noisy RVS curves}\label{sec:targets:expl}

Three additional \texttt{Orbital} targets have 10--19 valid Gaia RVS epochs, but large single-epoch uncertainties or sparse phase coverage prevent tight constraints on $K_{\rm RV}$. We include their exploratory MCMC fits in the lower block of Table~\ref{tab:rvfit}.

\subsubsection{Gaia-BHOI-074 (Gaia DR4 \texttt{4104288482014341760})}\label{sec:BHOI-074}

\noindent\textbf{Gaia solution.} Gaia DR4 lists an \texttt{Orbital} solution with $P=546.63$~d and $e=0.442$. The astrometric mass function is $f_{\rm M,a}=2.41$~$M_\odot$ (2.18--2.68, orbit significance 55.4$\sigma$), with inclination $i=144.7^\circ \pm 3.1^\circ$. The star lies at $d=1.99$~kpc with $G=9.53$. No NSS component masses are published.

\noindent\textbf{RV verification.} Nineteen valid RVS epochs yield $K_{\rm RV}=27.8\pm3.5$~km\,s$^{-1}$ against $K_{\rm pred}=22.5\pm2.0$~km\,s$^{-1}$ ($K_{\rm RV}/K_{\rm pred}=1.23$, $+1.3\sigma$), but the residuals show structured deviations with RMS $9.07$~km\,s$^{-1}$ and jitter $8.76$~km\,s$^{-1}$. The RV curve broadly follows the 547~d orbit but requires ground-based spectroscopy to separate orbital motion from intrinsic scatter.

\subsubsection{Gaia-BHOI-072 (Gaia DR4 \texttt{4060423843624457728})}\label{sec:BHOI-072}

\noindent\textbf{Gaia solution.} Gaia DR4 lists an \texttt{Orbital} solution with $P=1466.40$~d and $e=0.106$. The astrometric mass function is $f_{\rm M,a}=2.12$~$M_\odot$ (1.50--3.10, orbit significance 22.0$\sigma$), with inclination $i=23.5^\circ \pm 7.4^\circ$. The star lies at $d=3.95$~kpc with $G=13.31$. The NSS table gives $M_1=5.77$~$M_\odot$ without an $M_2$ estimate.

\noindent\textbf{RV verification.} Only 10 valid RVS epochs are available, with an RMS of $15.1$~km\,s$^{-1}$ and jitter $16.8$~km\,s$^{-1}$ that exceeds the predicted amplitude ($K_{\rm pred}=9.7\pm3.1$~km\,s$^{-1}$ at $i=23.5^\circ$). The fitted $K_{\rm RV}=6.4^{+7.2}_{-4.6}$~km\,s$^{-1}$ is formally within $-0.4\sigma$ of $K_{\rm pred}$ only because the uncertainty is huge; the orbit remains unverified by RVs.

\subsubsection{Gaia-BHOI-111 (Gaia DR4 \texttt{5876932703214903296})}\label{sec:BHOI-111}

\noindent\textbf{Gaia solution.} Gaia DR4 lists an \texttt{Orbital} solution with $P=1044.05$~d and $e=0.806$. The astrometric mass function is $f_{\rm M,a}=2.01$~$M_\odot$ (1.56--2.60, orbit significance 20.1$\sigma$), with inclination $i=21.3^\circ \pm 15.1^\circ$. The star lies at $d=2.70$~kpc with $G=11.78$. The NSS table gives $M_1=12.27$~$M_\odot$ without an $M_2$ estimate.

\noindent\textbf{RV verification.} Sixteen valid RVS epochs exist, but individual epoch uncertainties exceed $20$~km\,s$^{-1}$ and the high eccentricity ($e=0.806$) plus low inclination ($i=21.3^\circ$) leave $K_{\rm RV}=25.7^{+29.2}_{-16.8}$~km\,s$^{-1}$ (RMS $24.2$~km\,s$^{-1}$) effectively unconstrained relative to $K_{\rm pred}=16.2^{+11.4}_{-10.2}$~km\,s$^{-1}$.

\subsection{Candidates with published Gaia spectroscopic orbits (\texttt{AstroSpectroSB1} and \texttt{SB1})}\label{sec:targets:asb1}

Twelve confidence-level-2 targets already have Gaia spectroscopic solutions (ten \texttt{AstroSpectroSB1} and two \texttt{SB1}). Here we verify their epoch RVS residuals, cross-check external archival RVs where available, and compare Gaia's own deprojected spectroscopic and astrometric mass functions via $K_s/K_a = (f_{\rm M,s}/f_{\rm M,a})^{1/3}$.

\subsubsection{Gaia-BHOI-027 (Gaia DR4 \texttt{1375023957225438976})}\label{sec:BHOI-027}

\noindent\textbf{Gaia solution.} Gaia DR4 lists an \texttt{AstroSpectroSB1} solution with $P=417.67$~d and $e=0.990$. The published RVS parameters are $K_1=260.23$~km\,s$^{-1}$ and $\gamma=21.07$~km\,s$^{-1}$. The astrometric mass function is $f_{\rm M,a}=6.02$~$M_\odot$ (3.24--10.12, orbit significance 5.4$\sigma$), with inclination $i=88.1^\circ \pm 0.7^\circ$. The star lies at $d=1.08$~kpc with $G=14.22$. The NSS mass table gives $M_1=0.95$~$M_\odot$ and $M_2=3.65$~$M_\odot$ (1.78--6.93).

\noindent\textbf{RV verification.} We compiled 49 measured Gaia RVS epochs (6 with valid flag), which match the published Gaia RV ephemeris with RMS $=20.71$~km\,s$^{-1}$ (Appendix~\ref{app:rv}, Fig.~\ref{fig:rv:027}). We also measured 7 external archival spectra (LAMOST/MRS, LAMOST/LRS), which show a median offset of $-25.4$~km\,s$^{-1}$ (RMS $22.2$~km\,s$^{-1}$) relative to the Gaia curve. Only 6 of 49 RVS epochs pass the validity flag, the published orbit has an extreme eccentricity ($e=0.990$, $K_1=260$~km\,s$^{-1}$), and the astrometric and spectroscopic mass functions disagree ($f_{\rm M,a}=6.02$ vs.\ $f_{\rm M,s}=2.30\,M_\odot$, $K_s/K_a=0.73$). Our 7 LAMOST (6 MRS + 1 LRS) spectra cluster tightly near $+18$--$23$~km\,s$^{-1}$ (LRS $0.2$~km\,s$^{-1}$) with a $-25$~km\,s$^{-1}$ offset from the Gaia model, indicating that the extreme-eccentricity solution is fragile and requires high-resolution monitoring around periastron.

\subsubsection{Gaia-BHOI-037 (Gaia DR4 \texttt{1825519537883374080})}\label{sec:BHOI-037}

\noindent\textbf{Gaia solution.} Gaia DR4 lists an \texttt{AstroSpectroSB1} solution with $P=2546.57$~d and $e=0.287$. The published RVS parameters are $K_1=21.53$~km\,s$^{-1}$ and $\gamma=26.07$~km\,s$^{-1}$. The astrometric mass function is $f_{\rm M,a}=2.46$~$M_\odot$ (1.92--3.19, orbit significance 16.7$\sigma$), with inclination $i=115.7^\circ \pm 3.9^\circ$. The star lies at $d=4.44$~kpc with $G=11.20$. The NSS mass table gives $M_1=12.47$~$M_\odot$ and $M_2=12.57$~$M_\odot$ (9.56--16.42). Classified as long period variable by the Gaia variability pipeline.

\noindent\textbf{RV verification.} We compiled 19 measured Gaia RVS epochs (19 with valid flag), which match the published Gaia RV ephemeris with RMS $=0.41$~km\,s$^{-1}$ (Appendix~\ref{app:rv}, Fig.~\ref{fig:rv:037}). The Gaia deprojected spectroscopic and astrometric mass functions are mutually consistent ($f_{\rm M,s}=3.17$ vs.\ $f_{\rm M,a}=2.46\,M_\odot$, $K_s/K_a=1.09$), confirming internal orbital consistency. Note, however, that the star is an LPV with nearly equal NSS masses ($M_1\approx12.5\,M_\odot$, $M_2\approx12.6\,M_\odot$), so a luminous massive companion cannot be excluded without high-resolution spectroscopy.

\subsubsection{Gaia-BHOI-041 (Gaia DR4 \texttt{2008602689332951808})}\label{sec:BHOI-041}

\noindent\textbf{Gaia solution.} Gaia DR4 lists an \texttt{AstroSpectroSB1} solution with $P=745.09$~d and $e=0.092$. The published RVS parameters are $K_1=29.54$~km\,s$^{-1}$ and $\gamma=-61.35$~km\,s$^{-1}$. The astrometric mass function is $f_{\rm M,a}=2.10$~$M_\odot$ (1.87--2.36, orbit significance 67.7$\sigma$), with inclination $i=57.7^\circ \pm 1.4^\circ$. The star lies at $d=3.16$~kpc with $G=11.60$. The NSS mass table gives $M_1=7.68$~$M_\odot$ and $M_2=10.10$~$M_\odot$ (9.28--10.96).

\noindent\textbf{RV verification.} We compiled 34 measured Gaia RVS epochs (34 with valid flag), which match the published Gaia RV ephemeris with RMS $=0.41$~km\,s$^{-1}$ (Appendix~\ref{app:rv}, Fig.~\ref{fig:rv:041}). The Gaia deprojected spectroscopic and astrometric mass functions are mutually consistent ($f_{\rm M,s}=3.26$ vs.\ $f_{\rm M,a}=2.10\,M_\odot$, $K_s/K_a=1.16$), confirming internal orbital consistency.

\subsubsection{Gaia-BHOI-044 (Gaia DR4 \texttt{2027584142692981504})}\label{sec:BHOI-044}

\noindent\textbf{Gaia solution.} Gaia DR4 lists an \texttt{AstroSpectroSB1} solution with $P=550.04$~d and $e=0.044$. The published RVS parameters are $K_1=30.14$~km\,s$^{-1}$ and $\gamma=-7.83$~km\,s$^{-1}$. The astrometric mass function is $f_{\rm M,a}=2.75$~$M_\odot$ (2.31--3.29, orbit significance 49.0$\sigma$), with inclination $i=47.0^\circ \pm 2.4^\circ$. The star lies at $d=3.43$~kpc with $G=13.36$. The NSS mass table gives $M_1=7.90$~$M_\odot$ and $M_2=11.41$~$M_\odot$ (9.56--13.59).

\noindent\textbf{RV verification.} We compiled 57 measured Gaia RVS epochs (57 with valid flag), which match the published Gaia RV ephemeris with RMS $=2.27$~km\,s$^{-1}$ (Appendix~\ref{app:rv}, Fig.~\ref{fig:rv:044}). The Gaia deprojected spectroscopic and astrometric mass functions are mutually consistent ($f_{\rm M,s}=3.98$ vs.\ $f_{\rm M,a}=2.75\,M_\odot$, $K_s/K_a=1.13$), confirming internal orbital consistency.

\subsubsection{Gaia-BHOI-046 (Gaia DR4 \texttt{2069473267946643200})}\label{sec:BHOI-046}

\noindent\textbf{Gaia solution.} Gaia DR4 lists an \texttt{AstroSpectroSB1} solution with $P=2400.39$~d and $e=0.142$. The published RVS parameters are $K_1=21.05$~km\,s$^{-1}$ and $\gamma=-27.96$~km\,s$^{-1}$. The astrometric mass function is $f_{\rm M,a}=2.28$~$M_\odot$ (1.64--3.17, orbit significance 8.8$\sigma$), with inclination $i=97.9^\circ \pm 2.8^\circ$. The star lies at $d=2.38$~kpc with $G=14.78$. No NSS component masses are published.

\noindent\textbf{RV verification.} We compiled 50 measured Gaia RVS epochs (50 with valid flag), which match the published Gaia RV ephemeris with RMS $=3.91$~km\,s$^{-1}$ (Appendix~\ref{app:rv}, Fig.~\ref{fig:rv:046}). The Gaia deprojected spectroscopic and astrometric mass functions are mutually consistent ($f_{\rm M,s}=2.31$ vs.\ $f_{\rm M,a}=2.28\,M_\odot$, $K_s/K_a=1.00$), confirming internal orbital consistency.

\subsubsection{Gaia-BHOI-057 (Gaia DR4 \texttt{2164495910384216064})}\label{sec:BHOI-057}

\noindent\textbf{Gaia solution.} Gaia DR4 lists an \texttt{AstroSpectroSB1} solution with $P=1352.67$~d and $e=0.418$. The published RVS parameters are $K_1=29.83$~km\,s$^{-1}$ and $\gamma=-59.97$~km\,s$^{-1}$. The astrometric mass function is $f_{\rm M,a}=3.34$~$M_\odot$ (2.80--4.04, orbit significance 57.3$\sigma$), with inclination $i=121.6^\circ \pm 1.3^\circ$. The star lies at $d=5.75$~kpc with $G=12.65$. The NSS mass table gives $M_1=7.56$~$M_\odot$ and $M_2=12.00$~$M_\odot$ (10.57--13.60). Classified as long period variable by the Gaia variability pipeline.

\noindent\textbf{RV verification.} We compiled 26 measured Gaia RVS epochs (26 with valid flag), which match the published Gaia RV ephemeris with RMS $=2.03$~km\,s$^{-1}$ (Appendix~\ref{app:rv}, Fig.~\ref{fig:rv:057}). The Gaia deprojected spectroscopic and astrometric mass functions are mutually consistent ($f_{\rm M,s}=4.52$ vs.\ $f_{\rm M,a}=3.34\,M_\odot$, $K_s/K_a=1.11$), confirming internal orbital consistency. As an LPV with $M_1=7.6\,M_\odot$ and $M_2=12.0\,M_\odot$, spectroscopic checks for a luminous companion remain necessary.

\subsubsection{Gaia-BHOI-065 (Gaia DR4 \texttt{2922533968571295488})}\label{sec:BHOI-065}

\noindent\textbf{Gaia solution.} Gaia DR4 lists a \texttt{SB1} solution with $P=42.53$~d and $e=0.007$. The published RVS parameters are $K_1=84.42$~km\,s$^{-1}$ and $\gamma=37.03$~km\,s$^{-1}$. No astrometric mass function is published (solution significance 184.4$\sigma$). The star lies at $d=1.52$~kpc with $G=10.77$. The NSS table gives $M_1=2.42$~$M_\odot$ without an $M_2$ estimate.

\noindent\textbf{RV verification.} We compiled 80 measured Gaia RVS epochs (80 with valid flag), which match the published Gaia RV ephemeris with RMS $=3.41$~km\,s$^{-1}$ (Appendix~\ref{app:rv}, Fig.~\ref{fig:rv:065}). We also measured 1 external archival spectrum (RAVE), which shows an offset of $-12.9$~km\,s$^{-1}$ (RMS $12.9$~km\,s$^{-1}$) relative to the Gaia curve. Because this is a spectroscopic-only \texttt{SB1} solution with no astrometric inclination ($f_{\rm M,s}=2.65\,M_\odot$), the RVS time series confirms the spectroscopic period and amplitude, but external spectroscopy and/or astrometry is required to rule out a luminous massive companion.

\subsubsection{Gaia-BHOI-075 (Gaia DR4 \texttt{4156798541685865984})}\label{sec:BHOI-075}

\noindent\textbf{Gaia solution.} Gaia DR4 lists an \texttt{AstroSpectroSB1} solution with $P=873.53$~d and $e=0.006$. The published RVS parameters are $K_1=43.61$~km\,s$^{-1}$ and $\gamma=37.95$~km\,s$^{-1}$. The astrometric mass function is $f_{\rm M,a}=2.07$~$M_\odot$ (1.68--2.57, orbit significance 32.7$\sigma$), with inclination $i=83.3^\circ \pm 1.2^\circ$. The star lies at $d=2.65$~kpc with $G=13.53$. The NSS mass table gives $M_1=9.86$~$M_\odot$ and $M_2=18.21$~$M_\odot$ (15.98--20.34). Classified as long period variable by the Gaia variability pipeline.

\noindent\textbf{RV verification.} We compiled 27 measured Gaia RVS epochs (27 with valid flag), which match the published Gaia RV ephemeris with RMS $=1.88$~km\,s$^{-1}$ (Appendix~\ref{app:rv}, Fig.~\ref{fig:rv:075}). Crucially, Gaia's spectroscopic mass function ($f_{\rm M,s}=7.66\,M_\odot$) greatly exceeds its astrometric mass function ($f_{\rm M,a}=2.07\,M_\odot$), giving $K_s/K_a=1.55$, while the NSS solution simultaneously reports a high flux ratio $F_2/F_1=0.31$. Together these mirror BHOI-107 and strongly indicate photocentric dilution by a luminous companion rather than a dark BH.

\subsubsection{Gaia-BHOI-094 (Gaia DR4 \texttt{5308892530675338752})}\label{sec:BHOI-094}

\noindent\textbf{Gaia solution.} Gaia DR4 lists an \texttt{AstroSpectroSB1} solution with $P=186.23$~d and $e=0.003$. The published RVS parameters are $K_1=58.20$~km\,s$^{-1}$ and $\gamma=28.26$~km\,s$^{-1}$. The astrometric mass function is $f_{\rm M,a}=3.05$~$M_\odot$ (2.58--3.60, orbit significance 25.3$\sigma$), with inclination $i=79.5^\circ \pm 2.8^\circ$. The star lies at $d=3.79$~kpc with $G=11.72$. The NSS mass table gives $M_1=5.59$~$M_\odot$ and $M_2=9.84$~$M_\odot$ (9.23--10.60).

\noindent\textbf{RV verification.} We compiled 22 measured Gaia RVS epochs (22 with valid flag), which match the published Gaia RV ephemeris with RMS $=1.30$~km\,s$^{-1}$ (Appendix~\ref{app:rv}, Fig.~\ref{fig:rv:094}). The Gaia deprojected spectroscopic and astrometric mass functions are mutually consistent ($f_{\rm M,s}=4.00$ vs.\ $f_{\rm M,a}=3.05\,M_\odot$, $K_s/K_a=1.10$), confirming internal orbital consistency.

\subsubsection{Gaia-BHOI-108 (Gaia DR4 \texttt{5864966688135985920})}\label{sec:BHOI-108}

\noindent\textbf{Gaia solution.} Gaia DR4 lists a \texttt{SB1} solution with $P=27.03$~d and $e=0.075$. The published RVS parameters are $K_1=102.31$~km\,s$^{-1}$ and $\gamma=-8.61$~km\,s$^{-1}$. No astrometric mass function is published (solution significance 52.3$\sigma$). The star lies at $d=1.94$~kpc with $G=10.05$. The NSS table gives $M_1=2.91$~$M_\odot$ without an $M_2$ estimate.

\noindent\textbf{RV verification.} We compiled 23 measured Gaia RVS epochs (23 with valid flag), which match the published Gaia RV ephemeris with RMS $=3.82$~km\,s$^{-1}$ (Appendix~\ref{app:rv}, Fig.~\ref{fig:rv:108}). Because this is a spectroscopic-only \texttt{SB1} solution with no astrometric inclination ($f_{\rm M,s}=2.97\,M_\odot$), the RVS time series confirms the spectroscopic period and amplitude, but external spectroscopy and/or astrometry is required to rule out a luminous massive companion.

\subsubsection{Gaia-BHOI-123 (Gaia DR4 \texttt{6907829587034411520})}\label{sec:BHOI-123}

\noindent\textbf{Gaia solution.} Gaia DR4 lists an \texttt{AstroSpectroSB1} solution with $P=125.11$~d and $e=0.712$. The published RVS parameters are $K_1=25.52$~km\,s$^{-1}$ and $\gamma=-32.97$~km\,s$^{-1}$. The astrometric mass function is $f_{\rm M,a}=2.56$~$M_\odot$ (2.05--3.16, orbit significance 15.8$\sigma$), with inclination $i=88.0^\circ \pm 0.9^\circ$. The star lies at $d=0.51$~kpc with $G=11.06$. The NSS mass table gives $M_1=1.45$~$M_\odot$ and $M_2=4.46$~$M_\odot$ (3.85--5.14).

\noindent\textbf{RV verification.} We compiled 14 measured Gaia RVS epochs (14 with valid flag), which match the published Gaia RV ephemeris with RMS $=4.94$~km\,s$^{-1}$ (Appendix~\ref{app:rv}, Fig.~\ref{fig:rv:123}). We also measured 1 external archival spectrum (RAVE), which shows an offset of $+48.0$~km\,s$^{-1}$ (RMS $48.0$~km\,s$^{-1}$) relative to the Gaia curve. However, Gaia's own spectroscopic and astrometric mass functions are in severe conflict ($f_{\rm M,s}=0.07\,M_\odot$ vs.\ $f_{\rm M,a}=2.56\,M_\odot$, $K_s/K_a=0.31$), and the single 2009 RAVE spectrum ($+0.7\pm1.5$~km\,s$^{-1}$) lies far above the RVS range ($-52$ to $-23$~km\,s$^{-1}$). High-resolution multi-epoch spectroscopy is essential to resolve this discrepancy.

\subsubsection{Gaia-BHOI-126 (Gaia DR4 \texttt{4050270953275933440})}\label{sec:BHOI-126}

\noindent\textbf{Gaia solution.} Gaia DR4 lists an \texttt{AstroSpectroSB1} solution with $P=183.71$~d and $e=0.390$. The published RVS parameters are $K_1=57.34$~km\,s$^{-1}$ and $\gamma=-3.82$~km\,s$^{-1}$. The astrometric mass function is $f_{\rm M,a}=2.50$~$M_\odot$ (1.39--4.11, orbit significance 5.7$\sigma$), with inclination $i=75.1^\circ \pm 3.7^\circ$. The star lies at $d=2.55$~kpc with $G=12.63$. The NSS mass table gives $M_1=3.07$~$M_\odot$ and $M_2=6.64$~$M_\odot$ (4.82--8.78).

\noindent\textbf{RV verification.} We compiled 29 measured Gaia RVS epochs (28 with valid flag), which match the published Gaia RV ephemeris with RMS $=1.39$~km\,s$^{-1}$ (Appendix~\ref{app:rv}, Fig.~\ref{fig:rv:126}). The Gaia deprojected spectroscopic and astrometric mass functions are mutually consistent ($f_{\rm M,s}=3.10$ vs.\ $f_{\rm M,a}=2.50\,M_\odot$, $K_s/K_a=1.07$), confirming internal orbital consistency.

\subsection{Purely astrometric candidates with external or flagged RVS data}\label{sec:targets:ext}

Four \texttt{Orbital} candidates lack well-behaved valid RVS curves but possess archival external spectra and/or formally flagged RVS epoch velocities.

\subsubsection{Gaia-BHOI-104 (Gaia DR4 \texttt{5523827331394385536})}\label{sec:BHOI-104}

\noindent\textbf{Gaia solution.} Gaia DR4 lists an \texttt{Orbital} solution with $P=1888.57$~d and $e=0.751$. The astrometric mass function is $f_{\rm M,a}=4.10$~$M_\odot$ (3.77--4.46, orbit significance 57.4$\sigma$), with inclination $i=115.1^\circ \pm 0.7^\circ$. The star lies at $d=2.35$~kpc with $G=7.35$. No NSS component masses are published.

\noindent\textbf{RV verification.} This luminous B-type supergiant ($G=7.35$, HD~75860, $T_{\rm eff}\approx14\,400$~K) has 58 Gaia RVS epochs that are all formally flagged invalid because of the cool-star RVS template, plus 4 VLT/UVES spectra from 2017 April ($20.4$--$21.1$~km\,s$^{-1}$ over 0.1~d) and 6 archival CRIRES NIR spectra (Appendix~\ref{app:spectra}). Remarkably, when tested against the Gaia astrometric orbit ($P=1888.6$~d, $e=0.751$, $i=115.1^\circ$, $K_{\rm pred}=37.8$~km\,s$^{-1}$) on the $\omega+180^\circ$ branch, the 58 flagged RVS epochs drop from a raw dispersion of $20.1$~km\,s$^{-1}$ to RMS $6.59$~km\,s$^{-1}$ and recover $K_{\rm fix}=39.5\pm0.6$~km\,s$^{-1}$ ($K_{\rm fix}/K_{\rm pred}=1.05$; Fig.~\ref{fig:rvfits}, bottom-right). Moreover, the 2017 UVES velocity ($21.0$~km\,s$^{-1}$) agrees with the RVS orbital curve at that epoch ($23.5$~km\,s$^{-1}$) within $2.5$~km\,s$^{-1}$. Although formally unvalidated by the Gaia RVS flag, this provides compelling evidence that the Gaia orbit is real.

\subsubsection{Gaia-BHOI-039 (Gaia DR4 \texttt{2008025716301531392})}\label{sec:BHOI-039}

\noindent\textbf{Gaia solution.} Gaia DR4 lists an \texttt{Orbital} solution with $P=2324.44$~d and $e=0.472$. The astrometric mass function is $f_{\rm M,a}=2.42$~$M_\odot$ (2.22--2.65, orbit significance 17.7$\sigma$), with inclination $i=53.3^\circ \pm 1.2^\circ$. The star lies at $d=2.59$~kpc with $G=12.32$. The NSS mass table gives $M_1=6.04$~$M_\odot$ and $M_2=7.69$~$M_\odot$ (7.37--8.01).

\noindent\textbf{RV verification.} Although 18 of 24 RVS epochs carry valid flags, the velocities jump wildly between $-697$ and $+634$~km\,s$^{-1}$ (dispersion $294$~km\,s$^{-1}$) at low S/N (2--6). Three SDSS-V/BOSS spectra span 28~d in late 2023 with one quality-A velocity ($-45.1\pm9.9$~km\,s$^{-1}$) and two quality-C points ($-61.7$ and $+282$~km\,s$^{-1}$). Neither dataset constrains the $P=2324$~d orbit ($K_{\rm pred}=19.6$~km\,s$^{-1}$).

\subsubsection{Gaia-BHOI-059 (Gaia DR4 \texttt{2232326539342829056})}\label{sec:BHOI-059}

\noindent\textbf{Gaia solution.} Gaia DR4 lists an \texttt{Orbital} solution with $P=141.57$~d and $e=0.359$. The astrometric mass function is $f_{\rm M,a}=3.62$~$M_\odot$ (3.31--3.96, orbit significance 43.9$\sigma$), with inclination $i=27.0^\circ \pm 3.3^\circ$. The star lies at $d=1.86$~kpc with $G=11.57$. The NSS mass table gives $M_1=3.92$~$M_\odot$ and $M_2=8.09$~$M_\odot$ (7.60--8.57).

\noindent\textbf{RV verification.} All 39 measured RVS epochs are flagged invalid and show large scatter (dispersion $91$~km\,s$^{-1}$, no coherent reduction when fitted to the $141.6$~d orbit, RMS $89$~km\,s$^{-1}$). A single SDSS-V/BOSS spectrum (2024 December) gives $-27.2\pm6.6$~km\,s$^{-1}$, which cannot yet verify $K_{\rm pred}=30.5$~km\,s$^{-1}$.

\subsubsection{Gaia-BHOI-097 (Gaia DR4 \texttt{5336782399021286784})}\label{sec:BHOI-097}

\noindent\textbf{Gaia solution.} Gaia DR4 lists an \texttt{Orbital} solution with $P=69.97$~d and $e=0.220$. The astrometric mass function is $f_{\rm M,a}=2.15$~$M_\odot$ (1.79--2.56, orbit significance 17.2$\sigma$), with inclination $i=99.7^\circ \pm 2.2^\circ$. The star lies at $d=1.46$~kpc with $G=8.79$. The NSS mass table gives $M_1=4.13$~$M_\odot$ and $M_2=6.06$~$M_\odot$ (5.53--6.68).

\noindent\textbf{RV verification.} The 10 RVS epochs (HD~98410, $P=70.0$~d, $K_{\rm pred}=67.4$~km\,s$^{-1}$) are all flagged invalid; after rejecting one $-488$~km\,s$^{-1}$ outlier, the remaining 9 points show a tentative correlation with the Gaia orbit ($K_{\rm fix}=72.6\pm3.4$~km\,s$^{-1}$, $K_{\rm fix}/K_{\rm pred}=1.08$, RMS $17.0$~km\,s$^{-1}$). One 2013 FEROS spectrum yields $+131.6\pm6.2$~km\,s$^{-1}$. Multi-epoch high-resolution RVs are needed.

\subsection{Candidates without validated RV curves}\label{sec:targets:none}

Three \texttt{Orbital} targets have no validated RVS velocities and no archival optical spectra in our compilation.

\subsubsection{Gaia-BHOI-045 (Gaia DR4 \texttt{2068093312135791744})}\label{sec:BHOI-045}

\noindent\textbf{Gaia solution.} Gaia DR4 lists an \texttt{Orbital} solution with $P=232.05$~d and $e=0.173$. The astrometric mass function is $f_{\rm M,a}=2.16$~$M_\odot$ (1.91--2.43, orbit significance 30.4$\sigma$), with inclination $i=134.8^\circ \pm 3.0^\circ$. The star lies at $d=2.08$~kpc with $G=12.47$. The NSS mass table gives $M_1=6.45$~$M_\odot$ and $M_2=7.41$~$M_\odot$ (6.99--7.86). Classified as long period variable by the Gaia variability pipeline.

\noindent\textbf{RV verification.} All 40 measured RVS epochs are flagged invalid (LPV). Interestingly, a diagnostic fixed-orbit check against the Gaia $232.0$~d orbit ($K_{\rm pred}=32.3$~km\,s$^{-1}$) reduces the dispersion of the 40 flagged epochs from $39.8$ to $10.1$~km\,s$^{-1}$ with $K_{\rm fix}=54.3\pm1.2$~km\,s$^{-1}$ ($|K|/K_{\rm pred}=1.68$, on the $\omega+180^\circ$ branch). Because the RVS epochs are unvalidated and the star is an LPV, we classify it as unverified pending ground-based spectroscopy.

\subsubsection{Gaia-BHOI-099 (Gaia DR4 \texttt{5476577876477650944})}\label{sec:BHOI-099}

\noindent\textbf{Gaia solution.} Gaia DR4 lists an \texttt{Orbital} solution with $P=101.18$~d and $e=0.282$. The astrometric mass function is $f_{\rm M,a}=2.36$~$M_\odot$ (1.65--3.25, orbit significance 9.6$\sigma$), with inclination $i=145.3^\circ \pm 10.9^\circ$. The star lies at $d=0.21$~kpc with $G=19.08$. The NSS mass table gives $M_1=0.17$~$M_\odot$ and $M_2=2.67$~$M_\odot$ (1.97--3.57).

\noindent\textbf{RV verification.} At $G=19.08$, Gaia-BHOI-099 lies far below the Gaia RVS faint limit and has zero RVS epochs and no archival spectra. With $M_1=0.17\,M_\odot$ and $M_2=2.67\,M_\odot$ in a $101.2$~d orbit ($K_{\rm pred}=36.1$~km\,s$^{-1}$), it is an intriguing neutron-star/low-mass-BH boundary candidate requiring 8-m-class spectroscopic follow-up.

\subsubsection{Gaia-BHOI-110 (Gaia DR4 \texttt{5865969992511202048})}\label{sec:BHOI-110}

\noindent\textbf{Gaia solution.} Gaia DR4 lists an \texttt{Orbital} solution with $P=517.63$~d and $e=0.312$. The astrometric mass function is $f_{\rm M,a}=2.20$~$M_\odot$ (1.82--2.66, orbit significance 31.6$\sigma$), with inclination $i=156.4^\circ \pm 5.0^\circ$. The star lies at $d=3.92$~kpc with $G=11.70$. The NSS table gives $M_1=8.75$~$M_\odot$ without an $M_2$ estimate.

\noindent\textbf{RV verification.} Only 5 of 33 RVS transit rows have finite velocities, none of which passes the validity flag, and no archival external spectra were found. The $517.6$~d orbit ($K_{\rm pred}=14.5$~km\,s$^{-1}$) remains unverified.

\subsection{Hot subdwarf companions: Gaia~BH6 and Gaia~BH10}\label{sec:results:sdb}

Among the \Nsolid{} solid BH candidates in Gaia DR4, \citet{mazeh2026}
identified two systems whose luminous primaries occupy the hot-subdwarf locus
in the Gaia CMD: \textbf{Gaia~BH6} (\texttt{Gaia-BHOI-006},
\texttt{Gaia DR4 482419939396318208}, $G=14.81$, $P=2951$~d,
$M_2=9.80\,M_\odot$) and \textbf{Gaia~BH10} (\texttt{Gaia-BHOI-010},
\texttt{Gaia DR4 2047645660063606144}, $G=16.44$, $P=1820$~d,
$M_2=8.88\,M_\odot$, coincident with the Swift X-ray source
2SXPS~J195054.5+354149; \citealp{evans2020}). Because hot subdwarfs fall outside the standard Gaia
NSS isochrone grids, \citet{mazeh2026} adopted a canonical
$M_1=0.45\pm0.10\,M_\odot$ for both stars.

\subsubsection{Gaia~BH6: Reclassification as an sdO Star and Revised Masses}\label{sec:BH6}

\begin{figure}[tbp]
\centering
\includegraphics[width=\columnwidth]{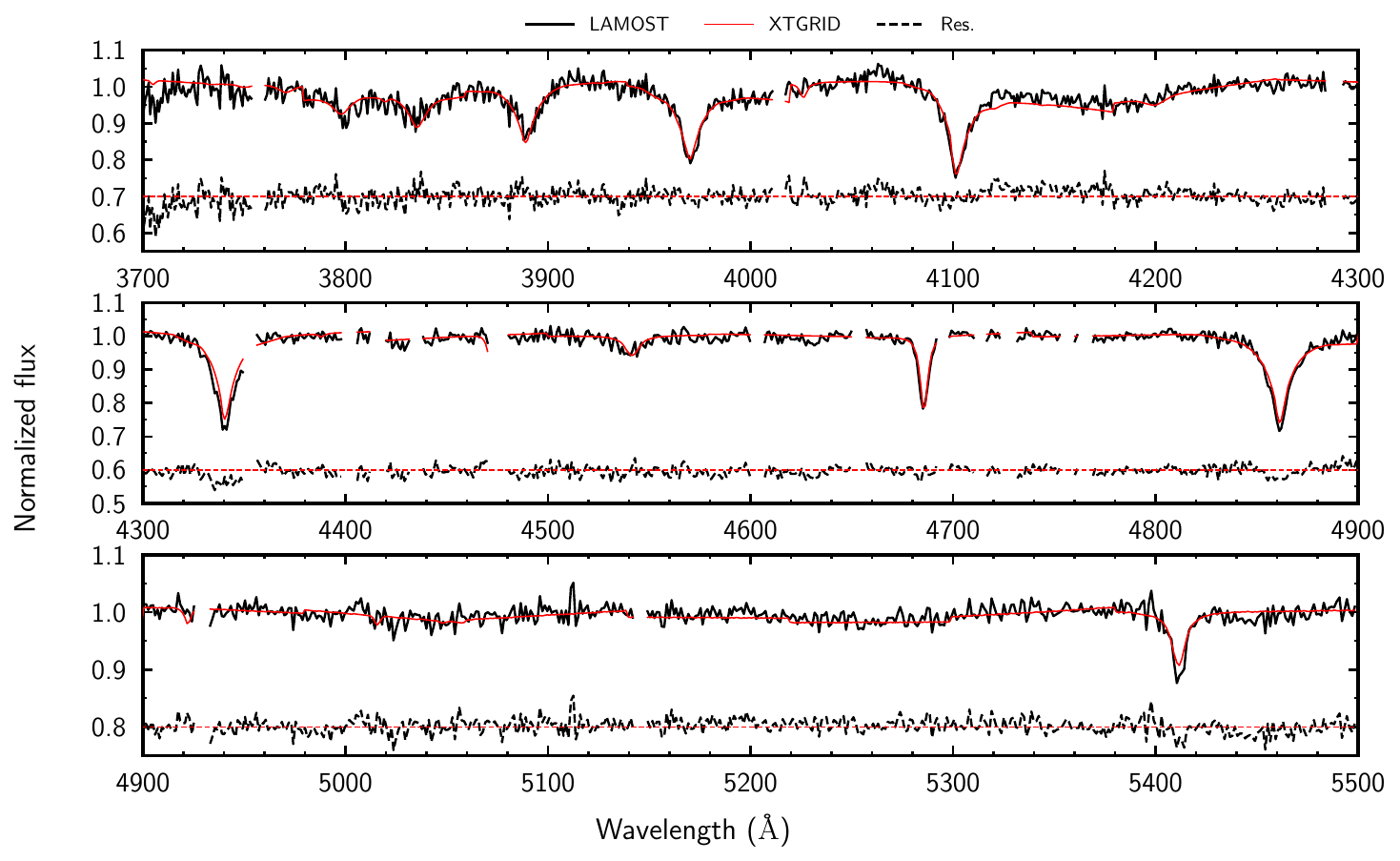}
\caption{Blue portion of the normalized LAMOST LRS spectrum of Gaia~BH6
(black solid line) and the best-fitting non-LTE \texttt{XTGRID} model (red
solid line), spanning $3700$--$4300$, $4300$--$4900$, and
$4900$--$5500$~\AA{} from top to bottom. Black dashed curves show the
residuals (offset vertically for clarity) around the red dashed zero lines.
Strong \ion{He}{2} $\lambda 4686$ and $\lambda 5411$ absorption with absent
\ion{He}{1} confirms an sdO classification.}
\label{fig:bh6_xtgrid}
\end{figure}

Only one low-resolution LAMOST DR12 spectrum ($R\simeq 1800$) is available for
Gaia~BH6. It displays relatively weak Balmer absorption together with
pronounced \ion{He}{2} absorption---including $\lambda 4686$ and
$\lambda 5411$---and no detectable \ion{He}{1} lines. On the basis of these
diagnostic features, we reclassify the luminous component of Gaia~BH6 from
sdB to an \textbf{sdO star}. Fitting the blue region ($3700$--$5500$~\AA)
with \texttt{XTGRID} \citep{2019ASPC..519..117N}, using non-LTE
\texttt{TLUSTY}/\texttt{SYNSPEC} models
\citep[][Sect.~\ref{sec:methods:sdb}]{1995ApJ...439..875H,2007ApJS..169...83L,2017arXiv170601937H},
yields $T_{\rm eff}=50{,}620$~K, $\log(g/\mathrm{cm\,s^{-2}})=5.759$, and
$\log[n(\mathrm{He})/n(\mathrm{H})]=-1.478$ (Figure~\ref{fig:bh6_xtgrid}).

\begin{figure}[tbp]
\centering
\includegraphics[width=\columnwidth]{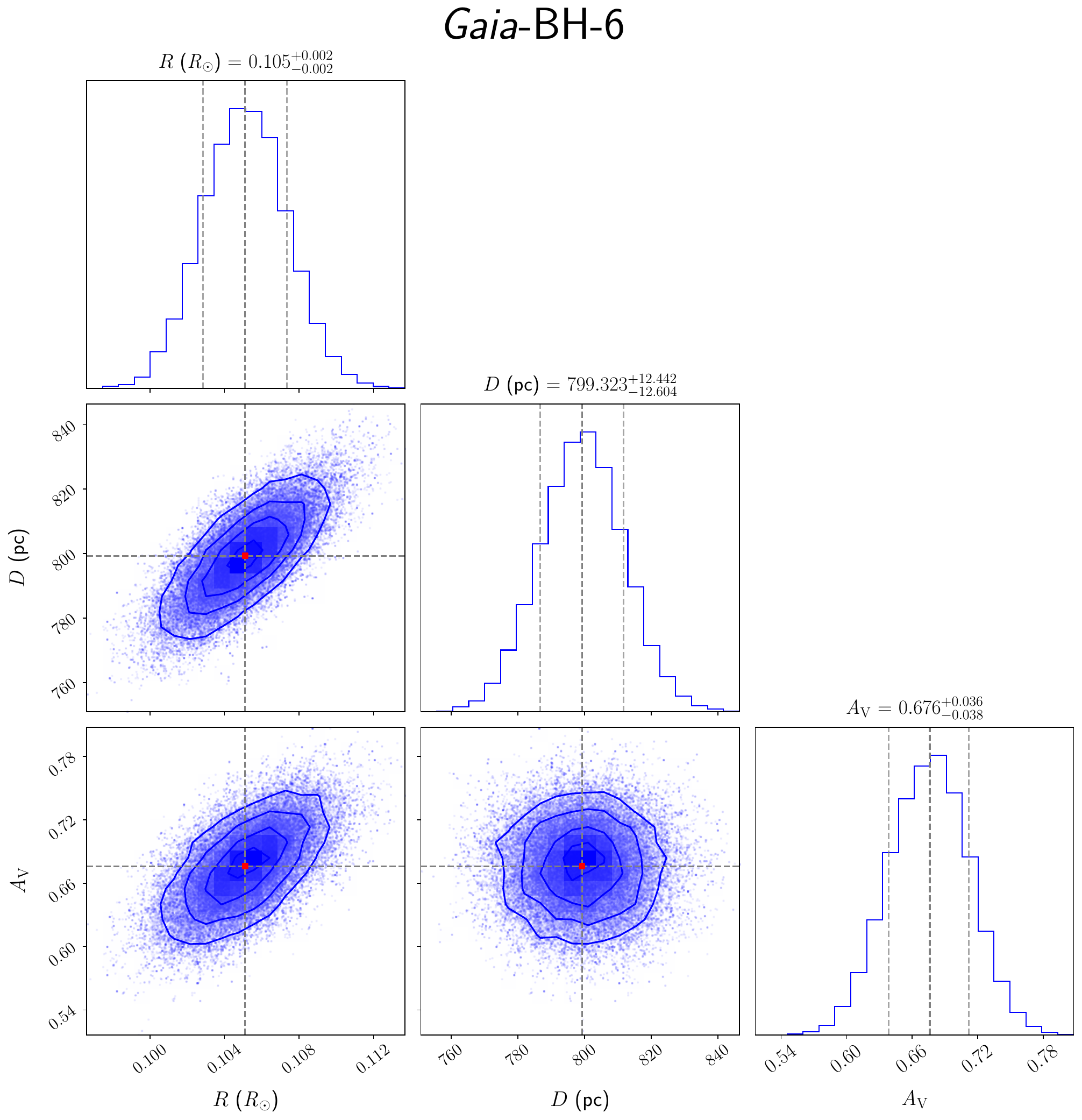}
\caption{Posterior distributions of the broadband SED fitting parameters
($R$, $D$, and $A_V$) for Gaia~BH6. Diagonal panels show 1D marginalized
posteriors with medians and $1\sigma$ intervals (dashed lines); off-diagonal
panels show joint contours with red crosses at the marginal medians.}
\label{fig:bh6_sed_corner}
\end{figure}

\begin{figure}[tbp]
\centering
\includegraphics[width=\columnwidth]{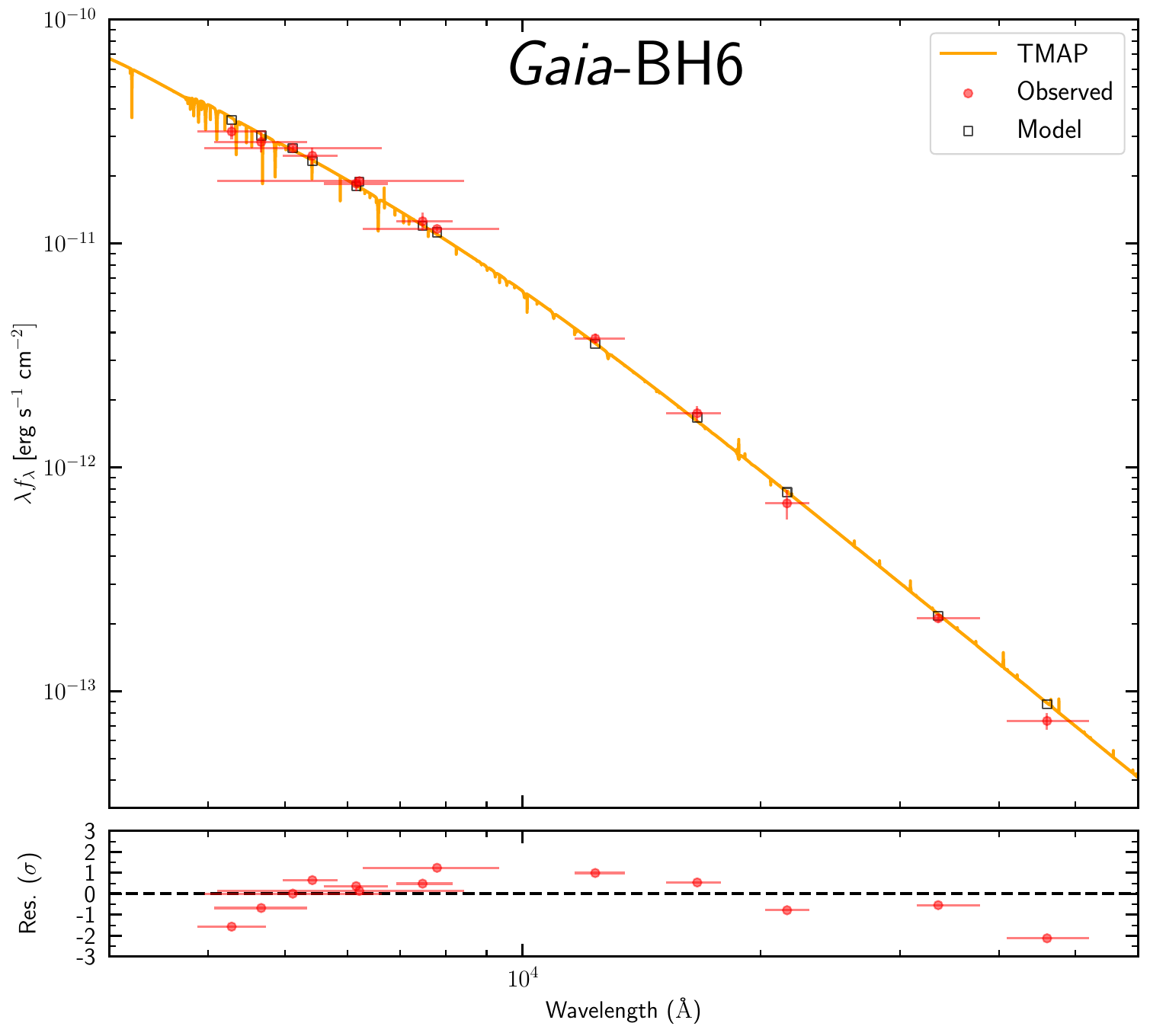}
\caption{Broadband SED fit of Gaia~BH6. Red circles show observed Gaia DR4,
APASS, 2MASS, and WISE fluxes (horizontal bars indicate effective filter
widths), the orange curve shows the best-fitting reddened TMAP spectrum, and
open squares show synthetic photometry. The lower panel shows the residuals
in units of photometric uncertainty ($\sigma$), revealing no infrared excess.}
\label{fig:bh6_sed}
\end{figure}

For the broadband SED fit combining Gaia DR4
\citep{gaia2016,2026arXiv261206191G}, APASS \citep{2015AAS...22533616H},
2MASS \citep{2006AJ....131.1163S}, and WISE \citep{2010AJ....140.1868W}
photometry, we subtract the source-specific Gaia parallax zero-point offset
of $-0.05748$~mas (\texttt{tentative\_parallax\_bias} in
\texttt{bh\_two\_body\_orbit}; \citealp{mazeh2026}) to obtain
$\varpi_{\rm corr}=1.25\pm0.02$~mas, defining a Gaussian distance prior.
Sampling the reddened TMAP model grid accessed via VOSA
\citep{2003ASPC..288...31W,2003ASPC..288..103R,2008A&A...492..277B,1999PASP..111...63F,1989ApJ...345..245C,2016zndo....804967B}
yields $D=799.3^{+12.4}_{-12.6}$~pc, $R=0.105\pm0.002\,R_\odot$, and
$A_V=0.676^{+0.036}_{-0.038}$~mag (Figures~\ref{fig:bh6_sed_corner} and
\ref{fig:bh6_sed}). Importantly, the single-star TMAP sdO spectrum reproduces
the entire optical-to-mid-infrared SED within $\pm 2\sigma$ with no infrared
excess, effectively excluding a luminous cool companion (such as a giant or
cool main-sequence star) in the system.

Combining the spectroscopic surface gravity ($\log g=5.759$) with the SED
radius ($R=0.105\pm0.002\,R_\odot$) via $M_\star = g R^2 / G$ yields a
revised hot-subdwarf mass of $M_\star=0.23\pm0.01\,M_\odot$ (propagating the
formal radius uncertainty at fixed $\log g$; systematic $\log g$ uncertainty
from a single $R\simeq 1800$ spectrum would modestly enlarge the error on
$M_\star$). Because Gaia~BH6 already has a large astrometric mass function
($f_{\rm M,a}=8.96\,M_\odot$, which requires a massive unseen companion even
in the negligible-primary-mass limit), replacing Gaia's assumed
$0.45\pm0.10\,M_\odot$ with $M_\star=0.23\pm0.01\,M_\odot$ shifts the
inferred black-hole mass only modestly from $9.80\,M_\odot$ to
$M_{\rm BH}=9.39^{+1.65}_{-1.53}\,M_\odot$ (Table~\ref{tab:stellar}). The
principal constraints provided by our LAMOST+SED analysis are thus the
sdO reclassification, the substantially lower primary mass, and the
absence of any infrared excess from a cool luminous companion.

\subsubsection{Gaia~BH10}\label{sec:BH10}

No archival optical spectrum is currently available for Gaia~BH10
($G=16.44$~mag, $\mathrm{RA}=19^{\rm h}51^{\rm m}$, $\mathrm{Dec}=+35.7^\circ$),
and all 19 of its Gaia RVS epochs lack valid velocity measurements. Its
baseline Gaia DR4 parameters are listed alongside Gaia~BH6 in
Table~\ref{tab:stellar} for comparison; spectroscopic classification and
atmospheric modelling of Gaia~BH10 will require dedicated ground-based
follow-up once the target becomes observable in the night sky.

\begin{deluxetable*}{lllrrrrrrrrrr}
\tabletypesize{\scriptsize}
\tablecaption{Hot subdwarf black-hole systems in Gaia DR4: catalogue values for both systems and spectroscopic/SED parameters for Gaia~BH6.\label{tab:stellar}}
\tablehead{
\colhead{Name (ID)} & \colhead{Gaia DR4 source\_id} & \colhead{Class} & \colhead{$P$} & \colhead{$M_{1,\rm Gaia}$} & \colhead{$M_{2,\rm Gaia}$} & \colhead{$T_{\rm eff}$} & \colhead{$\log g$} & \colhead{$\log(n_{\rm He}/n_{\rm H})$} & \colhead{$R$} & \colhead{$A_V$} & \colhead{$M_{1,\rm spec}$} & \colhead{$M_{2,\rm rev}$} \\
\colhead{} & \colhead{} & \colhead{} & \colhead{(d)} & \colhead{($M_\odot$)} & \colhead{($M_\odot$)} & \colhead{(K)} & \colhead{(cgs)} & \colhead{(dex)} & \colhead{($R_\odot$)} & \colhead{(mag)} & \colhead{($M_\odot$)} & \colhead{($M_\odot$)}}
\startdata
Gaia~BH6 (BHOI-006) & \texttt{482419939396318208} & sdO & 2950.7 & $0.45\pm0.10$ & $9.80^{+1.67}_{-1.57}$ & $50\,620$ & 5.759 & $-1.478$ & $0.105\pm0.002$ & $0.676^{+0.036}_{-0.038}$ & $0.23\pm0.01$ & $9.39^{+1.65}_{-1.53}$ \\
Gaia~BH10 (BHOI-010) & \texttt{2047645660063606144} & sdB & 1820.1 & $0.45\pm0.10$ & $8.88^{+1.97}_{-1.50}$ & \nodata & \nodata & \nodata & \nodata & \nodata & \nodata & \nodata \\
\enddata
\tablecomments{Catalogue parameters are from \citet{mazeh2026}, who classified both primaries as sdB stars from their Gaia CMD positions and adopted $M_1=0.45\pm0.10\,M_\odot$. For Gaia~BH6, our LAMOST LRS XTGRID (\texttt{TLUSTY}/\texttt{SYNSPEC}) fit reclassifies the primary as an sdO star, and our TMAP broadband SED fit (at zero-point-corrected $\varpi_{\rm corr}=1.25\pm0.02$~mas, $D=799.3^{+12.4}_{-12.6}$~pc) yields $R=0.105\pm0.002\,R_\odot$, $M_{1,\rm spec}=gR^2/G=0.23\pm0.01\,M_\odot$ (formal radius uncertainty at fixed $\log g$), and a revised BH mass $M_{2,\rm rev}=9.39^{+1.65}_{-1.53}\,M_\odot$ (Sect.~\ref{sec:results:sdb}). No archival optical spectrum is currently available for Gaia~BH10 ($G=16.44$~mag), whose spectroscopic and SED columns therefore await dedicated ground-based follow-up.}
\end{deluxetable*}

\section{Discussion}\label{sec:discussion}

\subsection{Orbital confirmation versus black-hole confirmation}\label{sec:discussion:confirm}

Our RV analysis independently confirms the Gaia DR4 orbital solutions for
four of the \Nfitprim{} newly fitted \texttt{Orbital} targets (BHOI-042, 043,
098, and 109), supports a fifth via hot-star-flagged RVS plus UVES data
(BHOI-104), and verifies internal RV--astrometry consistency for seven of
the ten confidence-level-2 \texttt{AstroSpectroSB1} targets (BHOI-037, 041,
044, 046, 057, 094, and 126).

We stress, however, that confirming the binary orbit is a \emph{necessary}
but not \emph{sufficient} condition for confirming a dormant black hole.
Most of the confidence-level-2 systems host luminous massive stars
($M_1\sim 4$--$33\,M_\odot$; supergiants, LPVs, or evolved stripped stars
such as the HdB binary BHOI-098 / LSS~1922). In such systems, a massive main-sequence B/A/O companion can remain much
fainter than an evolved supergiant primary in the optical $G$ band while still
having $M_2\sim 6$--$15\,M_\odot$ \citep[e.g.][]{elbadry2024,mazeh2026}, and
around bloated stripped stars (such as BHOI-098 / LSS~1922) a rapidly rotating
accreting Be companion can similarly mimic a dark massive companion
\citep[e.g.][]{elbadry2021}. For example,
Gaia-BHOI-037 has $M_1\approx12.5\,M_\odot$ and $M_2\approx12.6\,M_\odot$,
and Gaia-BHOI-096 has $M_1\approx33\,M_\odot$. Confirming that these unseen
companions are genuinely compact objects---rather than faint luminous stars
or hierarchical inner binaries---will require high-resolution optical/UV
spectroscopy to search for secondary absorption/emission lines and
broad-band SED constraints on third light.

\subsection{Two physical regimes of $K_{\rm RV}/K_{\rm pred}$ tension}\label{sec:tension}

A key physical insight emerging from our corrected inclination projection
(Eq.~\ref{eq:kgaia} and Fig.~\ref{fig:kratio}) is that the amplitude
discrepancies among Gaia DR4 candidates split cleanly into two opposite
regimes with distinct physical origins:

\begin{enumerate}
\item \emph{Astrometric photocentric dilution ($K_{\rm RV} > K_{\rm pred}$).}
      When an unresolved binary contains a luminous secondary with flux ratio
      $l = F_2/F_1 > 0$ and mass ratio $q = M_2/M_1$, the photocenter orbit
      $a_0$ is shrunk relative to the primary's true orbit $a_1$ by
      \begin{equation}
      \frac{a_0}{a_1} = \frac{|1 - l/q|}{1 + l} < 1 \quad (\text{for } l < q),
      \label{eq:dilution}
      \end{equation}
      causing the astrometrically predicted RV amplitude $K_{\rm pred} \propto a_0$
      to \emph{underestimate} the true primary amplitude $K_1$ by
      $K_{\rm RV}/K_{\rm pred} = a_1/a_0 > 1$.
      \textbf{Gaia-BHOI-107} ($K_{\rm RV}/K_{\rm pred}=1.97$, $+4.9\sigma$,
      from 20 single-lined RVS epochs verified on both Ca~\textsc{ii} and Pa14)
      and \textbf{Gaia-BHOI-075}
      ($K_s/K_a=1.55$, NSS $F_2/F_1=0.31$) provide textbook demonstrations of
      Eq.~(\ref{eq:dilution}): for $l\approx 0.3$--$0.5$ and $q\approx 1$--$2$,
      $a_1/a_0$ naturally reaches $1.5$--$2.0$. \textbf{Gaia-BHOI-096}
      ($K_{\rm RV}/K_{\rm pred}=1.16$, $+2.9\sigma$) also sits in this
      regime: a modest $l\approx 0.08$--$0.12$ companion around this
      $M_1\approx33\,M_\odot$ A3~Ia supergiant (or a $\sim 15\%$ parallax
      systematic at $G=6.16$) readily accounts for the $16\%$ excess.

\item \emph{RV-amplitude deficits ($K_{\rm RV} < K_{\rm pred}$).}
      Conversely, \textbf{Gaia-BHOI-085} ($K_{\rm RV}/K_{\rm pred}=0.62$,
      $-2.8\sigma$, jitter $6.7$~km\,s$^{-1}$), \textbf{Gaia-BHOI-123}
      ($K_s/K_a=0.31$), and \textbf{Gaia-BHOI-027} ($e=0.990$, $K_s/K_a=0.73$)
      display measured RV amplitudes significantly \emph{below} the
      astrometric expectation. Photocentric dilution cannot produce
      $K_{\rm RV}<K_{\rm pred}$ unless the secondary dominates the RVS lines
      while staying optically blended, pulling the single-lined CCF toward
      $\gamma$ (line-blending RV dilution). Alternatively, an underestimated
      parallax $\varpi_{\rm corr}$ inflates $f_{\rm M,a}\propto\varpi_{\rm corr}^{-3}$
      and hence $K_{\rm pred}\propto\varpi_{\rm corr}^{-1}$, or the
      astrometric orbit itself may be corrupted by scan-angle systematics or
      partially resolved multiplicity \citep{holl2023,binnenfeld2026}.
      Disentangling these explanations requires high-resolution line-profile
      monitoring and epoch-astrometry re-fitting.
\end{enumerate}

\subsection{RVS spectral diagnostics: Ca~\textsc{ii}--Paschen blending and spurious SB2 aliases}\label{sec:discussion:rvs}

Our systematic inspection of 237 RVS epoch spectra for the six primary
RVS-fitted targets highlights an important observational pitfall in the
846--870~nm RVS window, illustrated directly in Figure~\ref{fig:rvs_diag}. In
hot A/B and F-type supergiants (such as BHOI-096 and BHOI-107), the
Ca~\textsc{ii} triplet lines (850.036, 854.444, 866.453~nm vacuum) lie within
$0.29$--$0.45$~nm ($\approx 101$--$159$~km\,s$^{-1}$, or $\sim 4$ RVS
resolution elements at $R\approx 11\,500$) of the hydrogen Paschen lines Pa16,
Pa15, and Pa13 (850.487, 854.778, 866.745~nm vacuum). Their coexistence
produces asymmetric or double-troughed absorption profiles that superficially
mimic a double-lined binary, yet the two troughs maintain a constant
wavelength separation and shift together in phase while the isolated Pa14 line
(860.081~nm, with no adjacent Ca~\textsc{ii} transition) remains single
(Figure~\ref{fig:rvs_diag}, left).

Crucially, this same Ca~\textsc{ii}--Paschen coexistence can also trigger
false double-lined solutions in Gaia DR4's automated
\texttt{rvs\_epoch\_parameters\_double} pipeline. In a genuine two-body SB2,
conservation of linear momentum requires the velocity excursions of the two
components about the systemic velocity $\gamma$ to be strictly antiphased with
a constant negative ratio $\Delta v_2/\Delta v_1 = -M_1/M_2 < 0$. By
contrast, the six \texttt{rvs\_epoch\_parameters\_double} entries for
Gaia-BHOI-107 (all carrying \texttt{rv\_assumed\_sb2=False}) exhibit a
\emph{positive} velocity correlation ($r=+0.55$) and erratic separations
$\Delta v = v_1 - v_2 = \{-121, +11, -14, +127, +140, -110\}$~km\,s$^{-1}$.
At all four wide-splitting epochs, one component accurately tracks the true
$243$~d orbital velocity (matching the 20 single-lined epochs), while the
other is offset by precisely $\pm 110$--$140$~km\,s$^{-1}$---the
Ca~\textsc{ii}--Paschen spacing---where template Paschen lines alias onto
stellar Ca~\textsc{ii} lines (or vice versa) and no secondary absorption
feature exists at isolated Pa14 (Figure~\ref{fig:rvs_diag}, right). In fact,
across all five catalogue sources with rows in
\texttt{rvs\_epoch\_parameters\_double} (BHOI-066, 068, 107, 114, and 116),
every target displays positive $v_1$--$v_2$ correlation ($r=+0.30$ to $+0.95$)
and near-constant $\pm 110$--$230$~km\,s$^{-1}$ CCF-sidelobe offsets rather
than momentum-conserving antiphased motion. Entries in
\texttt{rvs\_epoch\_parameters\_double} therefore must not be treated as
confirmed SB2 detections without verifying momentum conservation and
inspecting the epoch spectra around isolated transitions such as Pa14.
Conversely, our check of BHOI-104
shows that \texttt{rv\_validity\_flag=False} on hot stars should not be
treated as an automatic rejection: its 58 flagged RVS epochs cleanly trace
the $1889$~d orbit and agree with VLT/UVES to $2.5$~km\,s$^{-1}$.

\subsection{Evolutionary implications for the hot-subdwarf BH binaries Gaia~BH6 and Gaia~BH10}\label{sec:discussion:sdb}

Our spectroscopic reclassification of Gaia~BH6 as a low-mass sdO star
($M_\star = 0.23\pm0.01\,M_\odot$) orbiting a $9.39^{+1.65}_{-1.53}\,M_\odot$
BH with $P=2951$~d and $e=0.49$---together with the second hot-subdwarf
system Gaia~BH10 ($P=1820$~d, $e=0.15$, $M_{\rm BH}=8.88\,M_\odot$)---poses
an acute evolutionary puzzle. Low-mass hot subdwarfs are generally produced
through binary interaction (common-envelope ejection, stable Roche-lobe
overflow in relatively short-period binaries, or double helium white-dwarf
mergers; \citealp{han2002,heber2009}). In contrast, the wide, eccentric
outer orbits of Gaia~BH6 and Gaia~BH10 argue strongly against envelope
stripping via direct interaction with the black hole:
\begin{itemize}
\item For a $1\,M_\odot$ progenitor, the outer semi-major axis and periastron
      distance are $a\approx 8.8$~AU, $r_{\rm peri}\approx 4.5$~AU for
      Gaia~BH6 and $a\approx 6.3$~AU, $r_{\rm peri}\approx 5.3$~AU for
      Gaia~BH10, corresponding to periastron Roche-lobe radii
      \citep{eggleton1983} of $R_L(r_{\rm peri})\approx 203\,R_\odot$ and
      $245\,R_\odot$, respectively.
\item A red giant whose degenerate helium core has grown to only
      $M_c\approx 0.23\,M_\odot$ (as inferred for Gaia~BH6) has a radius of
      only $\sim 10$--$20\,R_\odot$, an order of magnitude smaller than
      $R_L(r_{\rm peri})$, and lies far below the core-mass--orbital-period
      relation expected from stable giant-branch mass transfer at
      $P\sim 2950$~d \citep{rappaport1995}. Moreover, stable Roche-lobe
      overflow onto the BH on the red giant branch would tidally circularize
      the orbit, in stark tension with the high eccentricity $e=0.49$ of
      Gaia~BH6 (and $e=0.15$ of Gaia~BH10).
\end{itemize}

It therefore appears very unlikely that the hot subdwarfs in Gaia~BH6 and
Gaia~BH10 were formed through interaction with their BH companions. Instead,
both systems are compelling candidates for a \emph{hierarchical triple-star
origin}: the hot subdwarf may currently reside in a much shorter-period inner
binary (e.g.\ with a faint white dwarf or low-mass M-dwarf companion; note
that \citealp{mazeh2026} already suggested an inner companion as a possible
origin for the Swift X-ray source associated with Gaia~BH10, and for
Gaia~BH6 the clean optical-to-WISE SED rules out a bright cool inner star).
Alternatively, the inner binary may have already merged to form a single hot
subdwarf, although a canonical double-He-WD merger typically produces a more
massive remnant ($\gtrsim 0.4$--$0.7\,M_\odot$; \citealp{han2002}), so the
low inferred mass of Gaia~BH6 ($0.23\,M_\odot$, subject to future higher-S/N
$\log g$ confirmation) particularly favours an unmerged short-period inner
binary.

Intriguingly, this triple-star scenario closely parallels the wide
white-dwarf + BH system Gaia~BH27 ($P=16.3$~yr, $M_{\rm BH}\approx 8.9\,M_\odot$)
just reported by \citet{elbadry2026bh27}, whose massive, rapidly rotating,
magnetic carbon-atmosphere white dwarf is a clear WD+WD merger product
implying a triple-star ancestry. Wide hot-subdwarf + BH binaries such as
Gaia~BH6 and Gaia~BH10 and wide merger-WD + BH binaries such as Gaia~BH27
may thus share a common hierarchical-triple evolutionary channel, in which a
close inner binary evolves (or merges) independently while orbiting a distant
stellar-mass BH. If an unresolved inner companion of mass $M_{\rm in}$ is
still present in Gaia~BH6 or Gaia~BH10, the total inner-binary mass
$M_\star + M_{\rm in}$ enters Gaia's outer mass function in place of $M_1$,
slightly increasing the inferred BH mass. Dedicated time-series spectroscopic
monitoring of both Gaia~BH6 and Gaia~BH10 on timescales of hours to weeks is
therefore urgently needed to search for short-period RV variations, determine
the dynamical parameters of any inner binary, and establish the true total
mass of the luminous component.

\subsection{Caveats and future work}\label{sec:discussion:caveats}

This study represents an initial RV-focused verification of the Gaia DR4
confidence-level-2 sample, and several open tasks remain for future follow-up:
\begin{enumerate}
\item \emph{Per-source spectroscopic parameters and SED fitting:} we
      have not yet derived independent $T_{\rm eff}$, $\log g$, [M/H],
      $v\sin i$, or third-light SED limits for the individual confidence-level-2
      primaries; these are needed to revise $M_1$ and test for faint luminous
      companions.
\item \emph{Unverified and sparse targets:} eleven confidence-level-2
      candidates (nine purely astrometric \texttt{Orbital}
      systems---BHOI-039, 045, 059, 072, 074, 097, 099, 110, and 111---plus
      the two \texttt{SB1}-only systems BHOI-065 and 108) still lack decisive
      multi-epoch RV confirmation and merit targeted ground-based
      spectroscopic follow-up.
\item \emph{Hot subdwarf spectroscopy (Gaia~BH6 and Gaia~BH10):} Our LAMOST +
      TMAP analysis of Gaia~BH6 (Sect.~\ref{sec:results:sdb}) reclassifies the
      primary from sdB to a lower-mass sdO star ($0.23$ vs.\ $0.45\,M_\odot$,
      updating $M_{\rm BH}$ from $9.80$ to $9.39^{+1.65}_{-1.53}\,M_\odot$),
      while most importantly showing a clean optical-to-WISE SED with no
      infrared excess that rules out a luminous cool companion. Because no
      archival optical spectrum is currently available for Gaia~BH10,
      analogous ground-based spectroscopy of Gaia~BH10 (once observable) and
      of the massive confidence-level-2 primaries remains an important goal
      for future observing campaigns.
\end{enumerate}

\section{Summary and Conclusions}\label{sec:conclusions}

We have carried out an independent radial-velocity verification of the
Gaia DR4 dormant BH candidate catalogue, focusing on the \Nuncertain{}
confidence-level-2 (``uncertain'') systems by combining \Nrvsepochs{} Gaia
RVS epoch velocities with \Nextspectra{} archival optical spectra across
\Nexttargets{} targets. Our main conclusions are:

\begin{enumerate}
\item \emph{End-to-end pipeline validation:} Using the exact Gaia DR4 time
      conversion ($\mathrm{MJD}_{\rm RVS}=\texttt{obs\_time\_rv}+55197.0$,
      $T_{\rm peri}=t_{\rm peri}+57936.375$), our pipeline recovers the
      published RV semi-amplitudes of all eight solid
      \texttt{AstroSpectroSB1} BH systems (Gaia~BH1, BH2, BH3, BH4, BH12,
      BH15, BH17, and BH26) to within $0.0$--$1.9\%$
      ($K_{\rm RVS}/K_{\rm cat}=0.981$--$1.012$), with external spectroscopic
      zero-point agreement of $\sim 0.1$~km\,s$^{-1}$ on Gaia~BH1 and BH2.
\item \emph{Importance of inclination projection:} Because Gaia DR4's
      astrometric mass function $f_{\rm M,a}$ is inclination-free, predicting
      the expected RV semi-amplitude requires multiplying by $|\sin i|$
      (Eq.~\ref{eq:kgaia}). Properly accounting for $|\sin i|$ resolves
      apparent amplitude discrepancies in inclined/face-on orbits such as
      Gaia-BHOI-109 ($i=142.2^\circ$) and Gaia-BHOI-043 ($i=167.1^\circ$).
\item \emph{Four confirmed purely astrometric orbits (plus BHOI-104):}
      Independent MCMC Keplerian fits confirm the Gaia astrometric orbits of
      \textbf{Gaia-BHOI-042} ($K_{\rm RV}/K_{\rm pred}=1.05$, $+0.4\sigma$),
      \textbf{Gaia-BHOI-109} ($1.02$, $+0.4\sigma$),
      \textbf{Gaia-BHOI-043} ($1.46$, $+0.7\sigma$), and
      \textbf{Gaia-BHOI-098 / LSS~1922} ($1.29$, $+0.6\sigma$ from 16
      SALT/HRS spectra; fixed-orbit $0.97\pm0.10$). In addition, 58
      hot-star-flagged RVS epochs and 4 UVES spectra of
      \textbf{Gaia-BHOI-104} independently recover its $1889$~d orbit
      ($K_{\rm fix}/K_{\rm pred}=1.05$).
\item \emph{Photocentric dilution versus RV deficits:}
      \textbf{Gaia-BHOI-107} ($K_{\rm RV}/K_{\rm pred}=1.97$, $+4.9\sigma$
      from 20 single-lined RVS epochs verified on Ca~\textsc{ii} and Pa14; its
      6 \texttt{rvs\_epoch\_parameters\_double} rows are shown to be spurious
      Ca~\textsc{ii}--Paschen CCF aliases violating momentum conservation) and
      \textbf{Gaia-BHOI-075} ($K_s/K_a=1.55$,
      $F_2/F_1=0.31$) show strong amplitude excesses diagnostic of
      photocentric dilution by luminous secondaries, disfavouring a purely
      dark binary companion. \textbf{Gaia-BHOI-096} ($K_{\rm RV}/K_{\rm pred}=1.16$,
      $+2.9\sigma$) shows a milder excess, while \textbf{Gaia-BHOI-085}
      ($0.62$, $-2.8\sigma$), \textbf{Gaia-BHOI-123} ($K_s/K_a=0.31$), and
      \textbf{Gaia-BHOI-027} ($e=0.99$, $K_s/K_a=0.73$) show RV-amplitude
      deficits requiring high-resolution follow-up.
\item \emph{Catalogue-wide verification status:} Across the \Nuncertain{}
      confidence-level-2 candidates, 12 systems now have consistent or
      confirmed RV orbits (4 primary fits, 1 hot-star RVS/UVES diagnostic,
      and 7 consistent \texttt{AstroSpectroSB1} systems), 6 show significant
      or mild RV--astrometry discrepancies (BHOI-027, 075, 085, 096, 107,
      123), 2 are spectroscopic-only \texttt{SB1} orbits (BHOI-065, 108), and
      9 remain weakly constrained or unverified (BHOI-039, 045, 059, 072,
      074, 097, 099, 110, 111).
\item \emph{Spectroscopic reclassification of Gaia~BH6 as an sdO + BH binary
      and triple-star evolutionary channel:}
      LAMOST LRS non-LTE \texttt{XTGRID} fitting ($T_{\rm eff}=50{,}620$~K,
      $\log g=5.759$, $\log[n(\mathrm{He})/n(\mathrm{H})]=-1.478$) and TMAP
      broadband SED modelling ($R=0.105\pm0.002\,R_\odot$,
      $A_V=0.676^{+0.036}_{-0.038}$~mag, with no infrared excess) reclassify
      the visible star of Gaia~BH6 from sdB to sdO, yielding a revised
      primary mass $M_\star=0.23\pm0.01\,M_\odot$ and an updated BH mass
      $M_{\rm BH}=9.39^{+1.65}_{-1.53}\,M_\odot$ (Table~\ref{tab:stellar};
      Gaia~BH10 currently lacks archival optical spectra and awaits future
      ground-based spectroscopy). Given
      the ultra-wide, eccentric orbits of Gaia~BH6 ($P=2951$~d, $e=0.49$)
      and Gaia~BH10 ($P=1820$~d, $e=0.15$), envelope stripping by the BH is
      unlikely; both systems likely originate from hierarchical triples
      (either a surviving short-period inner binary or an inner merger),
      sharing an evolutionary pathway with the merger-WD + BH binary
      Gaia~BH27 \citep{elbadry2026bh27} and motivating short-timescale
      time-series spectroscopic monitoring.
\end{enumerate}

\begin{acknowledgments}
This work has made use of data from the European Space Agency (ESA) mission
{\it Gaia} (\url{https://www.cosmos.esa.int/gaia}), processed by the {\it Gaia}
Data Processing and Analysis Consortium (DPAC). We thank the ESA Gaia Archive
at ESAC for making DR4 epoch astrometry, epoch radial velocities, and epoch
RVS spectra publicly available. We acknowledge archival spectroscopic data
from LAMOST (Guoshoujing Telescope), SDSS-V, DESI, RAVE, GALAH, the ESO
Science Archive Facility (ESPRESSO, UVES, X-SHOOTER, CRIRES, FEROS, HARPS,
NTT/EMMI), the Southern African Large Telescope (SALT/HRS, program
2019-1-MLT-003), Mercator/HERMES, and the Ond\v{r}ejov 2-m telescope.
\end{acknowledgments}

\facilities{Gaia, LAMOST, SDSS, DESI, RAVE, GALAH, SALT (HRS), ESO:VLT
(ESPRESSO, UVES, X-SHOOTER, CRIRES), ESO:2.2m (FEROS), ESO:3.6m (HARPS),
NTT (EMMI), Mercator:1.2m (HERMES), Ond\v{r}ejov:2m, APASS, 2MASS, WISE}

\software{\texttt{astropy} \citep{2013A&A...558A..33A,2018AJ....156..123A,2022ApJ...935..167A},
\texttt{numpy} \citep{2020Natur.585..357H},
\texttt{scipy} \citep{2020NatMe..17..261V},
\texttt{matplotlib} \citep{2007CSE.....9...90H},
\texttt{pandas} \citep{2010PythonDataAnalysis},
\texttt{emcee} \citep{foremanmackey2013},
\texttt{XTGRID} \citep{2019ASPC..519..117N},
\texttt{TLUSTY}/\texttt{SYNSPEC} \citep{1995ApJ...439..875H,2007ApJS..169...83L,2017arXiv170601937H},
\texttt{VOSA} \citep{2008A&A...492..277B},
\texttt{extinction} \citep{2016zndo....804967B},
\texttt{PyAstronomy} \citep{czesla2019},
\texttt{PyReduce} \citep{piskunov2021}}

\appendix

\section{Spectroscopic Reduction Provenance and Wavelength Frames}\label{app:spectra}

Almost all external spectra entering our RV compilation are official
observatory or survey pipeline products, including the 16 SALT/HRS spectra
of Gaia-BHOI-098 (official SALT MIDAS HRS pipeline \texttt{\_u1wm}/\texttt{\_uwm}
products). Only two locally reduced optical products enter the RV compilation
and are flagged accordingly in our provenance log:
\begin{itemize}
\item \emph{NTT/EMMI} (Gaia-BHOI-096 / HD~100198, 2003 June 5, program
      \texttt{71.D-0151(A)}): two red-arm exposures (7474--8909~\AA, air
      wavelengths) reduced locally and measured via the Ca~\textsc{ii}
      triplet (quality~C; not included in the RVS-only MCMC fit).
\item \emph{HARPSPOL} (Gaia-BHOI-086 / HR~Car, confidence level~3, 2025
      April 23): reduced with \texttt{PyReduce} \citep{piskunov2021} (quality~C, He~\textsc{i} lines).
\end{itemize}
Two archival NIR VLT/CRIRES datasets (Gaia-BHOI-067 and Gaia-BHOI-104) and
one locally reduced Keck/HIRES spectrum (Gaia-BHOI-082, provisional
wavelength solution) are excluded from the optical RV table. For
Gaia-BHOI-104, UVES products are on an air topocentric wavelength scale while
the 2025 $J/H$-band CRIRES spectra are on a vacuum topocentric scale; frame
alignment was verified against ESO \texttt{SkyCalc} \citep{noll2012} telluric transmission spectra
(masking $\tau<0.95$ in UVES and $\tau<0.70$ in CRIRES).

\section{Data Availability and Reproducibility}\label{app:data}

All Gaia DR4 epoch radial velocities and orbital parameters used in this
paper are publicly available through the ESA Gaia Archive
(\texttt{gaiadr4.bh\_two\_body\_orbit},
\texttt{gaiadr4.rvs\_epoch\_parameters\_single}, and
\texttt{gaiadr4.rvs\_epoch\_parameters\_double}). The compiled RV tables,
standalone target-by-target MCMC fitting scripts, posterior chains, and
figure-generation scripts will be released alongside the revised version of
this manuscript.

\clearpage
\onecolumngrid
\section{Radial-velocity curves of the individual confidence-level-2 targets}\label{app:rv}

The panels below display the radial-velocity time series in a uniform style for all 26 confidence-level-2 candidates with Gaia RVS and/or external archival spectra (the remaining three targets---BHOI-045, 099, and 110---lack validated RV curves). Black stars show valid Gaia RVS epochs ($\mathrm{MJD}=\texttt{obs\_time\_rv}+55197.0$), open grey circles show flagged RVS epochs where applicable, and coloured squares show external archival spectra. For \texttt{AstroSpectroSB1} and \texttt{SB1} targets, solid black curves trace Gaia's published RV orbit. For the 10 fitted purely astrometric (\texttt{Orbital}) targets (7 primary and 3 exploratory MCMC fits) plus the hot-star RVS + UVES diagnostic of BHOI-104, red solid curves and shaded bands show our Keplerian fits and blue dashed curves show the inclination-projected Gaia astrometric prediction $K_{\rm pred}$ (Eq.~\ref{eq:kgaia}), with O$-$C residuals beneath each fitted panel.

\refstepcounter{rvfig}
\begin{center}
\iffullfigs
\includegraphics[width=0.76\textwidth,height=0.38\textheight,keepaspectratio]{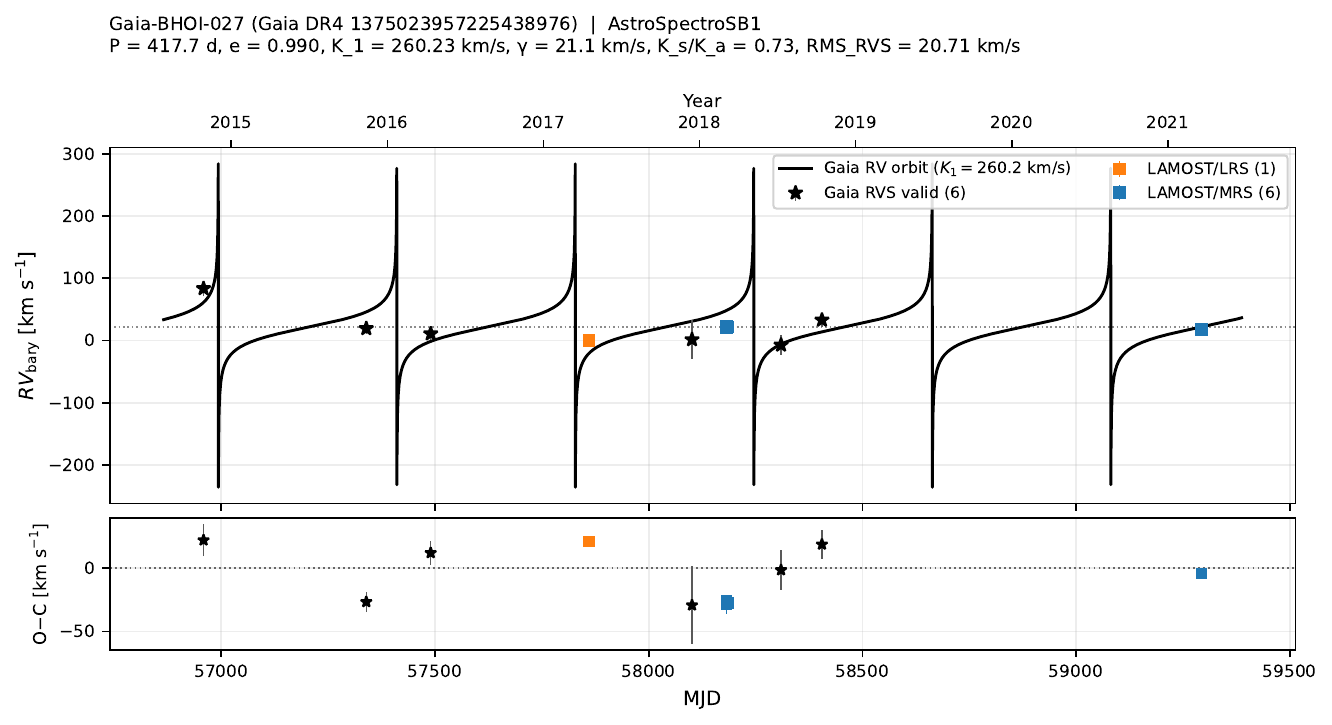}
\else
\fbox{\parbox{0.85\columnwidth}{\centering\ttfamily Gaia-BHOI-027-1375023957225438976-rv.pdf}}
\fi
\end{center}
\noindent\textbf{Figure \thervfig.} Radial-velocity time series of Gaia-BHOI-027 (Gaia DR4 \texttt{1375023957225438976}).\label{fig:rv:027}
\vspace{0.9em}

\refstepcounter{rvfig}
\begin{center}
\iffullfigs
\includegraphics[width=0.76\textwidth,height=0.38\textheight,keepaspectratio]{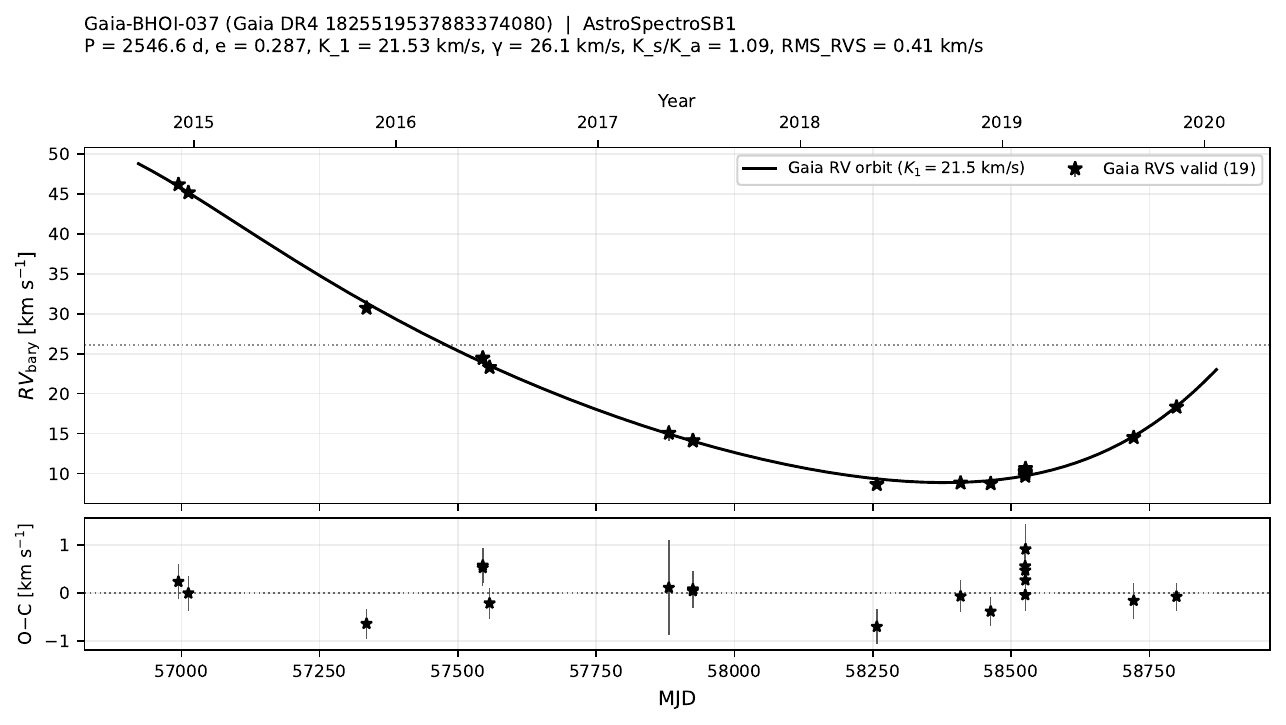}
\else
\fbox{\parbox{0.85\columnwidth}{\centering\ttfamily Gaia-BHOI-037-1825519537883374080-rv.pdf}}
\fi
\end{center}
\noindent\textbf{Figure \thervfig.} Radial-velocity time series of Gaia-BHOI-037 (Gaia DR4 \texttt{1825519537883374080}).\label{fig:rv:037}
\vspace{0.9em}

\refstepcounter{rvfig}
\begin{center}
\iffullfigs
\includegraphics[width=0.76\textwidth,height=0.38\textheight,keepaspectratio]{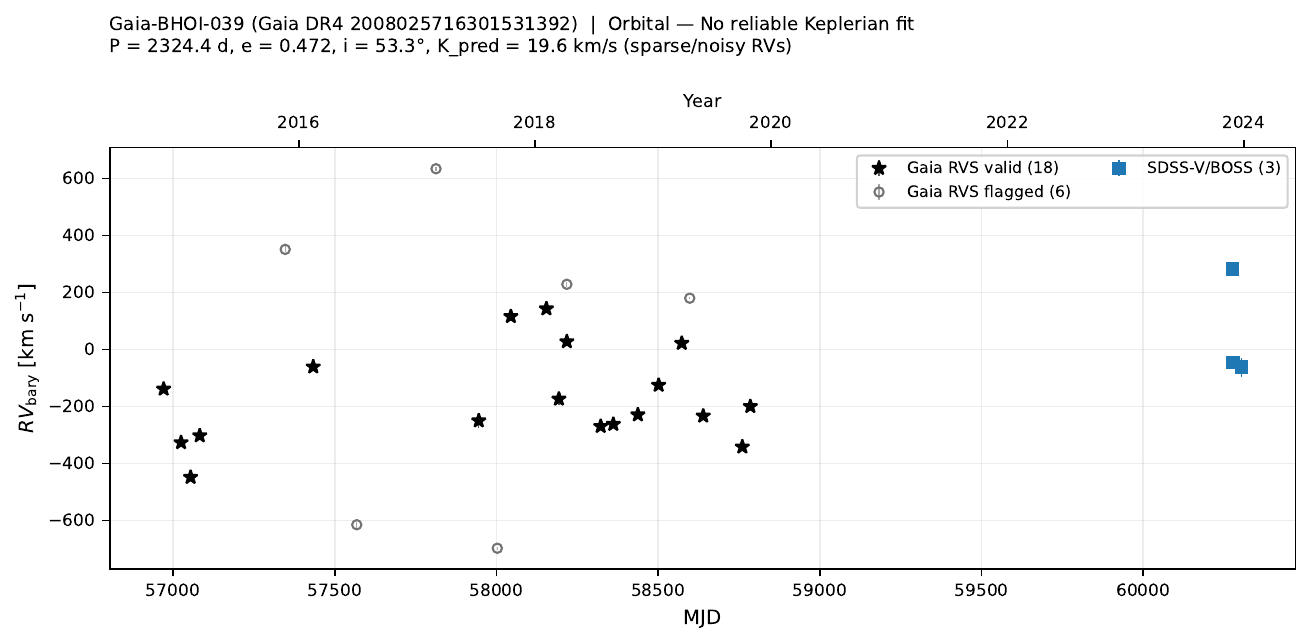}
\else
\fbox{\parbox{0.85\columnwidth}{\centering\ttfamily Gaia-BHOI-039-2008025716301531392-rv.pdf}}
\fi
\end{center}
\noindent\textbf{Figure \thervfig.} Radial-velocity time series of Gaia-BHOI-039 (Gaia DR4 \texttt{2008025716301531392}).\label{fig:rv:039}
\vspace{0.9em}

\refstepcounter{rvfig}
\begin{center}
\iffullfigs
\includegraphics[width=0.76\textwidth,height=0.38\textheight,keepaspectratio]{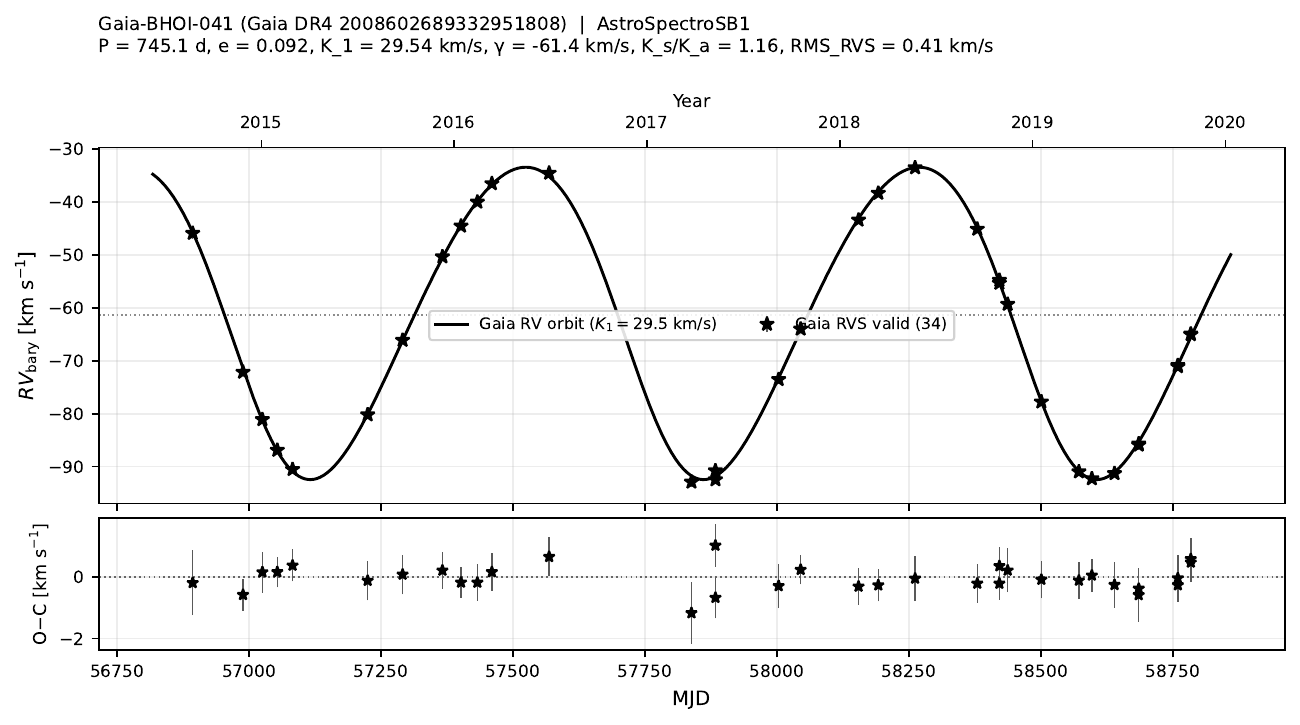}
\else
\fbox{\parbox{0.85\columnwidth}{\centering\ttfamily Gaia-BHOI-041-2008602689332951808-rv.pdf}}
\fi
\end{center}
\noindent\textbf{Figure \thervfig.} Radial-velocity time series of Gaia-BHOI-041 (Gaia DR4 \texttt{2008602689332951808}).\label{fig:rv:041}
\vspace{0.9em}

\refstepcounter{rvfig}
\begin{center}
\iffullfigs
\includegraphics[width=0.76\textwidth,height=0.38\textheight,keepaspectratio]{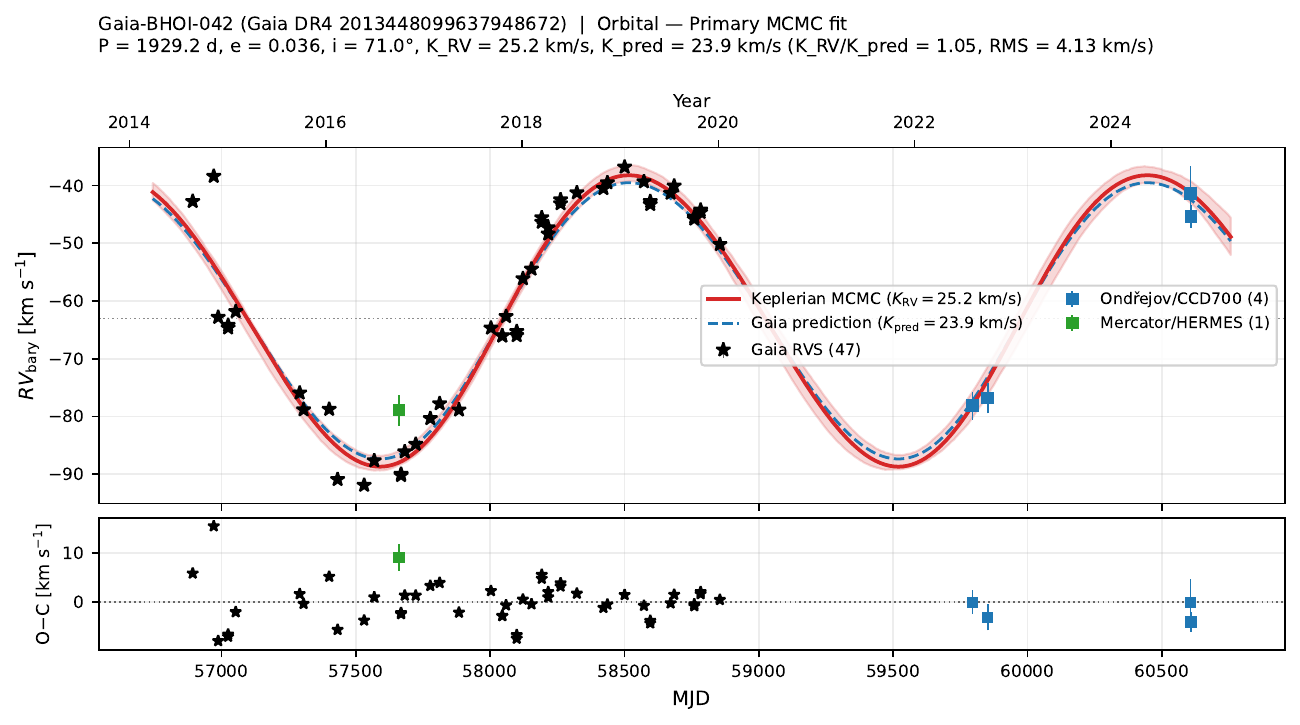}
\else
\fbox{\parbox{0.85\columnwidth}{\centering\ttfamily Gaia-BHOI-042-2013448099637948672-rv.pdf}}
\fi
\end{center}
\noindent\textbf{Figure \thervfig.} Radial-velocity time series of Gaia-BHOI-042 (Gaia DR4 \texttt{2013448099637948672}).\label{fig:rv:042}
\vspace{0.9em}

\refstepcounter{rvfig}
\begin{center}
\iffullfigs
\includegraphics[width=0.76\textwidth,height=0.38\textheight,keepaspectratio]{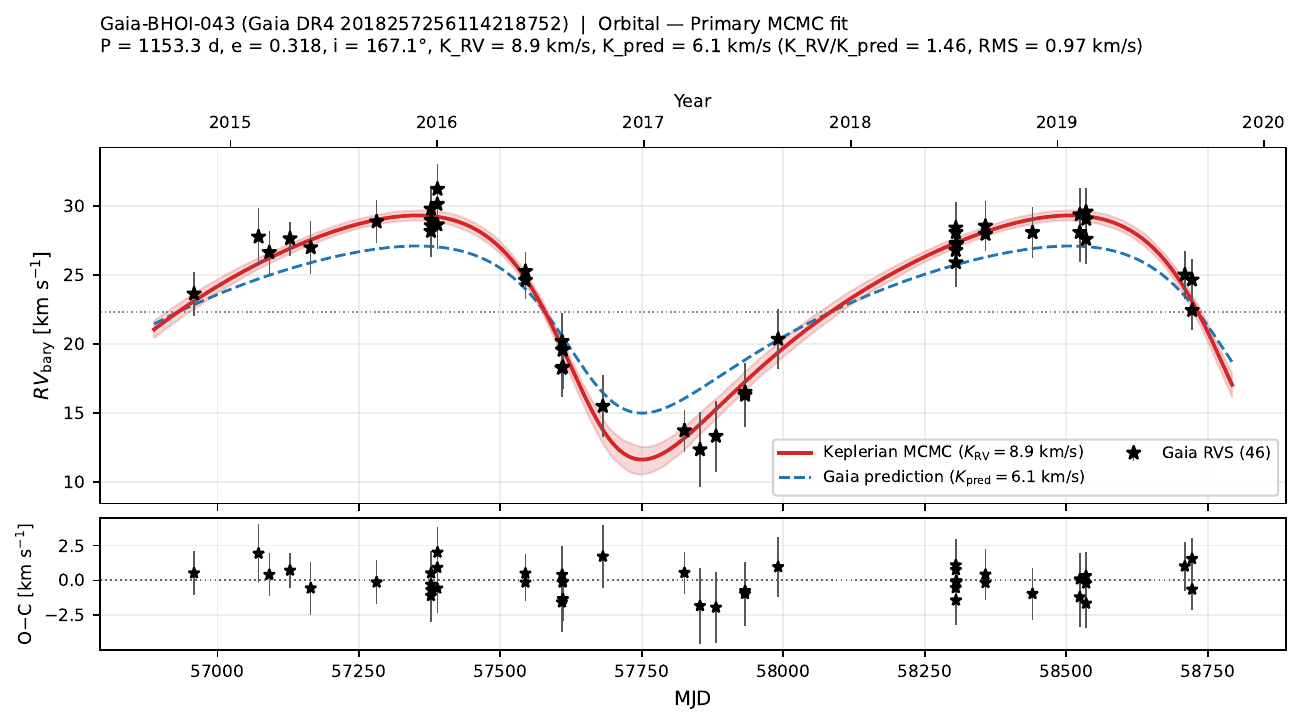}
\else
\fbox{\parbox{0.85\columnwidth}{\centering\ttfamily Gaia-BHOI-043-2018257256114218752-rv.pdf}}
\fi
\end{center}
\noindent\textbf{Figure \thervfig.} Radial-velocity time series of Gaia-BHOI-043 (Gaia DR4 \texttt{2018257256114218752}).\label{fig:rv:043}
\vspace{0.9em}

\refstepcounter{rvfig}
\begin{center}
\iffullfigs
\includegraphics[width=0.76\textwidth,height=0.38\textheight,keepaspectratio]{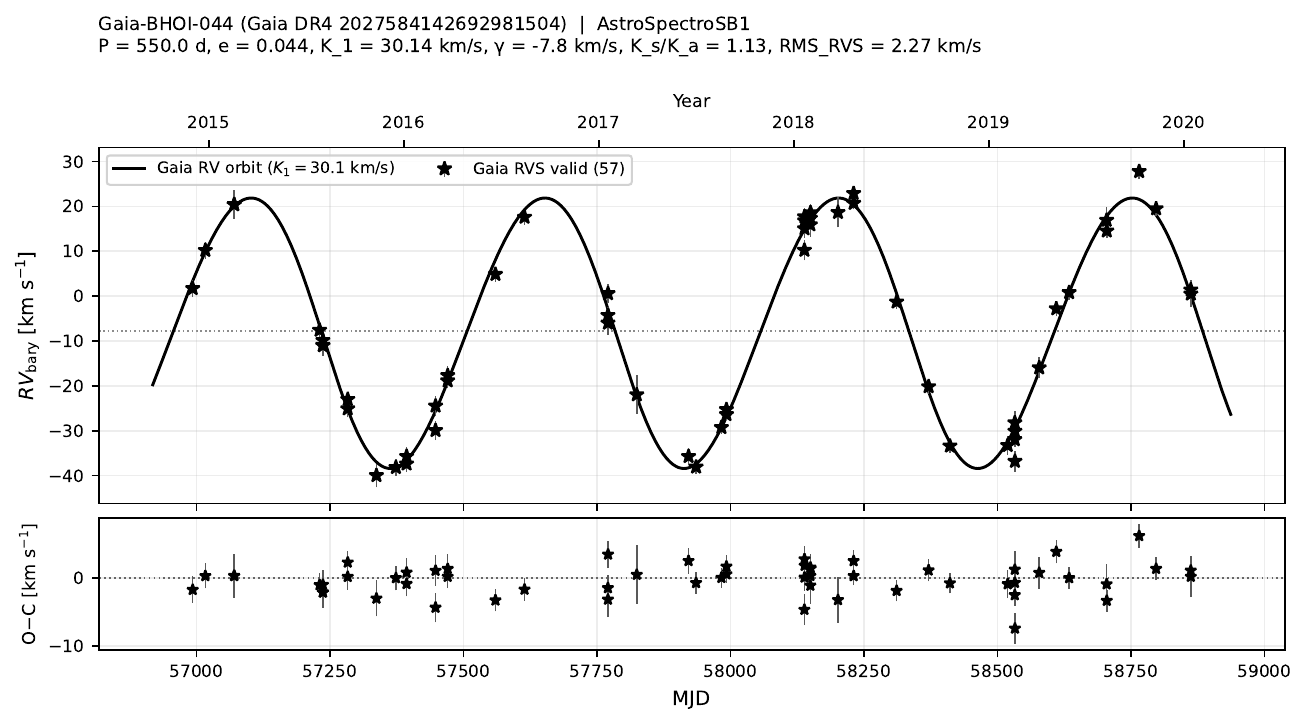}
\else
\fbox{\parbox{0.85\columnwidth}{\centering\ttfamily Gaia-BHOI-044-2027584142692981504-rv.pdf}}
\fi
\end{center}
\noindent\textbf{Figure \thervfig.} Radial-velocity time series of Gaia-BHOI-044 (Gaia DR4 \texttt{2027584142692981504}).\label{fig:rv:044}
\vspace{0.9em}

\refstepcounter{rvfig}
\begin{center}
\iffullfigs
\includegraphics[width=0.76\textwidth,height=0.38\textheight,keepaspectratio]{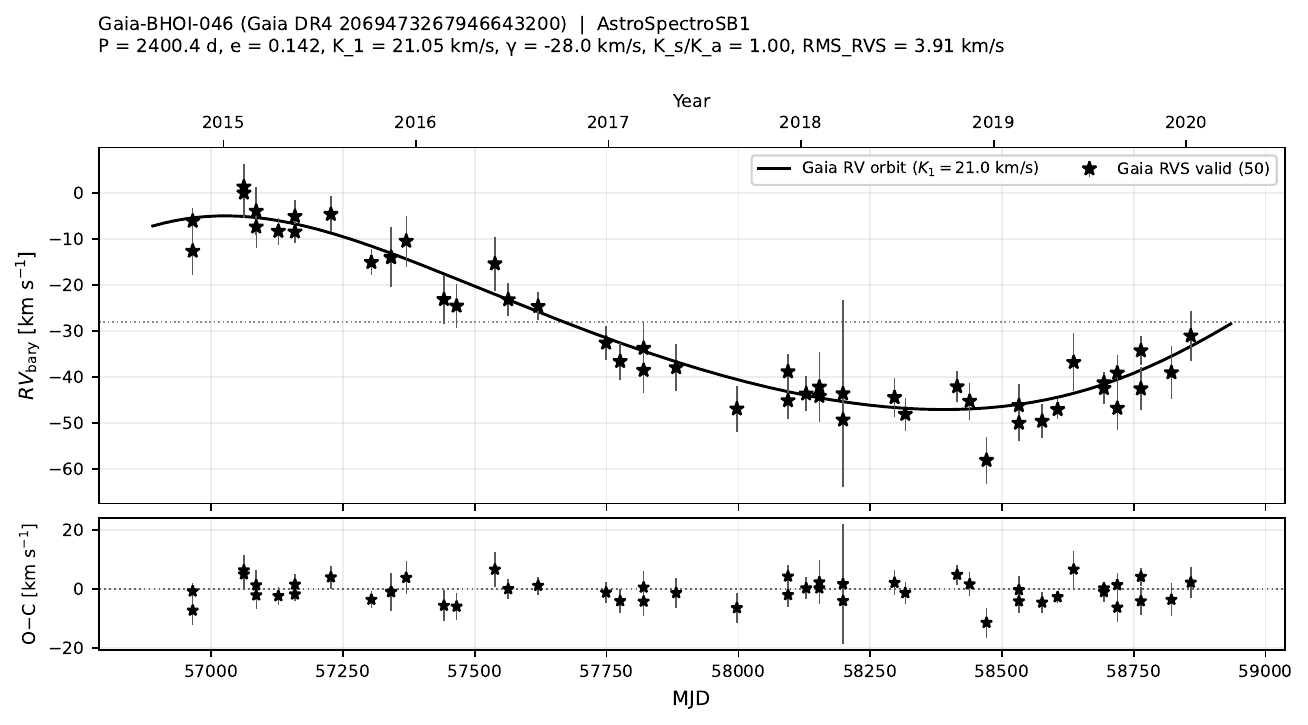}
\else
\fbox{\parbox{0.85\columnwidth}{\centering\ttfamily Gaia-BHOI-046-2069473267946643200-rv.pdf}}
\fi
\end{center}
\noindent\textbf{Figure \thervfig.} Radial-velocity time series of Gaia-BHOI-046 (Gaia DR4 \texttt{2069473267946643200}).\label{fig:rv:046}
\vspace{0.9em}

\refstepcounter{rvfig}
\begin{center}
\iffullfigs
\includegraphics[width=0.76\textwidth,height=0.38\textheight,keepaspectratio]{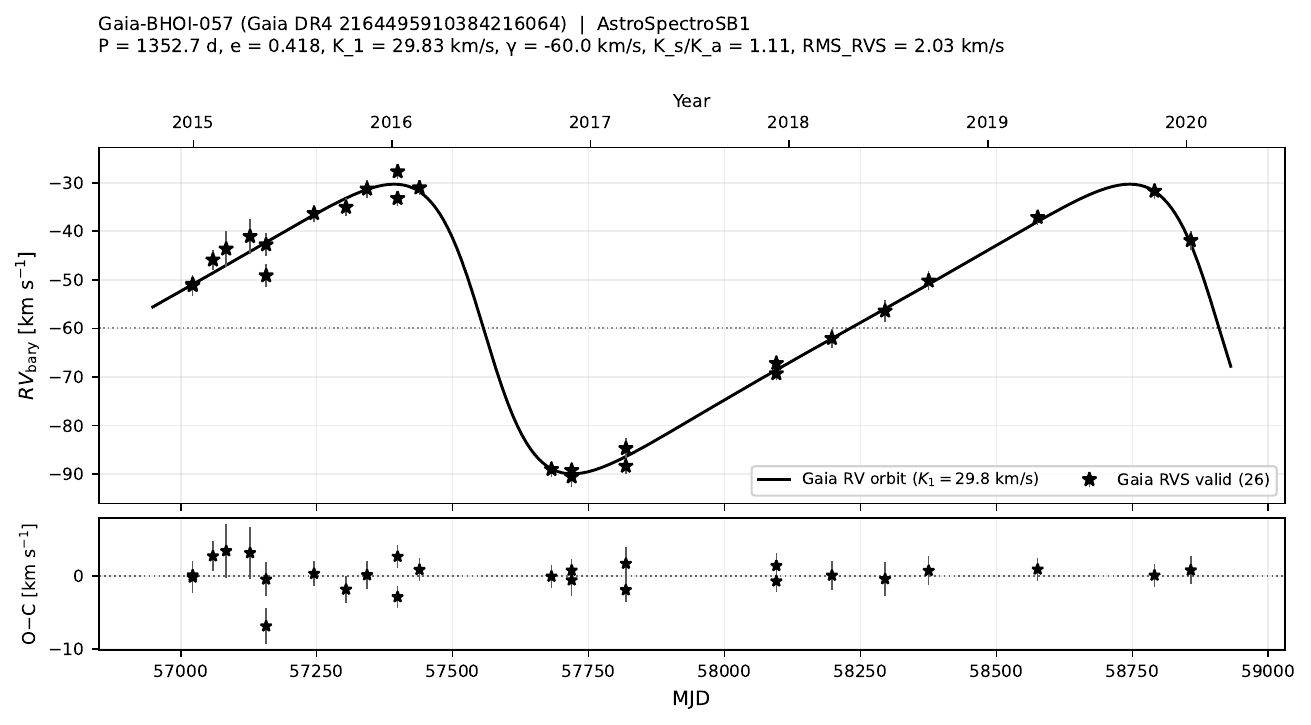}
\else
\fbox{\parbox{0.85\columnwidth}{\centering\ttfamily Gaia-BHOI-057-2164495910384216064-rv.pdf}}
\fi
\end{center}
\noindent\textbf{Figure \thervfig.} Radial-velocity time series of Gaia-BHOI-057 (Gaia DR4 \texttt{2164495910384216064}).\label{fig:rv:057}
\vspace{0.9em}

\refstepcounter{rvfig}
\begin{center}
\iffullfigs
\includegraphics[width=0.76\textwidth,height=0.38\textheight,keepaspectratio]{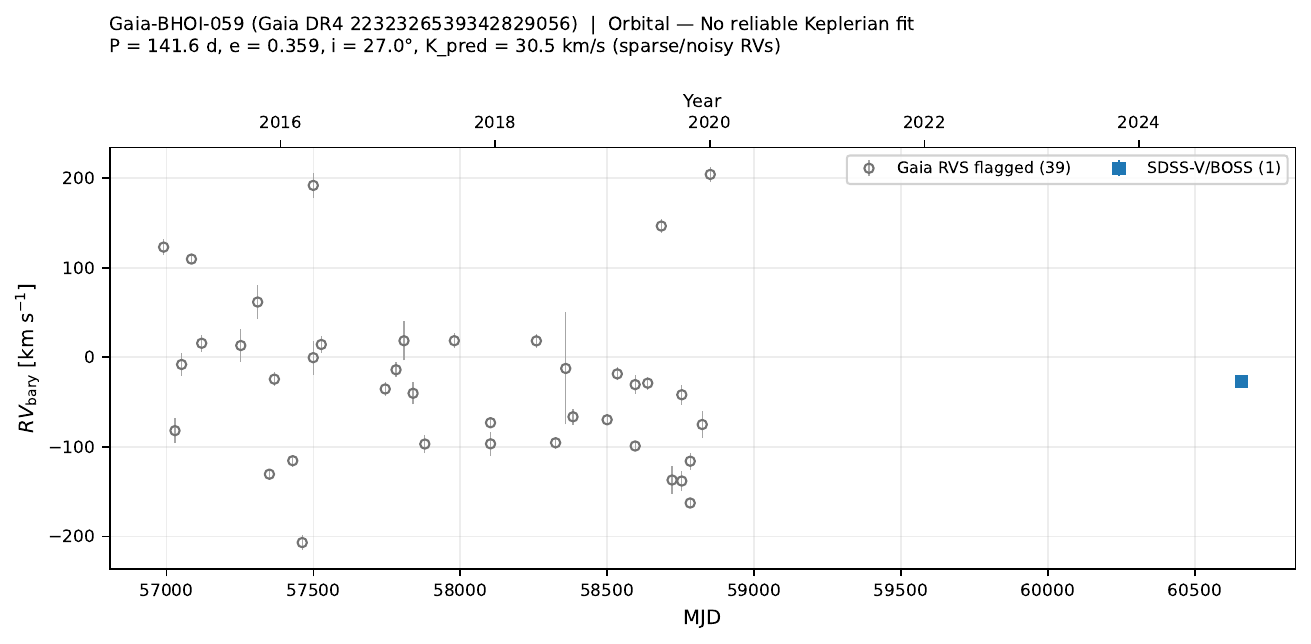}
\else
\fbox{\parbox{0.85\columnwidth}{\centering\ttfamily Gaia-BHOI-059-2232326539342829056-rv.pdf}}
\fi
\end{center}
\noindent\textbf{Figure \thervfig.} Radial-velocity time series of Gaia-BHOI-059 (Gaia DR4 \texttt{2232326539342829056}).\label{fig:rv:059}
\vspace{0.9em}

\refstepcounter{rvfig}
\begin{center}
\iffullfigs
\includegraphics[width=0.76\textwidth,height=0.38\textheight,keepaspectratio]{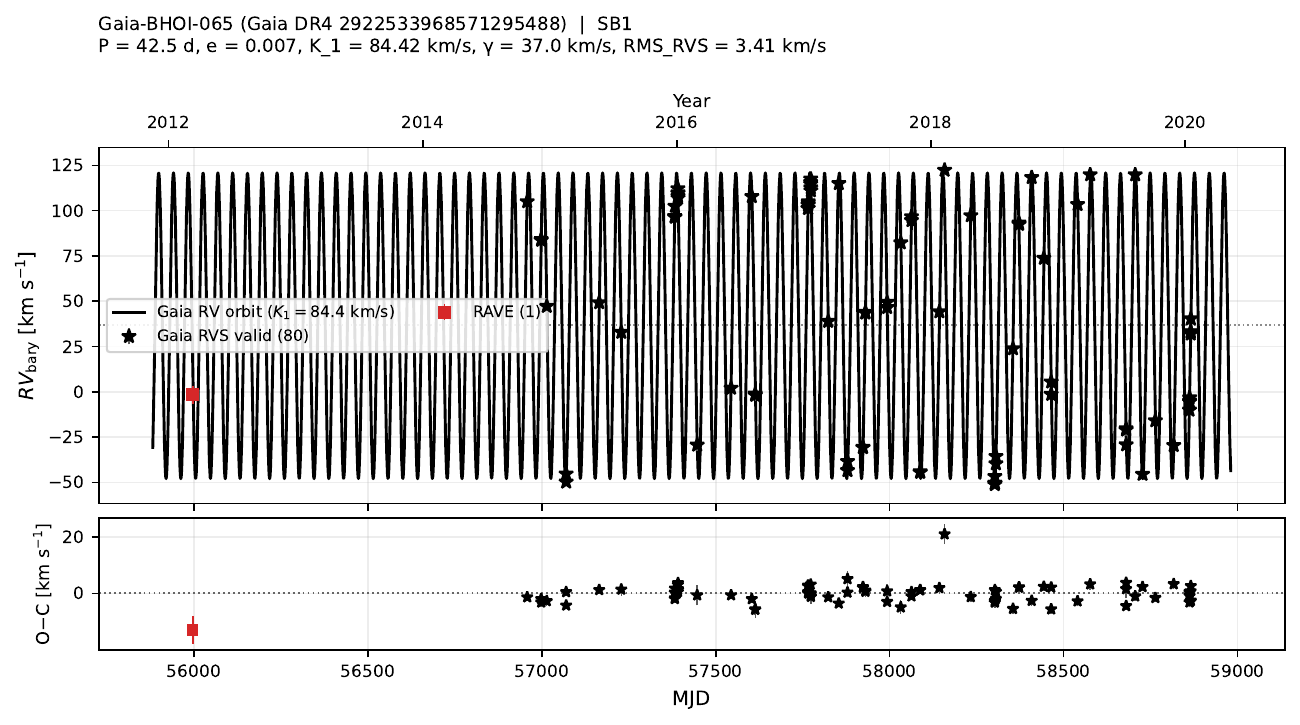}
\else
\fbox{\parbox{0.85\columnwidth}{\centering\ttfamily Gaia-BHOI-065-2922533968571295488-rv.pdf}}
\fi
\end{center}
\noindent\textbf{Figure \thervfig.} Radial-velocity time series of Gaia-BHOI-065 (Gaia DR4 \texttt{2922533968571295488}).\label{fig:rv:065}
\vspace{0.9em}

\refstepcounter{rvfig}
\begin{center}
\iffullfigs
\includegraphics[width=0.76\textwidth,height=0.38\textheight,keepaspectratio]{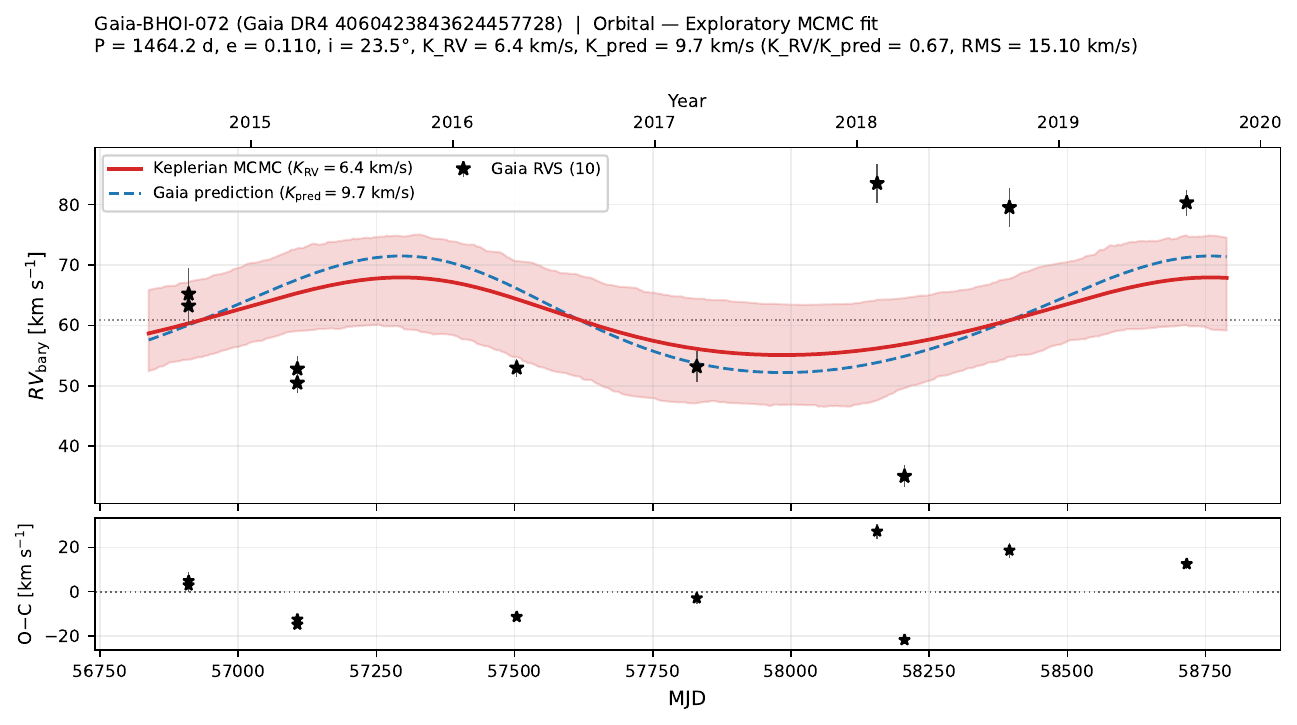}
\else
\fbox{\parbox{0.85\columnwidth}{\centering\ttfamily Gaia-BHOI-072-4060423843624457728-rv.pdf}}
\fi
\end{center}
\noindent\textbf{Figure \thervfig.} Radial-velocity time series of Gaia-BHOI-072 (Gaia DR4 \texttt{4060423843624457728}).\label{fig:rv:072}
\vspace{0.9em}

\refstepcounter{rvfig}
\begin{center}
\iffullfigs
\includegraphics[width=0.76\textwidth,height=0.38\textheight,keepaspectratio]{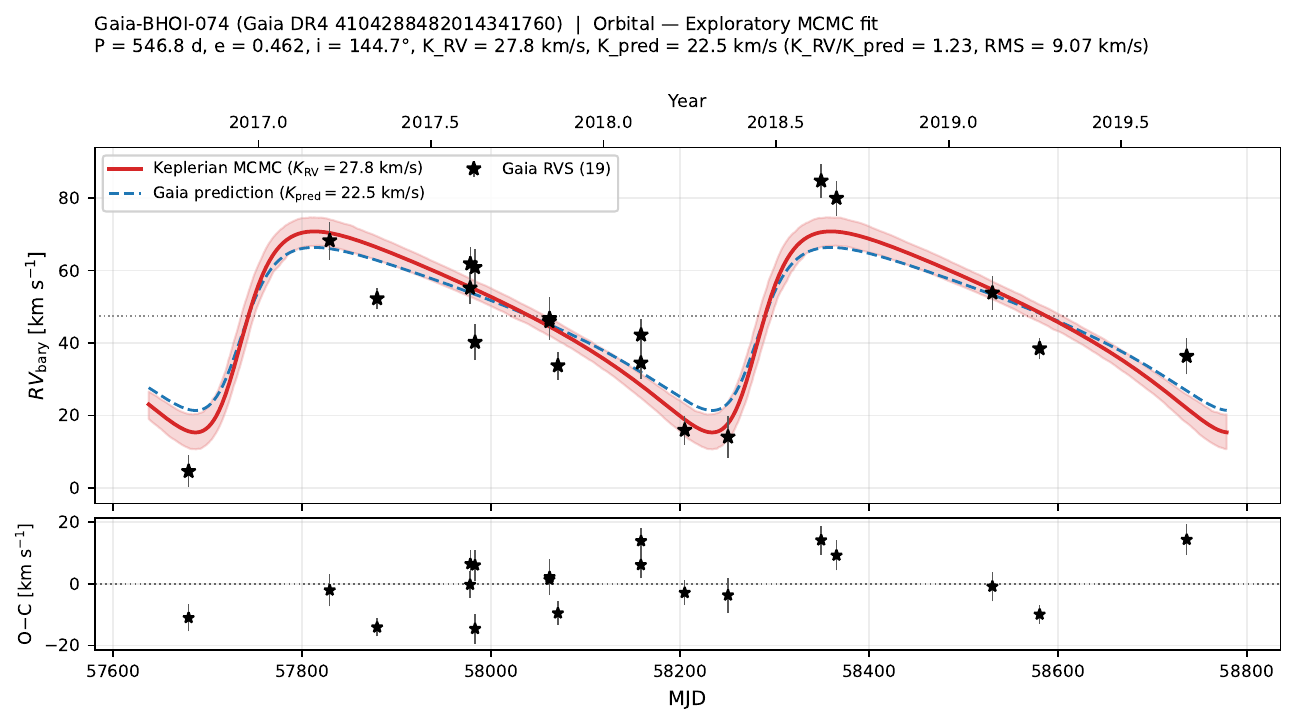}
\else
\fbox{\parbox{0.85\columnwidth}{\centering\ttfamily Gaia-BHOI-074-4104288482014341760-rv.pdf}}
\fi
\end{center}
\noindent\textbf{Figure \thervfig.} Radial-velocity time series of Gaia-BHOI-074 (Gaia DR4 \texttt{4104288482014341760}).\label{fig:rv:074}
\vspace{0.9em}

\refstepcounter{rvfig}
\begin{center}
\iffullfigs
\includegraphics[width=0.76\textwidth,height=0.38\textheight,keepaspectratio]{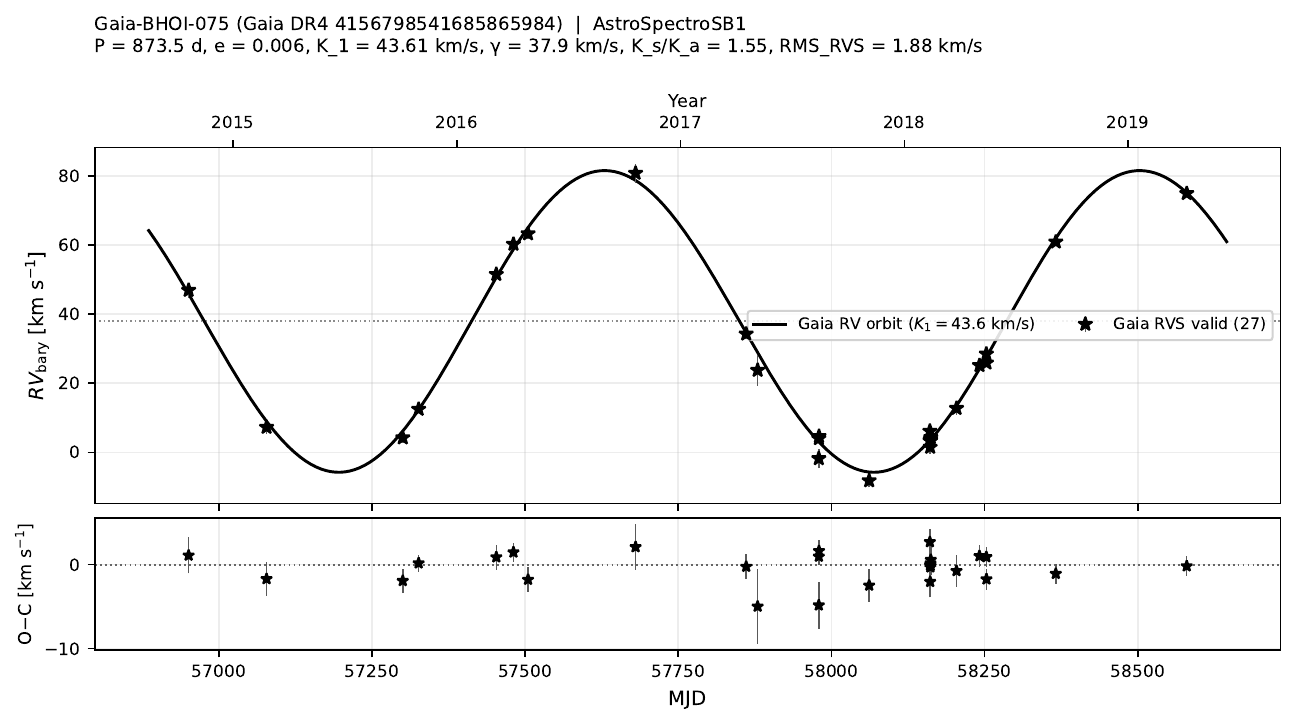}
\else
\fbox{\parbox{0.85\columnwidth}{\centering\ttfamily Gaia-BHOI-075-4156798541685865984-rv.pdf}}
\fi
\end{center}
\noindent\textbf{Figure \thervfig.} Radial-velocity time series of Gaia-BHOI-075 (Gaia DR4 \texttt{4156798541685865984}).\label{fig:rv:075}
\vspace{0.9em}

\refstepcounter{rvfig}
\begin{center}
\iffullfigs
\includegraphics[width=0.76\textwidth,height=0.38\textheight,keepaspectratio]{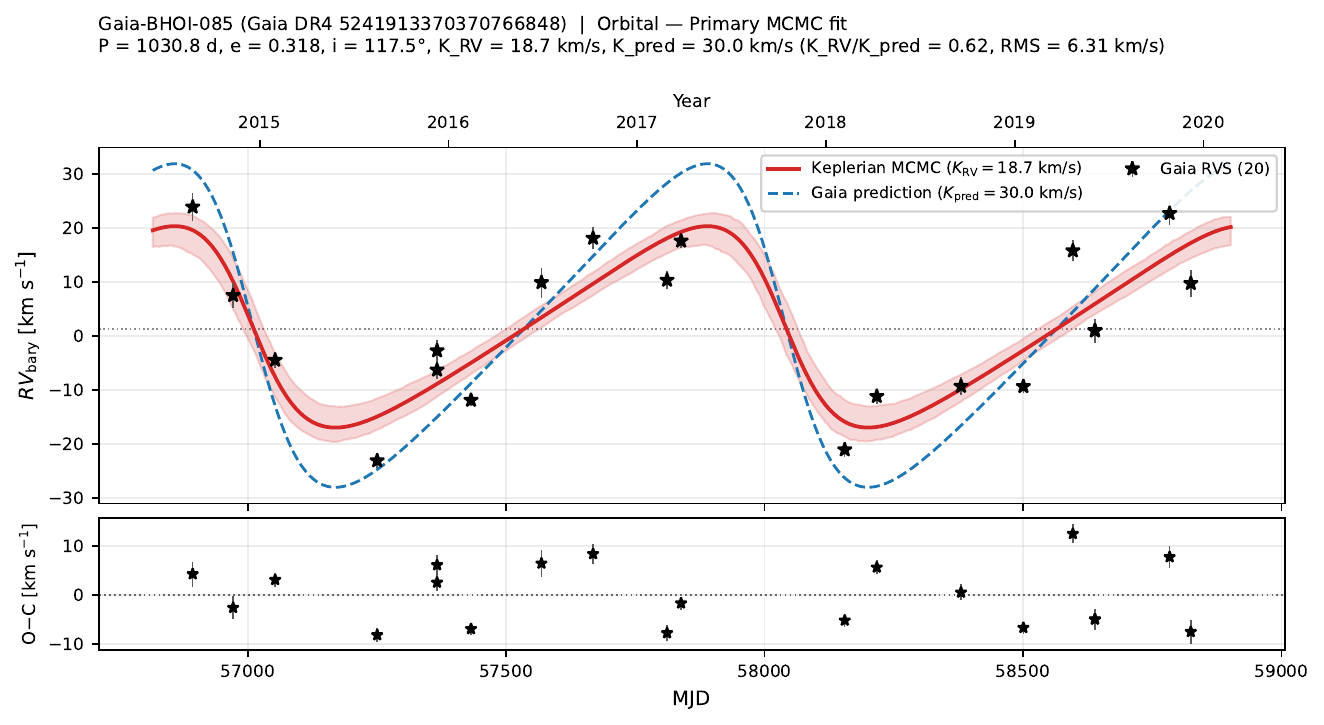}
\else
\fbox{\parbox{0.85\columnwidth}{\centering\ttfamily Gaia-BHOI-085-5241913370370766848-rv.pdf}}
\fi
\end{center}
\noindent\textbf{Figure \thervfig.} Radial-velocity time series of Gaia-BHOI-085 (Gaia DR4 \texttt{5241913370370766848}).\label{fig:rv:085}
\vspace{0.9em}

\refstepcounter{rvfig}
\begin{center}
\iffullfigs
\includegraphics[width=0.76\textwidth,height=0.38\textheight,keepaspectratio]{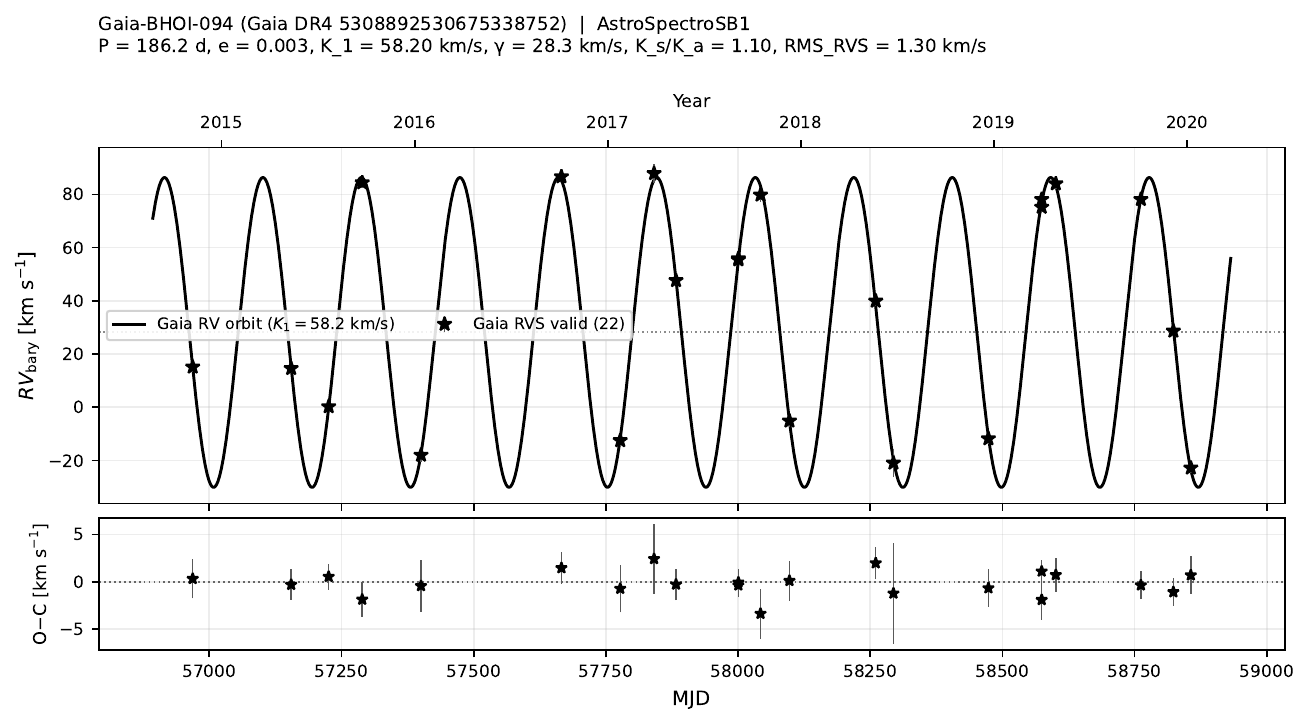}
\else
\fbox{\parbox{0.85\columnwidth}{\centering\ttfamily Gaia-BHOI-094-5308892530675338752-rv.pdf}}
\fi
\end{center}
\noindent\textbf{Figure \thervfig.} Radial-velocity time series of Gaia-BHOI-094 (Gaia DR4 \texttt{5308892530675338752}).\label{fig:rv:094}
\vspace{0.9em}

\refstepcounter{rvfig}
\begin{center}
\iffullfigs
\includegraphics[width=0.76\textwidth,height=0.38\textheight,keepaspectratio]{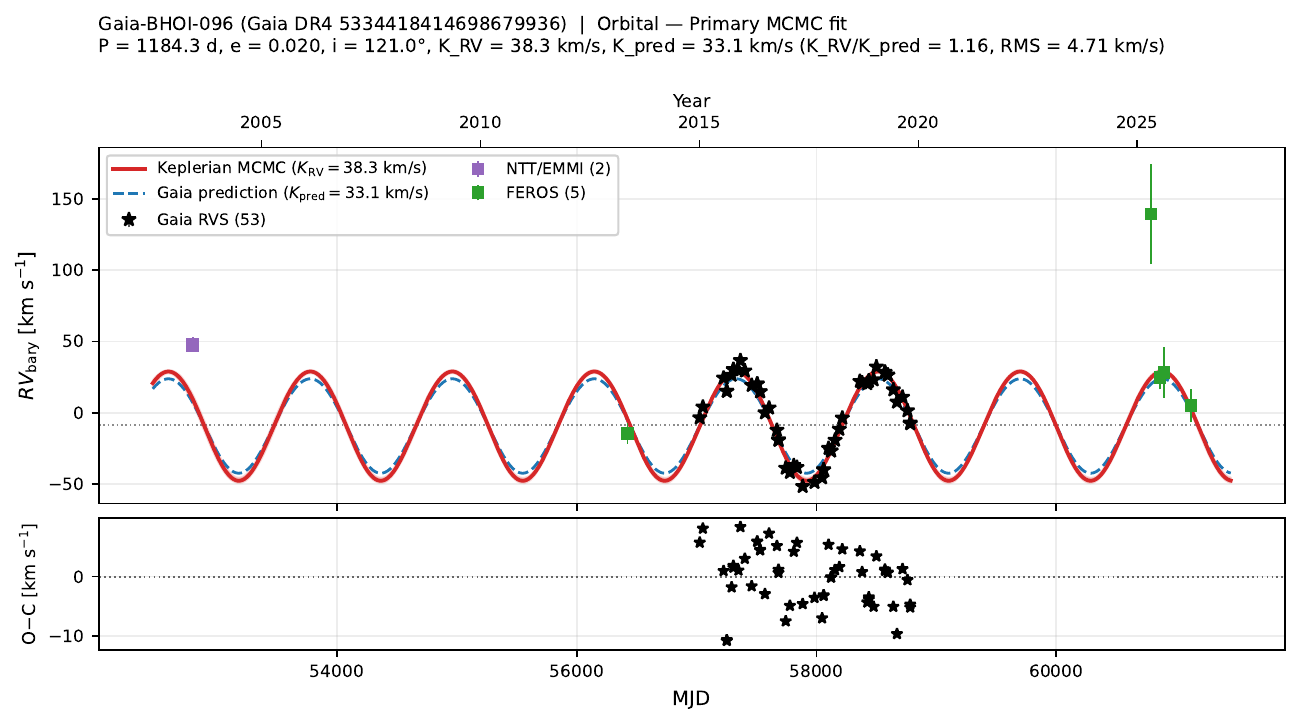}
\else
\fbox{\parbox{0.85\columnwidth}{\centering\ttfamily Gaia-BHOI-096-5334418414698679936-rv.pdf}}
\fi
\end{center}
\noindent\textbf{Figure \thervfig.} Radial-velocity time series of Gaia-BHOI-096 (Gaia DR4 \texttt{5334418414698679936}).\label{fig:rv:096}
\vspace{0.9em}

\refstepcounter{rvfig}
\begin{center}
\iffullfigs
\includegraphics[width=0.76\textwidth,height=0.38\textheight,keepaspectratio]{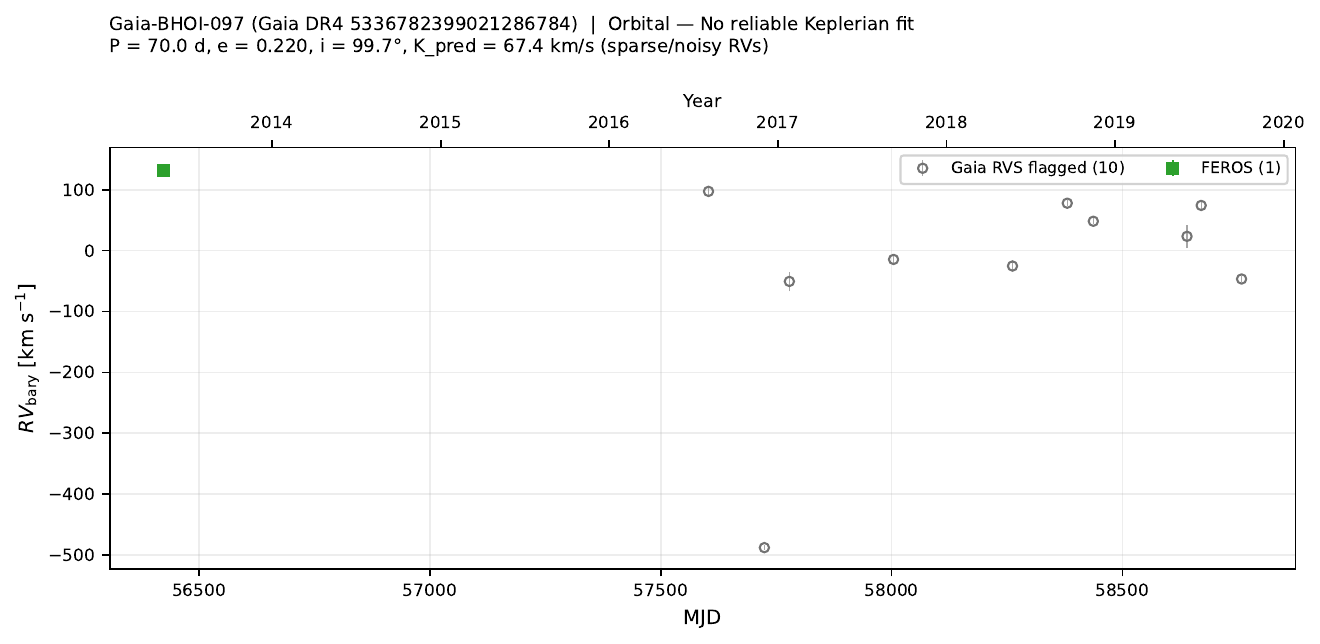}
\else
\fbox{\parbox{0.85\columnwidth}{\centering\ttfamily Gaia-BHOI-097-5336782399021286784-rv.pdf}}
\fi
\end{center}
\noindent\textbf{Figure \thervfig.} Radial-velocity time series of Gaia-BHOI-097 (Gaia DR4 \texttt{5336782399021286784}).\label{fig:rv:097}
\vspace{0.9em}

\refstepcounter{rvfig}
\begin{center}
\iffullfigs
\includegraphics[width=0.76\textwidth,height=0.38\textheight,keepaspectratio]{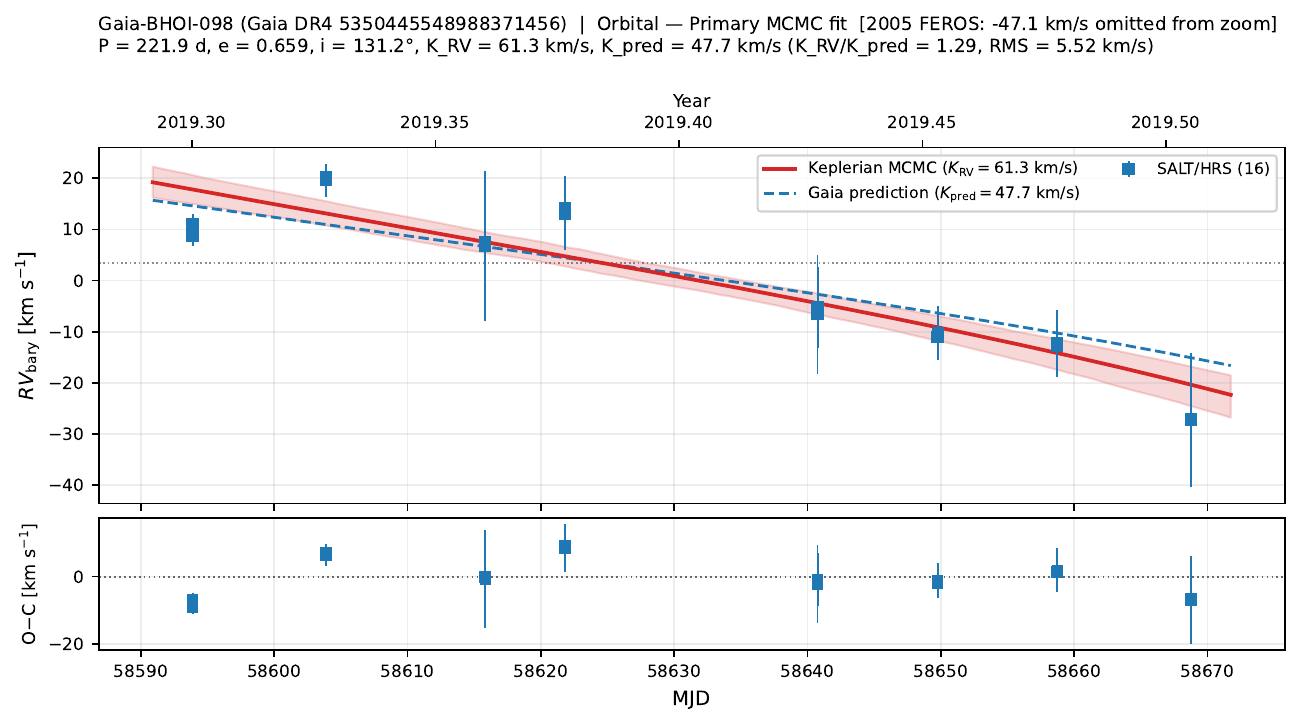}
\else
\fbox{\parbox{0.85\columnwidth}{\centering\ttfamily Gaia-BHOI-098-5350445548988371456-rv.pdf}}
\fi
\end{center}
\noindent\textbf{Figure \thervfig.} Radial-velocity time series of Gaia-BHOI-098 (Gaia DR4 \texttt{5350445548988371456}).\label{fig:rv:098}
\vspace{0.9em}

\refstepcounter{rvfig}
\begin{center}
\iffullfigs
\includegraphics[width=0.76\textwidth,height=0.38\textheight,keepaspectratio]{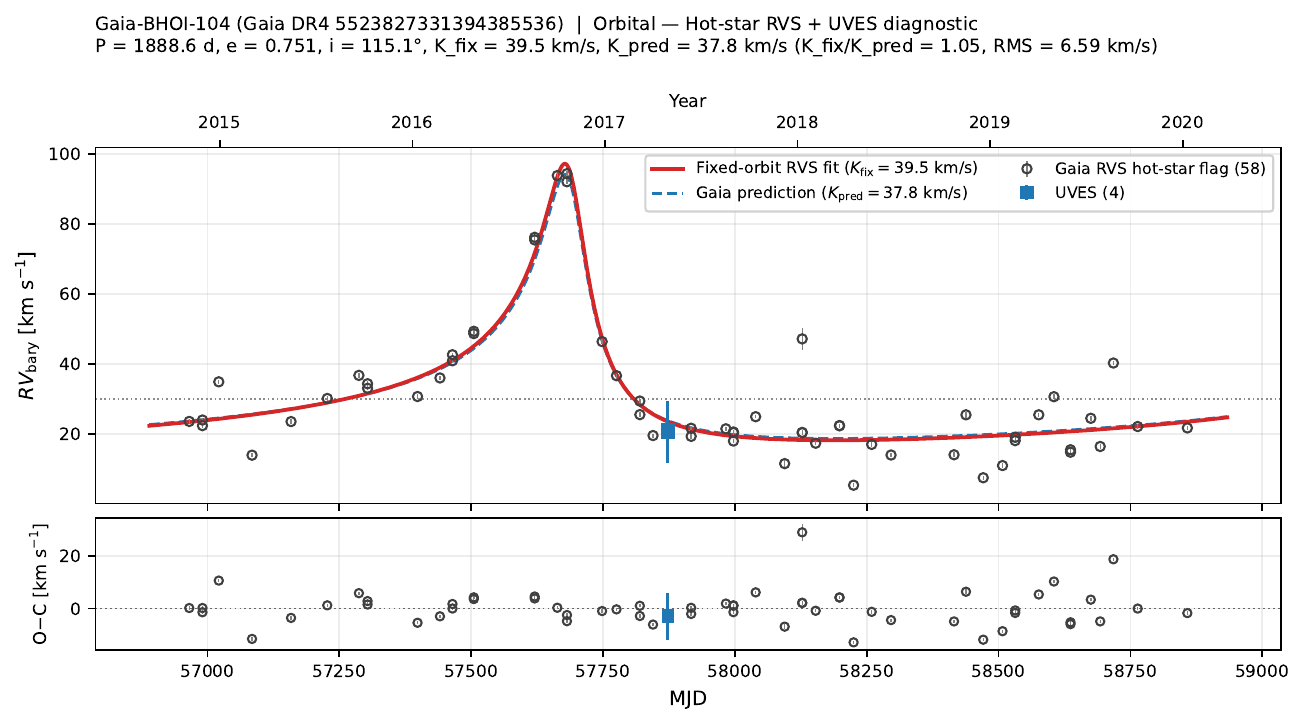}
\else
\fbox{\parbox{0.85\columnwidth}{\centering\ttfamily Gaia-BHOI-104-5523827331394385536-rv.pdf}}
\fi
\end{center}
\noindent\textbf{Figure \thervfig.} Radial-velocity time series of Gaia-BHOI-104 (Gaia DR4 \texttt{5523827331394385536}).\label{fig:rv:104}
\vspace{0.9em}

\refstepcounter{rvfig}
\begin{center}
\iffullfigs
\includegraphics[width=0.76\textwidth,height=0.38\textheight,keepaspectratio]{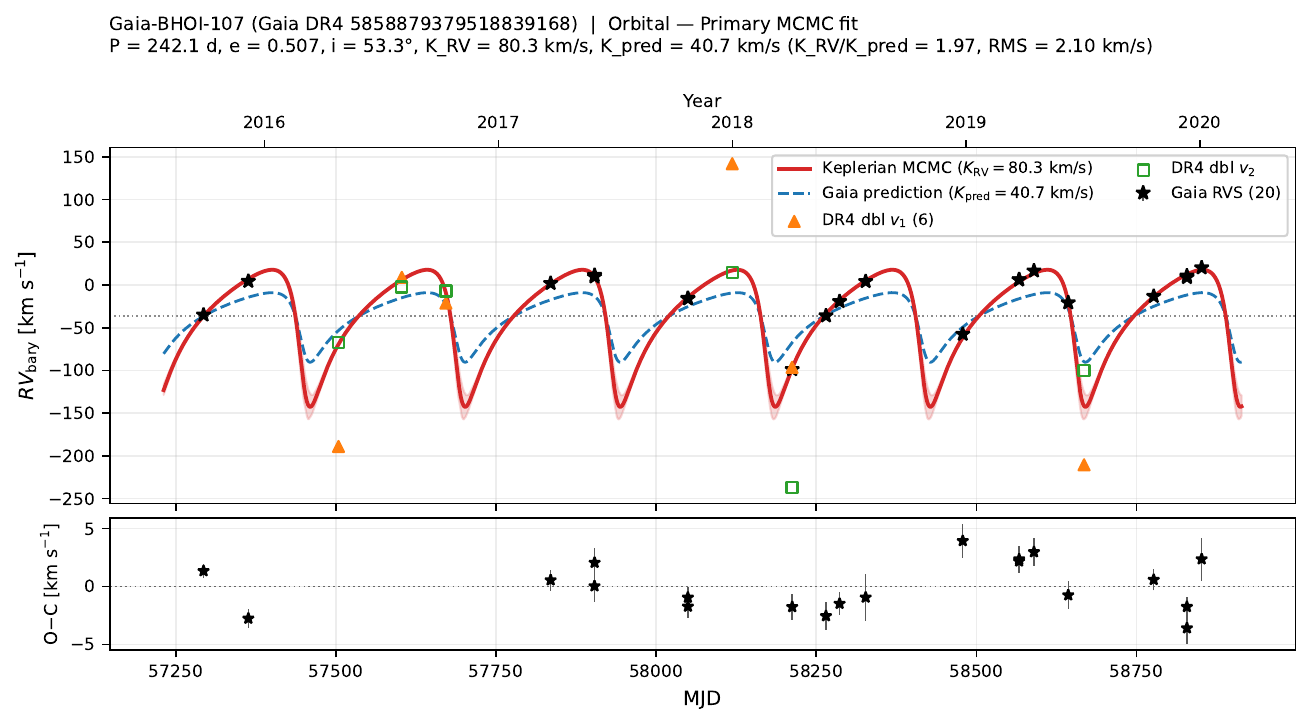}
\else
\fbox{\parbox{0.85\columnwidth}{\centering\ttfamily Gaia-BHOI-107-5858879379518839168-rv.pdf}}
\fi
\end{center}
\noindent\textbf{Figure \thervfig.} Radial-velocity time series of Gaia-BHOI-107 (Gaia DR4 \texttt{5858879379518839168}).\label{fig:rv:107}
\vspace{0.9em}

\refstepcounter{rvfig}
\begin{center}
\iffullfigs
\includegraphics[width=0.76\textwidth,height=0.38\textheight,keepaspectratio]{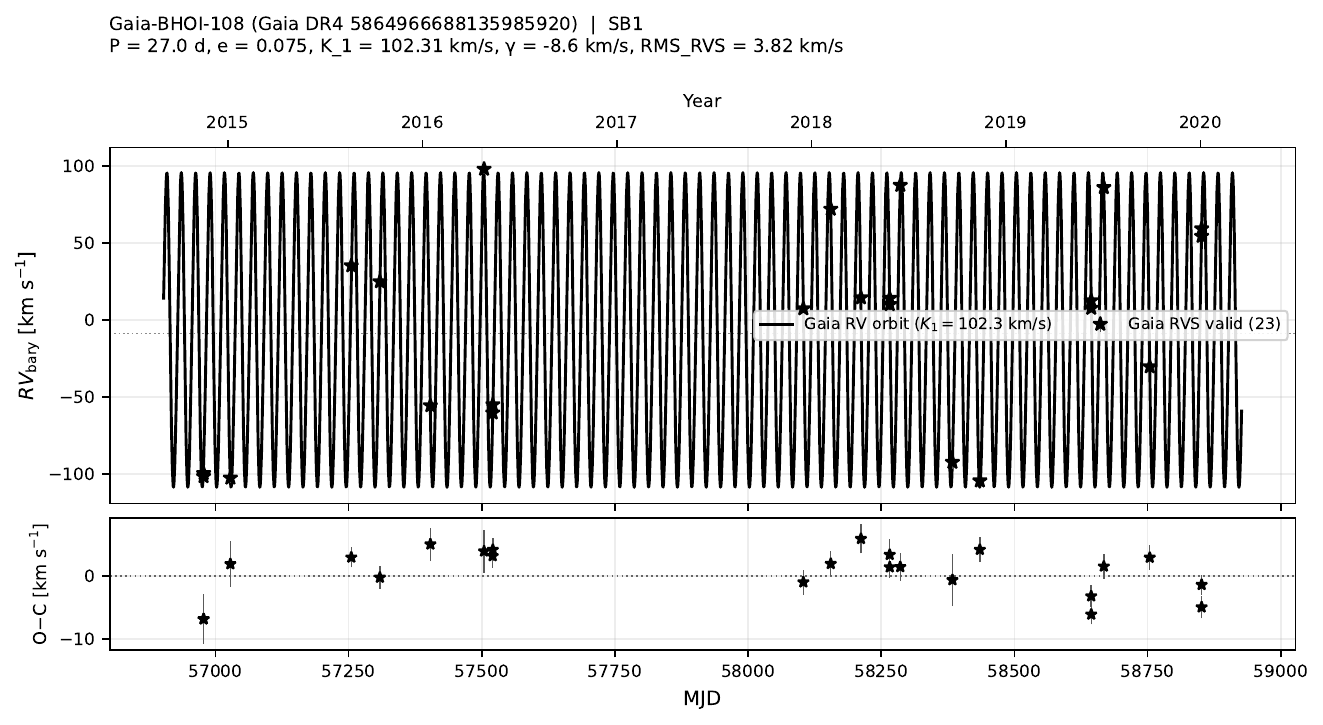}
\else
\fbox{\parbox{0.85\columnwidth}{\centering\ttfamily Gaia-BHOI-108-5864966688135985920-rv.pdf}}
\fi
\end{center}
\noindent\textbf{Figure \thervfig.} Radial-velocity time series of Gaia-BHOI-108 (Gaia DR4 \texttt{5864966688135985920}).\label{fig:rv:108}
\vspace{0.9em}

\refstepcounter{rvfig}
\begin{center}
\iffullfigs
\includegraphics[width=0.76\textwidth,height=0.38\textheight,keepaspectratio]{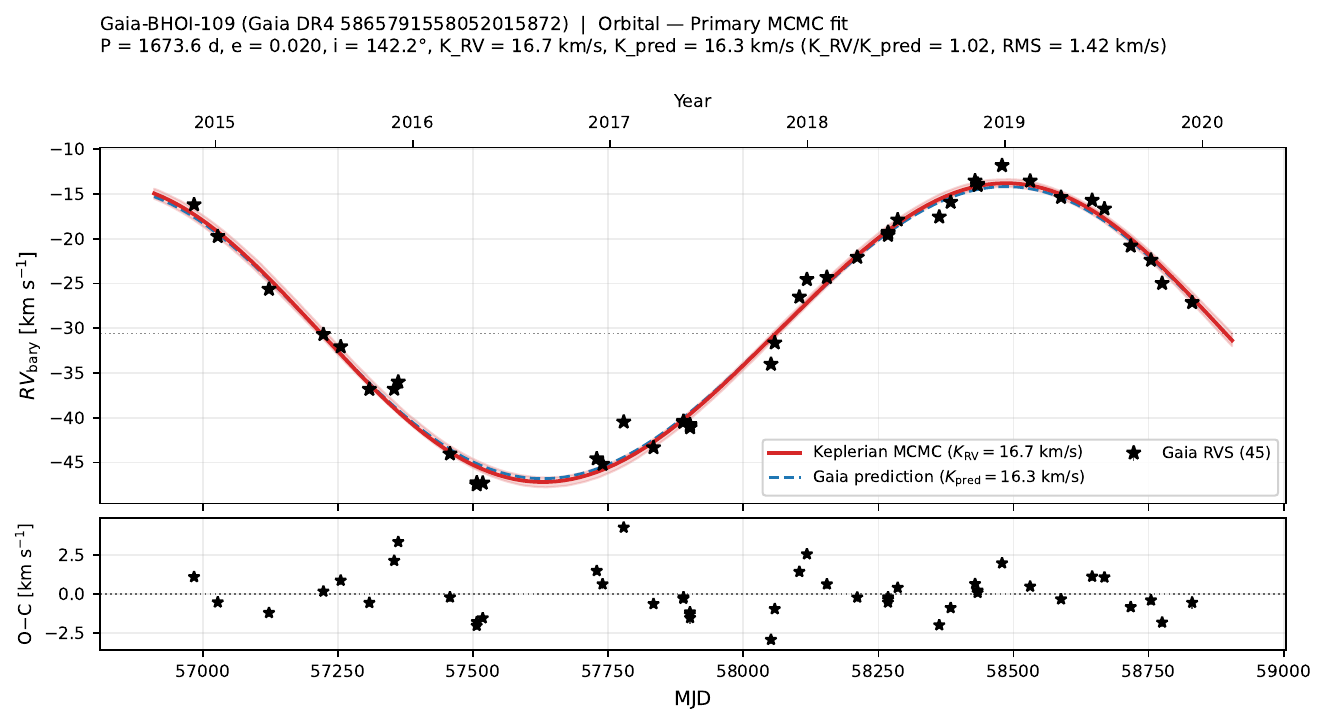}
\else
\fbox{\parbox{0.85\columnwidth}{\centering\ttfamily Gaia-BHOI-109-5865791558052015872-rv.pdf}}
\fi
\end{center}
\noindent\textbf{Figure \thervfig.} Radial-velocity time series of Gaia-BHOI-109 (Gaia DR4 \texttt{5865791558052015872}).\label{fig:rv:109}
\vspace{0.9em}

\refstepcounter{rvfig}
\begin{center}
\iffullfigs
\includegraphics[width=0.76\textwidth,height=0.38\textheight,keepaspectratio]{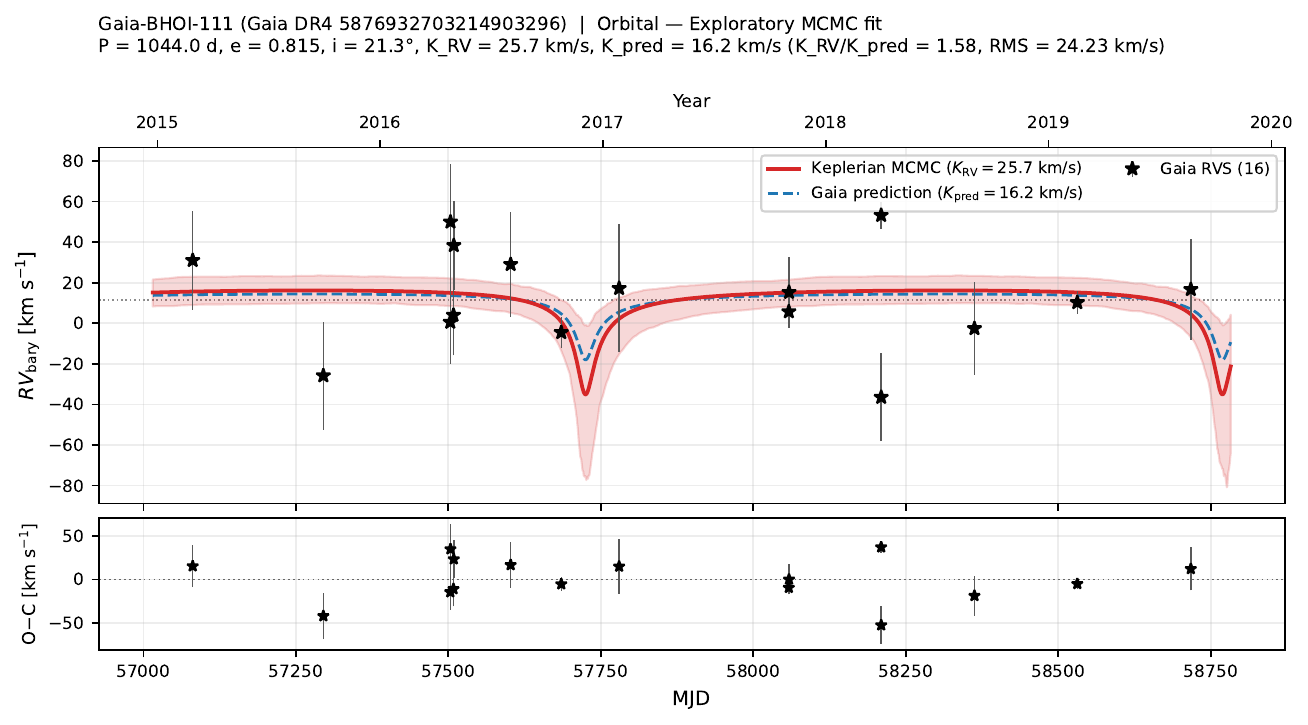}
\else
\fbox{\parbox{0.85\columnwidth}{\centering\ttfamily Gaia-BHOI-111-5876932703214903296-rv.pdf}}
\fi
\end{center}
\noindent\textbf{Figure \thervfig.} Radial-velocity time series of Gaia-BHOI-111 (Gaia DR4 \texttt{5876932703214903296}).\label{fig:rv:111}
\vspace{0.9em}

\refstepcounter{rvfig}
\begin{center}
\iffullfigs
\includegraphics[width=0.76\textwidth,height=0.38\textheight,keepaspectratio]{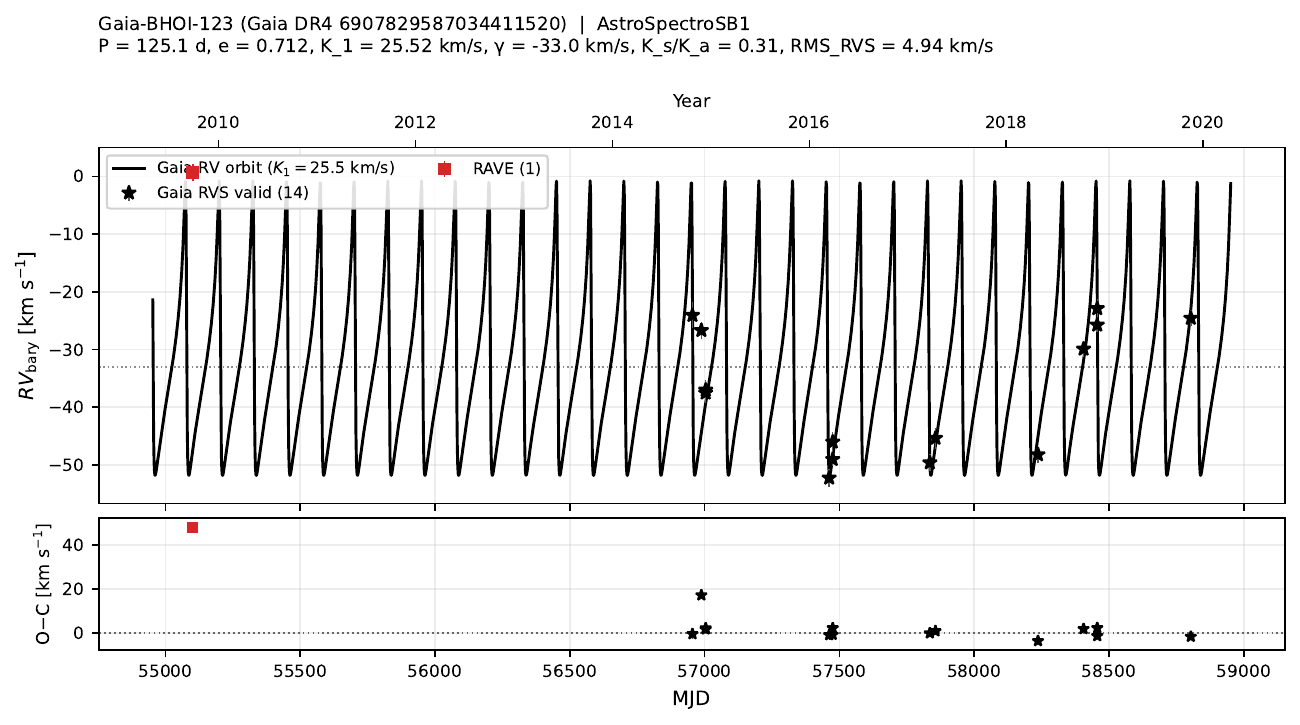}
\else
\fbox{\parbox{0.85\columnwidth}{\centering\ttfamily Gaia-BHOI-123-6907829587034411520-rv.pdf}}
\fi
\end{center}
\noindent\textbf{Figure \thervfig.} Radial-velocity time series of Gaia-BHOI-123 (Gaia DR4 \texttt{6907829587034411520}).\label{fig:rv:123}
\vspace{0.9em}

\refstepcounter{rvfig}
\begin{center}
\iffullfigs
\includegraphics[width=0.76\textwidth,height=0.38\textheight,keepaspectratio]{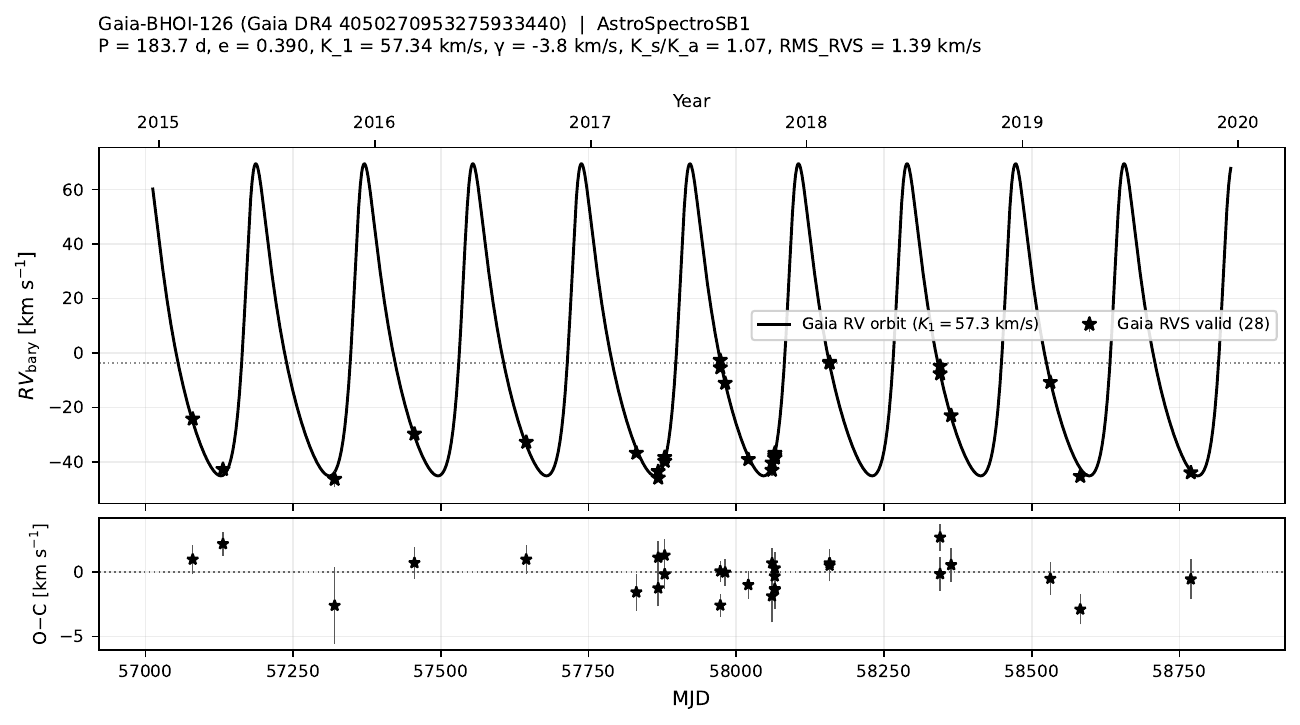}
\else
\fbox{\parbox{0.85\columnwidth}{\centering\ttfamily Gaia-BHOI-126-4050270953275933440-rv.pdf}}
\fi
\end{center}
\noindent\textbf{Figure \thervfig.} Radial-velocity time series of Gaia-BHOI-126 (Gaia DR4 \texttt{4050270953275933440}).\label{fig:rv:126}
\vspace{0.9em}

\clearpage
\bibliography{refs}{}

\begin{thebibliography}{}
\expandafter\ifx\csname natexlab\endcsname\relax\def\natexlab#1{#1}\fi
\providecommand{\url}[1]{\href{#1}{#1}}
\providecommand{\dodoi}[1]{doi:~\href{http://doi.org/#1}{\nolinkurl{#1}}}
\providecommand{\doeprint}[1]{\href{http://ascl.net/#1}{\nolinkurl{http://ascl.net/#1}}}
\providecommand{\doarXiv}[1]{\href{https://arxiv.org/abs/#1}{\nolinkurl{https://arxiv.org/abs/#1}}}

\bibitem[{ {Astropy Collaboration}(2013){Astropy
  Collaboration}}]{2013A&A...558A..33A}
{Astropy Collaboration}. 2013, \bibinfo{title}{Astropy: A community Python
  package for astronomy,} A\&A, 558, A33, \dodoi{10.1051/0004-6361/201322068}

\bibitem[{ {Astropy Collaboration}(2018){Astropy
  Collaboration}}]{2018AJ....156..123A}
{Astropy Collaboration}. 2018, \bibinfo{title}{The Astropy Project: Building an
  Open-science Project and Status of the v2.0 Core Package,} AJ, 156, 123,
  \dodoi{10.3847/1538-3881/aabc4f}

\bibitem[{ {Astropy Collaboration}(2022){Astropy
  Collaboration}}]{2022ApJ...935..167A}
{Astropy Collaboration}. 2022, \bibinfo{title}{The Astropy Project: Sustaining
  and Growing a Community-oriented Open-source Project,} ApJ, 935, 167,
  \dodoi{10.3847/1538-4357/ac7c74}

\bibitem[{K. Barbary(2016)Barbary}]{2016zndo....804967B}
Barbary, K. 2016, extinction v0.3.0, Zenodo, \dodoi{10.5281/zenodo.804967}

\bibitem[{A. Bayo {et~al.}(2008)Bayo, Rodrigo, Barrado~y Navascu{\'e}s,
  {et~al.}}]{2008A&A...492..277B}
Bayo, A., Rodrigo, C., Barrado~y Navascu{\'e}s, D., {et~al.} 2008,
  \bibinfo{title}{VOSA: virtual observatory SED analyzer. An application to the
  Collinder 69 open cluster,} A\&A, 492, 277

\bibitem[{A. Binnenfeld {et~al.}(2026)Binnenfeld, Shahaf, Anderson, Rix, \&
  Zucker}]{binnenfeld2026}
Binnenfeld, A., Shahaf, S., Anderson, R.~I., Rix, H.-W., \& Zucker, S. 2026,
  \bibinfo{title}{Mitigating scanning-induced systematics in Hipparcos and
  implications for Gaia astrometry,} A\&A, 715, A330

\bibitem[{A. Binnenfeld {et~al.}(2023)Binnenfeld, Shahaf, \&
  Zucker}]{binnenfeld2023}
Binnenfeld, A., Shahaf, S., \& Zucker, S. 2023,
  \bibinfo{title}{Model-independent periodogram for scanning astrometry,} A\&A,
  675, A124

\bibitem[{K. Breivik {et~al.}(2017)Breivik, Chatterjee, \&
  Larson}]{breivik2017}
Breivik, K., Chatterjee, S., \& Larson, S.~L. 2017, \bibinfo{title}{Revealing
  Black Holes with Gaia,} ApJ, 850, L13

\bibitem[{S. Buder {et~al.}(2021)Buder, Sharma, Kos, {et~al.}}]{buder2021}
Buder, S., Sharma, S., Kos, J., {et~al.} 2021, \bibinfo{title}{The GALAH+
  survey: third data release,} MNRAS, 506, 150

\bibitem[{J.~A. Cardelli {et~al.}(1989)Cardelli, Clayton, \&
  Mathis}]{1989ApJ...345..245C}
Cardelli, J.~A., Clayton, G.~C., \& Mathis, J.~S. 1989, \bibinfo{title}{The
  Relationship between Infrared, Optical, and Ultraviolet Extinction,} ApJ,
  345, 245

\bibitem[{C. Chawla {et~al.}(2022)Chawla, Chatterjee, Breivik,
  {et~al.}}]{chawla2022}
Chawla, C., Chatterjee, S., Breivik, K., {et~al.} 2022, \bibinfo{title}{Gaia
  May Detect Hundreds of Well-characterized Stellar Black Holes,} ApJ, 931, 107

\bibitem[{J.~M. Corral-Santana {et~al.}(2016)Corral-Santana, Casares,
  Mu{\~n}oz-Darias, {et~al.}}]{corralsantana2016}
Corral-Santana, J.~M., Casares, J., Mu{\~n}oz-Darias, T., {et~al.} 2016,
  \bibinfo{title}{BlackCAT: A catalogue of stellar-mass black holes in X-ray
  transients,} A\&A, 587, A61

\bibitem[{L.~A. Crause {et~al.}(2014)Crause, Sharples, Bramall,
  {et~al.}}]{crause2014}
Crause, L.~A., Sharples, R.~M., Bramall, D.~G., {et~al.} 2014,
  \bibinfo{title}{Performance of the Southern African Large Telescope (SALT)
  High Resolution Spectrograph (HRS),} in Proc. SPIE, Vol. 9147, 91476T

\bibitem[{M. Cropper {et~al.}(2018)Cropper, Katz, Sartoretti,
  {et~al.}}]{cropper2018}
Cropper, M., Katz, D., Sartoretti, P., {et~al.} 2018, \bibinfo{title}{Gaia Data
  Release 2: The Radial Velocity Spectrometer,} A\&A, 616, A5

\bibitem[{X.-Q. Cui {et~al.}(2012)Cui, Zhao, Chu, {et~al.}}]{cui2012}
Cui, X.-Q., Zhao, Y.-H., Chu, Y.-Q., {et~al.} 2012, \bibinfo{title}{The Large
  Sky Area Multi-Object Fiber Spectroscopic Telescope (LAMOST),} Research in
  Astronomy and Astrophysics, 12, 1197

\bibitem[{S. Czesla {et~al.}(2019)Czesla, Schr{\"o}ter, Schneider, Huber,
  Pfeifer, Andreasen, \& Zechmeister}]{czesla2019}
Czesla, S., Schr{\"o}ter, S., Schneider, C.~P., {et~al.} 2019, PyA: Python
  astronomy-related packages,, Astrophysics Source Code Library, record
  ascl:1906.010

\bibitem[{H. Dawson {et~al.}(2026)Dawson, Dorsch, Geier, {et~al.}}]{dawson2026}
Dawson, H., Dorsch, M., Geier, S., {et~al.} 2026, \bibinfo{title}{A 500 pc
  volume-limited sample of hot subluminous stars. II. Atmospheric parameters,
  mass distribution, and kinematics,} A\&A, 707, A6

\bibitem[{K.~S. Dawson {et~al.}(2013)Dawson, Schlegel, Ahn,
  {et~al.}}]{dawson2013}
Dawson, K.~S., Schlegel, D.~J., Ahn, C.~P., {et~al.} 2013, \bibinfo{title}{The
  Baryon Oscillation Spectroscopic Survey of SDSS-III,} AJ, 145, 10

\bibitem[{G.~M. De~Silva {et~al.}(2015)De~Silva, Freeman, Bland-Hawthorn,
  {et~al.}}]{desilva2015}
De~Silva, G.~M., Freeman, K.~C., Bland-Hawthorn, J., {et~al.} 2015,
  \bibinfo{title}{The GALAH survey: scientific motivation,} MNRAS, 449, 2604

\bibitem[{H. Dekker {et~al.}(1986)Dekker, Delabre, \& D'Odorico}]{dekker1986}
Dekker, H., Delabre, B., \& D'Odorico, S. 1986, \bibinfo{title}{EMMI: the ESO
  multi-mode instrument for the New Technology Telescope,} in Proc. SPIE, Vol.
  627, 339

\bibitem[{H. Dekker {et~al.}(2000)Dekker, D'Odorico, Kaufer,
  {et~al.}}]{dekker2000}
Dekker, H., D'Odorico, S., Kaufer, A., {et~al.} 2000, \bibinfo{title}{Design,
  construction, and performance of UVES,} in Proc. SPIE, Vol. 4008, 534

\bibitem[{ {DESI Collaboration} {et~al.}(2026){DESI Collaboration},
  Abdul~Karim, {et~al.}}]{desi2026}
{DESI Collaboration}, Abdul~Karim, M., {et~al.} 2026, \bibinfo{title}{Data
  Release 1 of the Dark Energy Spectroscopic Instrument,} AJ, 171, 285.
\newblock \doarXiv{2503.14745}

\bibitem[{P.~P. Eggleton(1983)Eggleton}]{eggleton1983}
Eggleton, P.~P. 1983, \bibinfo{title}{Approximations to the radii of Roche
  lobes,} ApJ, 268, 368

\bibitem[{K. El-Badry(2024)El-Badry}]{elbadry2024}
El-Badry, K. 2024, \bibinfo{title}{Gaia's binary star renaissance,} New
  Astronomy Reviews, 98, 101694

\bibitem[{K. El-Badry(2026)El-Badry}]{elbadry2026bh27}
El-Badry, K. 2026, \bibinfo{title}{A magnetic white dwarf merger product
  orbiting the nearest known black hole,} arXiv e-prints, arXiv:2612.05617.
\newblock \doarXiv{2612.05617}

\bibitem[{K. El-Badry \& E. Quataert(2021)El-Badry \& Quataert}]{elbadry2021}
El-Badry, K., \& Quataert, E. 2021, \bibinfo{title}{A stripped-companion origin
  for Be stars: clues from the putative black holes HR 6819 and LB-1,} MNRAS,
  502, 3436

\bibitem[{K. El-Badry {et~al.}(2023{\natexlab{a}})El-Badry, Rix, Cendes,
  {et~al.}}]{elbadry2023b}
El-Badry, K., Rix, H.-W., Cendes, Y., {et~al.} 2023{\natexlab{a}},
  \bibinfo{title}{A red giant orbiting a black hole,} MNRAS, 521, 4323

\bibitem[{K. El-Badry {et~al.}(2023{\natexlab{b}})El-Badry, Rix, Quataert,
  {et~al.}}]{elbadry2023a}
El-Badry, K., Rix, H.-W., Quataert, E., {et~al.} 2023{\natexlab{b}},
  \bibinfo{title}{A Sun-like star orbiting a black hole,} MNRAS, 518, 1057

\bibitem[{P.~A. Evans {et~al.}(2020)Evans, Page, Osborne, {et~al.}}]{evans2020}
Evans, P.~A., Page, K.~L., Osborne, J.~P., {et~al.} 2020,
  \bibinfo{title}{2SXPS: An Improved and Expanded Swift X-Ray Telescope
  Point-source Catalog,} ApJS, 247, 54

\bibitem[{E.~L. Fitzpatrick(1999)Fitzpatrick}]{1999PASP..111...63F}
Fitzpatrick, E.~L. 1999, \bibinfo{title}{Correcting for the Effects of
  Interstellar Extinction,} PASP, 111, 63

\bibitem[{D. Foreman-Mackey {et~al.}(2013)Foreman-Mackey, Hogg, Lang, \&
  Goodman}]{foremanmackey2013}
Foreman-Mackey, D., Hogg, D.~W., Lang, D., \& Goodman, J. 2013,
  \bibinfo{title}{emcee: The MCMC Hammer,} PASP, 125, 306

\bibitem[{ {Gaia Collaboration}(2016){Gaia Collaboration}}]{gaia2016}
{Gaia Collaboration}. 2016, \bibinfo{title}{The Gaia mission,} A\&A, 595, A1

\bibitem[{ {Gaia Collaboration} {et~al.}(2023{\natexlab{a}}){Gaia
  Collaboration}, Arenou, Babusiaux, {et~al.}}]{arenou2023}
{Gaia Collaboration}, Arenou, F., Babusiaux, C., {et~al.} 2023{\natexlab{a}},
  \bibinfo{title}{Gaia Data Release 3. Stellar multiplicity, a teaser for the
  hidden treasure,} A\&A, 674, A34

\bibitem[{ {Gaia Collaboration} {et~al.}(2026{\natexlab{a}}){Gaia
  Collaboration}, Brown, Vallenari, Sahlmann, {et~al.}}]{2026arXiv261206191G}
{Gaia Collaboration}, Brown, A. G.~A., Vallenari, A., Sahlmann, J., {et~al.}
  2026{\natexlab{a}}, \bibinfo{title}{{Gaia Data Release 4}: Content and
  Properties,} arXiv e-prints, arXiv:2612.06191.
\newblock \doarXiv{2612.06191}

\bibitem[{ {Gaia Collaboration} {et~al.}(2026{\natexlab{b}}){Gaia
  Collaboration}, Mazeh, Panuzzo, Holl, El-Badry, {et~al.}}]{mazeh2026}
{Gaia Collaboration}, Mazeh, T., Panuzzo, P., {et~al.} 2026{\natexlab{b}},
  \bibinfo{title}{Gaia Data Release 4: Dormant black holes discovered in
  binaries,} A\&A.
\newblock \doarXiv{2612.04279}

\bibitem[{ {Gaia Collaboration} {et~al.}(2024){Gaia Collaboration}, Panuzzo,
  Mazeh, {et~al.}}]{gaia2024bh3}
{Gaia Collaboration}, Panuzzo, P., Mazeh, T., {et~al.} 2024,
  \bibinfo{title}{Discovery of a dormant 33 solar-mass black hole in
  pre-release Gaia astrometry,} A\&A, 686, L2

\bibitem[{ {Gaia Collaboration} {et~al.}(2023{\natexlab{b}}){Gaia
  Collaboration}, Vallenari, Brown, Prusti, {et~al.}}]{gaia2023dr3}
{Gaia Collaboration}, Vallenari, A., Brown, A. G.~A., Prusti, T., {et~al.}
  2023{\natexlab{b}}, \bibinfo{title}{Gaia Data Release 3: Summary of the
  content and survey properties,} A\&A, 674, A1

\bibitem[{B. Giesers {et~al.}(2018)Giesers, Dreizler, Husser,
  {et~al.}}]{giesers2018}
Giesers, B., Dreizler, S., Husser, T.-O., {et~al.} 2018, \bibinfo{title}{A
  detached stellar-mass black hole candidate in the globular cluster NGC 3201,}
  MNRAS, 475, L15

\bibitem[{B. Giesers {et~al.}(2019)Giesers, Kamann, Dreizler,
  {et~al.}}]{giesers2019}
Giesers, B., Kamann, S., Dreizler, S., {et~al.} 2019, \bibinfo{title}{A stellar
  census in globular clusters with MUSE: Binaries in NGC 3201,} A\&A, 632, A3

\bibitem[{B. Gustafsson {et~al.}(2008)Gustafsson, Edvardsson, Eriksson,
  J{\o}rgensen, Nordlund, \& Plez}]{gustafsson2008}
Gustafsson, B., Edvardsson, B., Eriksson, K., {et~al.} 2008, \bibinfo{title}{A
  grid of MARCS model atmospheres for late-type stars,} A\&A, 486, 951

\bibitem[{J.-L. Halbwachs {et~al.}(2023)Halbwachs, Pourbaix, Arenou,
  {et~al.}}]{halbwachs2023}
Halbwachs, J.-L., Pourbaix, D., Arenou, F., {et~al.} 2023, \bibinfo{title}{Gaia
  Data Release 3: Astrometric binary star processing,} A\&A, 674, A9

\bibitem[{Z. Han {et~al.}(2002)Han, Podsiadlowski, Maxted, Marsh, \&
  Ivanova}]{han2002}
Han, Z., Podsiadlowski, P., Maxted, P. F.~L., Marsh, T.~R., \& Ivanova, N.
  2002, \bibinfo{title}{The origin of subdwarf B stars -- I. The formation
  channels,} MNRAS, 336, 449

\bibitem[{C.~R. Harris {et~al.}(2020)Harris, Millman, van~der Walt,
  {et~al.}}]{2020Natur.585..357H}
Harris, C.~R., Millman, K.~J., van~der Walt, S.~J., {et~al.} 2020,
  \bibinfo{title}{Array programming with NumPy,} Nature, 585, 357

\bibitem[{U. Heber(1986)Heber}]{heber1986}
Heber, U. 1986, \bibinfo{title}{He I-deficient subdwarf B stars. III.
  Atmospheric parameters of 16 field sdBs,} A\&A, 155, 33

\bibitem[{U. Heber(2009)Heber}]{heber2009}
Heber, U. 2009, \bibinfo{title}{Hot Subdwarf Stars,} ARA\&A, 47, 211

\bibitem[{A.~A. Henden {et~al.}(2015)Henden, Levine, Terrell, \&
  Welch}]{2015AAS...22533616H}
Henden, A.~A., Levine, S., Terrell, D., \& Welch, D.~L. 2015,
  \bibinfo{title}{APASS -- The Latest Data Release,} in AAS Meeting Abstracts,
  Vol. 225, 336.16

\bibitem[{B. Holl {et~al.}(2023)Holl, Fabricius, Portell, {et~al.}}]{holl2023}
Holl, B., Fabricius, C., Portell, J., {et~al.} 2023, \bibinfo{title}{Gaia Data
  Release 3: Gaia scan-angle-dependent signals and spurious periods,} A\&A,
  674, A25

\bibitem[{I. Hubeny \& T. Lanz(1995)Hubeny \& Lanz}]{1995ApJ...439..875H}
Hubeny, I., \& Lanz, T. 1995, \bibinfo{title}{Non-LTE Line-blanketed Model
  Atmospheres of Hot Stars. I. Hybrid Complete Linearization/Accelerated Lambda
  Iteration Method,} ApJ, 439, 875

\bibitem[{I. Hubeny \& T. Lanz(2017)Hubeny \& Lanz}]{2017arXiv170601937H}
Hubeny, I., \& Lanz, T. 2017, \bibinfo{title}{TLUSTY User's Guide III:
  Operational Manual,} arXiv e-prints, arXiv:1706.01937.
\newblock \doarXiv{1706.01937}

\bibitem[{J.~D. Hunter(2007)Hunter}]{2007CSE.....9...90H}
Hunter, J.~D. 2007, \bibinfo{title}{Matplotlib: A 2D graphics environment,}
  Computing in Science and Engineering, 9, 90

\bibitem[{A. Kaufer {et~al.}(1999)Kaufer, Stahl, Tubbesing,
  {et~al.}}]{kaufer1999}
Kaufer, A., Stahl, O., Tubbesing, S., {et~al.} 1999, \bibinfo{title}{FEROS, the
  fiber-fed extended range optical spectrograph,} The Messenger, 95, 8

\bibitem[{H.-U. K{\"a}ufl {et~al.}(2004)K{\"a}ufl {et~al.}}]{kaeufl2004}
K{\"a}ufl, H.-U., {et~al.} 2004, \bibinfo{title}{CRIRES: a high-resolution
  infrared spectrograph for ESO's VLT,} in Proc. SPIE, Vol. 5492, 1218

\bibitem[{S.~A. Khokhlov {et~al.}(2018)Khokhlov, Miroshnichenko, Zharikov,
  {et~al.}}]{khokhlov2018}
Khokhlov, S.~A., Miroshnichenko, A.~S., Zharikov, S.~V., {et~al.} 2018,
  \bibinfo{title}{Toward Understanding the B[e] Phenomenon. VII. AS 386, a
  Single-lined Binary with a Candidate Black Hole Component,} ApJ, 856, 158

\bibitem[{J.~A. Kollmeier {et~al.}(2017)Kollmeier {et~al.}}]{kollmeier2017}
Kollmeier, J.~A., {et~al.} 2017, SDSS-V: Pioneering Panoptic Spectroscopy,
  \doarXiv{1711.03234}

\bibitem[{A. Kunder {et~al.}(2017)Kunder, Kordopatis, Steinmetz,
  {et~al.}}]{kunder2017}
Kunder, A., Kordopatis, G., Steinmetz, M., {et~al.} 2017, \bibinfo{title}{The
  Radial Velocity Experiment (RAVE): fifth data release,} AJ, 153, 75

\bibitem[{T. Lanz \& I. Hubeny(2007)Lanz \& Hubeny}]{2007ApJS..169...83L}
Lanz, T., \& Hubeny, I. 2007, \bibinfo{title}{A Grid of NLTE Line-blanketed
  Model Atmospheres of Early B-Type Stars,} ApJS, 169, 83

\bibitem[{L. Mahy {et~al.}(2022)Mahy, Sana, Shenar, {et~al.}}]{mahy2022}
Mahy, L., Sana, H., Shenar, T., {et~al.} 2022, \bibinfo{title}{Identifying
  quiescent compact objects in massive Galactic single-lined spectroscopic
  binaries,} A\&A, 664, A159

\bibitem[{R. Manick {et~al.}(2017)Manick, Van~Winckel, Kamath, Hillen, \&
  Escorza}]{manick2017}
Manick, R., Van~Winckel, H., Kamath, D., Hillen, M., \& Escorza, A. 2017,
  \bibinfo{title}{Establishing binarity amongst Galactic RV Tauri stars with a
  disc,} A\&A, 597, A129

\bibitem[{N. Mashian \& A. Loeb(2017)Mashian \& Loeb}]{mashian2017}
Mashian, N., \& Loeb, A. 2017, \bibinfo{title}{Constraining the mass function
  of stellar-mass black holes,} MNRAS, 470, 2611

\bibitem[{M. Mayor {et~al.}(2003)Mayor, Pepe, Queloz, {et~al.}}]{mayor2003}
Mayor, M., Pepe, F., Queloz, D., {et~al.} 2003, \bibinfo{title}{Setting new
  standards with HARPS,} The Messenger, 114, 20

\bibitem[{W. McKinney(2010)McKinney}]{2010PythonDataAnalysis}
McKinney, W. 2010, \bibinfo{title}{Data Structures for Statistical Computing in
  Python,} in Proceedings of the 9th Python in Science Conference, 56

\bibitem[{I.~F. Mirabel(2017)Mirabel}]{mirabel2017}
Mirabel, I.~F. 2017, \bibinfo{title}{The formation of stellar black holes,} New
  Astronomy Reviews, 78, 1

\bibitem[{K. Morrison {et~al.}(1987)Morrison, Hill, Jeffery, Marang, \&
  Menzies}]{morrison1987}
Morrison, K., Hill, P.~W., Jeffery, C.~S., Marang, F., \& Menzies, J. 1987,
  \bibinfo{title}{Light and colour variations in the extremely
  hydrogen-deficient binary CPD $-58^\circ 2721$,} MNRAS, 229, 269

\bibitem[{J. M{\"u}ller-Horn {et~al.}(2026)M{\"u}ller-Horn, Rix, El-Badry,
  {et~al.}}]{mullerhorn2026}
M{\"u}ller-Horn, J., Rix, H.-W., El-Badry, K., {et~al.} 2026,
  \bibinfo{title}{Dormant black hole candidates from Gaia DR3 summary
  diagnostics,} A\&A, 709, A62

\bibitem[{P. {N{\'e}meth}(2019){N{\'e}meth}}]{2019ASPC..519..117N}
{N{\'e}meth}, P. 2019, \bibinfo{title}{XTGRID Live: Online Spectral Analyses
  with TLUSTY Models,} in ASP Conf. Ser., Vol. 519, Radiative Signatures from
  the Cosmos, 117.
\newblock \doarXiv{1901.04742}

\bibitem[{S. Noll {et~al.}(2012)Noll, Kausch, Barden, {et~al.}}]{noll2012}
Noll, S., Kausch, W., Barden, M., {et~al.} 2012, \bibinfo{title}{An atmospheric
  radiation model for Cerro Paranal. I. The optical spectral range,} A\&A, 543,
  A92

\bibitem[{F. Pepe {et~al.}(2021)Pepe, Cristiani, Rebolo, {et~al.}}]{pepe2021}
Pepe, F., Cristiani, S., Rebolo, R., {et~al.} 2021, \bibinfo{title}{ESPRESSO at
  VLT: On-sky performance and first results,} A\&A, 645, A96

\bibitem[{N. Piskunov {et~al.}(2021)Piskunov, Wehrhahn, \&
  Marquart}]{piskunov2021}
Piskunov, N., Wehrhahn, A., \& Marquart, T. 2021, \bibinfo{title}{Optimal
  extraction of echelle spectra: Getting the most out of observations,} A\&A,
  646, A32

\bibitem[{P. Podsiadlowski {et~al.}(2003)Podsiadlowski, Rappaport, \&
  Han}]{podsiadlowski2003}
Podsiadlowski, P., Rappaport, S., \& Han, Z. 2003, \bibinfo{title}{On the
  formation and evolution of black hole binaries,} MNRAS, 341, 385

\bibitem[{S. Rappaport {et~al.}(1995)Rappaport, Podsiadlowski, Joss,
  Di~Stefano, \& Han}]{rappaport1995}
Rappaport, S., Podsiadlowski, P., Joss, P.~C., Di~Stefano, R., \& Han, Z. 1995,
  \bibinfo{title}{The relation between white dwarf mass and orbital period in
  wide binary radio pulsars,} MNRAS, 273, 731

\bibitem[{G. Raskin {et~al.}(2011)Raskin, van Winckel, Hensberge,
  {et~al.}}]{raskin2011}
Raskin, G., van Winckel, H., Hensberge, H., {et~al.} 2011,
  \bibinfo{title}{HERMES: a high-resolution fibre-fed spectrograph for the
  Mercator telescope,} A\&A, 526, A69

\bibitem[{T. Rauch \& J.~L. Deetjen(2003)Rauch \&
  Deetjen}]{2003ASPC..288..103R}
Rauch, T., \& Deetjen, J.~L. 2003, \bibinfo{title}{Handling of Atomic Data,} in
  ASP Conf. Ser., Vol. 288, Stellar Atmosphere Modeling, 103

\bibitem[{R.~A. Remillard \& J.~E. McClintock(2006)Remillard \&
  McClintock}]{remillard2006}
Remillard, R.~A., \& McClintock, J.~E. 2006, \bibinfo{title}{X-Ray Properties
  of Black-Hole Binaries,} ARA\&A, 44, 49

\bibitem[{P. Sartoretti {et~al.}(2018)Sartoretti, Seabroke, Baker,
  {et~al.}}]{sartoretti2018}
Sartoretti, P., Seabroke, G.~M., Baker, S., {et~al.} 2018, \bibinfo{title}{Gaia
  Data Release 2: Processing the spectroscopic data,} A\&A, 616, A6

\bibitem[{S. Shahaf {et~al.}(2023)Shahaf, Bashi, Mazeh, Faigler, Arenou,
  El-Badry, \& Rix}]{shahaf2023}
Shahaf, S., Bashi, D., Mazeh, T., {et~al.} 2023, \bibinfo{title}{Triage of the
  Gaia DR3 astrometric orbits -- I. A sample of binaries with probable compact
  companions,} MNRAS, 518, 2991

\bibitem[{S. Shahaf {et~al.}(2019)Shahaf, Mazeh, Faigler, \& Holl}]{shahaf2019}
Shahaf, S., Mazeh, T., Faigler, S., \& Holl, B. 2019, \bibinfo{title}{Triage of
  astrometric binaries -- how to find triple systems and dormant black hole
  secondaries in the Gaia orbits,} MNRAS, 487, 5610

\bibitem[{T. Shenar {et~al.}(2022)Shenar, Sana, Mahy, {et~al.}}]{shenar2022}
Shenar, T., Sana, H., Mahy, L., {et~al.} 2022, \bibinfo{title}{An X-ray-quiet
  black hole born with a negligible kick in a massive binary within the Large
  Magellanic Cloud,} Nature Astronomy, 6, 1085

\bibitem[{M.~F. Skrutskie {et~al.}(2006)Skrutskie, Cutri, Stiening,
  {et~al.}}]{2006AJ....131.1163S}
Skrutskie, M.~F., Cutri, R.~M., Stiening, R., {et~al.} 2006,
  \bibinfo{title}{The Two Micron All Sky Survey (2MASS),} AJ, 131, 1163

\bibitem[{M. {\v S}lechta \& P. {\v S}koda(2002){\v S}lechta \& {\v
  S}koda}]{slechta2002}
{\v S}lechta, M., \& {\v S}koda, P. 2002, \bibinfo{title}{2-meter telescope
  devices: Coud{\'e} slit spectrograph and HEROS,} Publ. Astron. Inst. Acad.
  Sci. Czech Republic, 90, 1

\bibitem[{M. Steinmetz {et~al.}(2006)Steinmetz, Zwitter, Siebert,
  {et~al.}}]{steinmetz2006}
Steinmetz, M., Zwitter, T., Siebert, A., {et~al.} 2006, \bibinfo{title}{The
  Radial Velocity Experiment (RAVE): first data release,} AJ, 132, 1645

\bibitem[{J. Vernet {et~al.}(2011)Vernet, Dekker, D'Odorico,
  {et~al.}}]{vernet2011}
Vernet, J., Dekker, H., D'Odorico, S., {et~al.} 2011,
  \bibinfo{title}{X-shooter, the new wide band intermediate resolution
  spectrograph at the ESO VLT,} A\&A, 536, A105

\bibitem[{P. Virtanen {et~al.}(2020)Virtanen, Gommers, Oliphant,
  {et~al.}}]{2020NatMe..17..261V}
Virtanen, P., Gommers, R., Oliphant, T.~E., {et~al.} 2020,
  \bibinfo{title}{SciPy 1.0: fundamental algorithms for scientific computing in
  Python,} Nature Methods, 17, 261

\bibitem[{K. Werner {et~al.}(2003)Werner, Deetjen, Dreizler, Nagel, Rauch, \&
  Schuh}]{2003ASPC..288...31W}
Werner, K., Deetjen, J.~L., Dreizler, S., {et~al.} 2003, \bibinfo{title}{Model
  Photospheres with Accelerated Lambda Iteration,} in ASP Conf. Ser., Vol. 288,
  Stellar Atmosphere Modeling, 31

\bibitem[{E.~L. Wright {et~al.}(2010)Wright, Eisenhardt, Mainzer,
  {et~al.}}]{2010AJ....140.1868W}
Wright, E.~L., Eisenhardt, P. R.~M., Mainzer, A.~K., {et~al.} 2010,
  \bibinfo{title}{The Wide-field Infrared Survey Explorer (WISE): Mission
  Description and Initial On-orbit Performance,} AJ, 140, 1868

\bibitem[{G. Zhao {et~al.}(2012)Zhao, Zhao, Chu, {et~al.}}]{zhao2012}
Zhao, G., Zhao, Y.-H., Chu, Y.-Q., {et~al.} 2012, \bibinfo{title}{LAMOST
  spectral survey: an overview,} Research in Astronomy and Astrophysics, 12,
  723

\end{thebibliography}
\bibliographystyle{aasjournalv7}

\end{document}